\PassOptionsToClass{balance=false}{acmart}
\documentclass[sigconf,nonacm]{acmart}
\usepackage{mathtools}
\ifPDFTeX
  \usepackage{bm}
\else
  \let\boldsymbol\symbfit
\fi
\usepackage{booktabs,tabularx,multirow,array,graphicx}
\usepackage{float}
\usepackage{placeins}
\usepackage{stfloats}
\newfloat{algorithm}{tbp}{loa}
\floatname{algorithm}{Algorithm}
\usepackage{xcolor,xurl}
\usepackage{pifont}
\usepackage[nointegrals]{wasysym}
\usepackage{enumitem}
\newcommand{\cmark}{\ding{51}}
\newcommand{\xmark}{\ding{55}}

\newcommand{\rev}[1]{{#1}}
\DeclareRobustCommand{\revblue}[1]{{#1}}
\DeclareRobustCommand{\ADedit}[1]{#1}
\DeclareRobustCommand{\revg}[1]{{#1}}

\newif\ifADmark
\ADmarkfalse
\definecolor{ADchange}{HTML}{154C78}
\DeclareRobustCommand{\ADstyle}{\ifADmark\color{ADchange}\ifmmode\else\sffamily\fi\fi}
\DeclareRobustCommand{\ADnew}[1]{{\ADstyle#1}}
\newenvironment{ADrevision}{\begingroup\ADstyle}{\endgroup}
\definecolor{ADcontribcolor}{HTML}{81268C}
\DeclareRobustCommand{\ADcontrib}[1]{{\ifADmark\color{ADcontribcolor}\ifmmode\else\sffamily\fi\fi#1}}
\definecolor{ADevalcolor}{HTML}{006754}
\DeclareRobustCommand{\ADeval}[1]{{\ifADmark\color{ADevalcolor}\fi#1}}
\definecolor{ADreviewcolor}{HTML}{A34200}
\DeclareRobustCommand{\ADreview}[1]{{\ifADmark\color{ADreviewcolor}\fi#1}}
\definecolor{ADflowcolor}{HTML}{AE0047}

\definecolor{ADfinalcolor}{HTML}{556B0B}
\DeclareRobustCommand{\ADfinal}[1]{{\ifADmark\color{ADfinalcolor}\fi#1}}
\definecolor{ADlayoutcolor}{HTML}{3835B4}
\DeclareRobustCommand{\ADlayout}[1]{{\ifADmark\color{ADlayoutcolor}\fi#1}}
\definecolor{ADreadcolor}{HTML}{006C83}
\DeclareRobustCommand{\ADread}[1]{{\ifADmark\color{ADreadcolor}\fi#1}}
\definecolor{ADpolishcolor}{HTML}{8B5800}
\DeclareRobustCommand{\ADpolish}[1]{{\ifADmark\color{ADpolishcolor}\fi#1}}
\definecolor{ADrefinecolor}{HTML}{005CBB}
\DeclareRobustCommand{\ADrefine}[1]{{\ifADmark\color{ADrefinecolor}\fi#1}}
\definecolor{ADguardcolor}{HTML}{962D54}

\definecolor{ADmathcolor}{HTML}{A12E17}
\newcommand{\ADmathmark}{\ifADmark\color{ADmathcolor}\fi}
\newif\ifADdiff
\newif\ifADcurrent
\AtBeginDocument{\ifADmark\ADcurrenttrue\fi\ADmarkfalse}
\DeclareRobustCommand{\ADtwentytwo}[1]{\ifADcurrent{\color{ADtwentyonecolor}#1}\else#1\fi}
\definecolor{ADtwentyonecolor}{HTML}{6321A4}
\DeclareRobustCommand{\ADtwentyone}[1]{{\ifADdiff\color{ADtwentyonecolor}\fi#1}}
\newcommand{\ADbibitem}[2][]{%
  \ADenditem
  \ifboolexpr{test {\ifstrequal{#2}{utt}} or test {\ifstrequal{#2}{vectis}}}%
    {\begingroup\color{ADtwentyonecolor}\def\ADenditem{\endgroup}}{}%
  \ADoriginalitem[#1]{#2}}
\let\ADenditem\relax
\AtBeginEnvironment{thebibliography}{%
  \ifADdiff\let\ADoriginalitem\bibitem\let\bibitem\ADbibitem\fi}
\AtEndEnvironment{thebibliography}{\ADenditem}

\hypersetup{hidelinks,pdftitle={AnonDel: Anonymous Authorization and Multilevel Delegation for Autonomous Agents}}
\fancypagestyle{preprint}{%
  \fancyhf{}%
  \fancyhead[L]{\footnotesize\shorttitle}%
  \fancyhead[R]{\footnotesize Preprint}%
  \fancyfoot[C]{\footnotesize\thepage}%
}
\newcommand{\Com}{\mathsf{Com}}
\newcommand{\Fr}{\mathbb F_r}
\newcommand{\Gone}{\mathbb G_1}
\newcommand{\Gtwo}{\mathbb G_2}
\newcommand{\GT}{\mathbb G_T}

\newcommand{\xx}{\mathbf x}
\newcommand{\ww}{\mathbf w}

\newcommand{\pp}{\mathsf{pp}}

\newcommand{\NF}{\mathsf{nf}}

\newcommand{\concat}{\mathbin\Vert}
\newcommand{\sample}{\xleftarrow{\$}}

\newcolumntype{Y}{>{\raggedright\arraybackslash}X}
\floatstyle{ruled}
\restylefloat{algorithm}

\theoremstyle{acmplain}
\newtheorem{paperlemma}{Lemma}
\newtheorem{papertheorem}{Theorem}
\theoremstyle{acmdefinition}\newtheorem{paperdefinition}{Definition}
\theoremstyle{acmplain}

\newcounter{itemseries}
\newcounter{paperitem}[itemseries]

\newcommand{\startitems}[1]{\stepcounter{itemseries}\renewcommand{\thepaperitem}{#1{paperitem}}}
\newcommand{\nextitem}[1]{\refstepcounter{paperitem}\if\relax\detokenize{#1}\relax\else\label{#1}\fi{\thepaperitem}}
\newcounter{proofgame}
\newcommand{\newproofgame}[1]{\refstepcounter{proofgame}\label{#1}\ensuremath{\mathsf G_{{\arabic{proofgame}}}}}
\newcounter{protocolseries}
\newcounter{protocolstep}[protocolseries]

\NewDocumentEnvironment{protocolbox}{+b}
  {%
    \stepcounter{protocolseries}\noindent\begingroup
    \fcolorbox{black!78}{black!4}{%
      \begin{minipage}{\dimexpr\columnwidth-2\fboxsep-2\fboxrule\relax}
      \small\raggedright\setlength{\parindent}{0pt}%
      #1%
      \end{minipage}%
    }%
    \endgroup
  }{}

\NewDocumentEnvironment{readableprotocolbox}{+b}{%
  \stepcounter{protocolseries}\noindent\begingroup
    \begin{minipage}{\columnwidth}
    \small\raggedright\setlength{\parindent}{0pt}%
    #1%
    \end{minipage}%
  \endgroup}{}
\NewDocumentCommand{\algline}{O{0}m}{%
  \par\begingroup\noindent\hangindent=\dimexpr1.6em+1.25em*#1\relax\hangafter=1%
  \refstepcounter{protocolstep}\makebox[1.6em][l]{\arabic{protocolstep}.}\hspace*{\dimexpr1.25em*#1\relax}%
  #2\par\endgroup}
\newcommand{\algheading}[2]{\par\smallskip\noindent\textbf{#1}~$#2$\textbf{:}\par}

\renewcommand{\thesubsection}{\thesection.\arabic{subsection}}
\providecommand{\thesubsectiondis}{\thesection.\arabic{subsection}}
\renewcommand{\thesubsectiondis}{\thesection.\arabic{subsection}}

\providecommand{\appendices}{\appendix}
\title[AnonDel: Anonymous Authorization and Multilevel Delegation]{\revg{AnonDel:} Anonymous Authorization and Multilevel Delegation for Autonomous Agents}
\author{Zhi Lu}
\authornotemark[2]
\affiliation{%
  \institution{National University of Singapore}
  \city{}
  \country{Singapore}}
\email{zhilu@nus.edu.sg}

\author{Da Kuang}
\authornotemark[2]
\correspondingauthor
\affiliation{%
  \institution{Huazhong University of Science and Technology}
  \city{Wuhan}
  \country{China}}
\email{kdcokks@hust.edu.cn}

\makeatletter
\renewcommand{\@titlenotes}{%
  \footnotetext[1]{Corresponding author.\quad\textsuperscript{\textdagger}Both authors contributed equally and share first authorship.}}
\makeatother

\begin{document}
\begin{abstract}
\ADtwentyone{\ADtwentytwo{When delegating tasks, autonomous agents must grant only permissions they hold and conserve a shared budget across branches. To protect privacy, an independent service must validate the prior grant, check each delegation's scope and budget allocation, and bind the verified attributes to new grants without learning balances or permissions. \textsf{AnonDel} supports anonymous multilevel delegation with blindly signed notes bound to their holders.} Delegation and spending reuse the input note's certified bounds. The wallet \ADtwentytwo{controls payments and} checks merchant-signed orders against committed attributes. Credential commitment linking projects hidden attributes across credential families onto one commitment. Arithmetic commitment linking binds existing commitments to a Groth16 witness without \ADtwentytwo{extra circuit constraints} or linking proofs. \ADtwentytwo{For each budget split,} joint extraction yields one witness that matches the signed attributes and opens both output commitments. \ADtwentytwo{The service can blindly issue two independently usable notes.} \ADtwentytwo{For a fixed circuit and commitment maps, our rank criterion gives the fewest extra scalar linear conditions needed to rule out offsetting commitment changes. After joint projection, our delegation circuit attains this minimum of one per split without extra constraints or private wires.} We prove joint knowledge soundness under the $q$-discrete logarithm assumption in the algebraic group and random oracle models and establish authorization integrity, budget conservation, and privacy under an explicit leakage profile. On BN254, \textsf{AnonDel} cuts total online time for delegation chains by \ADtwentytwo{$83.0$--$85.2\%$} over Zero-Knowledge Mandates. \ADtwentytwo{On BLS24-509, it cuts online attribute-linking time by $66.6$--$72.0\%$ relative to our LegoGro16 baseline.}}
\end{abstract}
\begin{CCSXML}
<ccs2012>
 <concept>
  <concept_id>10002978.10002991.10002995</concept_id>
  <concept_desc>Security and privacy~Privacy-preserving protocols</concept_desc>
  <concept_significance>500</concept_significance>
 </concept>
</ccs2012>
\end{CCSXML}
\ccsdesc[500]{Security and privacy~Privacy-preserving protocols}
\keywords{anonymous credentials, budget authorization, multilevel delegation, \texorpdfstring{{zero-knowledge}}{zero-knowledge} proofs, private payments}
\maketitle
\pagestyle{preprint}
\raggedbottom
\section{Introduction}
\label{sec:intro}
\begin{table*}[!t]
\centering
\small
\caption{\ADtwentytwo{Delegation, payment, and commitment linking in existing schemes and \textsf{AnonDel}.}}
\label{tab:comparison}
\newcommand{\hd}[1]{\begin{tabular}[c]{@{}c@{}}#1\end{tabular}}
\setlength{\tabcolsep}{2pt}
\begin{tabular*}{\textwidth}{@{\extracolsep{\fill}}l*{7}{c}@{}}
\toprule
\hd{Scheme} & \hd{Budget\\splitting} & \hd{Redelegation\\control} & \hd{Authority/\\custody split} & \hd{Private data} & \hd{Attribute authentication\\and linking} & \ADtwentytwo{\hd{Circuit or encoding\\requirements}} & \ADtwentytwo{\hd{Separate\\link proof}} \\
\midrule
\textsf{AP2/UCP}~\cite{ap2,ucp} & \xmark & \xmark & \cmark & Undisclosed fields & Signed mandates & \textemdash & \ADtwentytwo{\textemdash} \\
\textsf{DAAP}~\cite{daap} & \xmark & Scope, depth & \textemdash & \xmark & Signed grants & \textemdash & \ADtwentytwo{\textemdash} \\
\textsf{MinMandate}~\cite{minmandate} & At issuance & \xmark & \cmark & Policy, mandate ID & Policy credentials & \textemdash & \ADtwentytwo{\textemdash} \\
\midrule
Canard and Gouget~\cite{divisibleecash} & Coin value & \xmark & \xmark & Spender identity & Coin signatures, proofs & \textemdash & \ADtwentytwo{\textemdash} \\
Mir et al.~\cite{dacequivalence} & \xmark & Attributes, depth & \textemdash & Attributes, identities & Signatures, subset openings & \textemdash & \ADtwentytwo{\textemdash} \\
\textsf{Zerocash}~\cite{zerocash} & Coin value & \xmark & \xmark & Identity, value & In-circuit note validation & \ADtwentytwo{Merkle path checks} & \ADtwentytwo{\textemdash} \\
\textsf{ZKM}~\cite{zkmSpec} & \cmark & Budget, policy & \xmark & Budget, policy & In-circuit authorization & \ADtwentytwo{Merkle path checks} & \ADtwentytwo{\textemdash} \\
\midrule
\textsf{Geppetto}~\cite{geppetto} & \textemdash & \textemdash & \textemdash & Circuit witnesses & \ADtwentytwo{QAP-derived commitments} & \ADtwentytwo{Linear independence} & \ADtwentytwo{None} \\
\textsf{ECLIPSE}~\cite{eclipse} & \textemdash & \textemdash & \textemdash & Circuit witnesses & \ADtwentytwo{Pedersen commitments} & \ADtwentytwo{Decomposable AHP} & \ADtwentytwo{Equality} \\
\textsf{LegoGro16}~\cite{legogroth16} & \textemdash & \textemdash & \textemdash & Circuit witnesses & \ADtwentytwo{Internal commitment $K_{\rm L}$} & \ADtwentytwo{Augmented QAP} & \ADtwentytwo{$\mathsf{CP}_{\mathrm{link}}$} \\
\addlinespace[.4em]
\textbf{\textsf{AnonDel}} & \cmark & Budget, policy & \cmark & Budget, policy & \ADtwentytwo{Direct linking via pairings} & \ADtwentytwo{Public QAP rows} & \ADtwentytwo{None} \\
\bottomrule
\end{tabular*}
\end{table*}

Autonomous agents search for products~\cite{webshop}, negotiate orders, and request payments \ADedit{on behalf of users}~\cite{mcagentpay,x402,x402security}. \ADedit{An agent may delegate subtasks to other agents, allocating each a share of the budget. The Agent2Agent (A2A) protocol~\cite{a2a} supports task coordination, while the Delegated Agent Authorization Protocol (DAAP)~\cite{daap} limits delegation scope and depth. The Universal Commerce Protocol (UCP)~\cite{ucp,ucpap2} integrates the \ADtwentytwo{Agentic Payment Protocol} (AP2)~\cite{ap2} into its checkout workflow. AP2 supports selective disclosure of authorization constraints~\cite{ap2authorization,ap2security}. If a verifier sees the same grant in different agents' delegation chains, it can still link their requests and may infer how the user plans to complete the task.}

\ADedit{Delegatable anonymous credentials allow agents to prove their authority without revealing the delegation chain~\cite{dac2009,dac2017}. An agent can delegate the right to place orders {and retain it}{. A budget, however,} limits total spending across the delegation tree. Allocations that appear valid on individual branches may collectively exceed the available balance. The Zero-Knowledge Mandates (\textsf{ZKM}) specification enforces budget conservation in private multilevel delegation but requires agents to control the funds used for payment~\cite{zkmSpec}. An agent can therefore bypass the mandate's restrictions through ordinary transfers, which require no mandate proof.}

\ADedit{Attackers exploited firms' banking interfaces to authorize fraudulent transfers~\cite{liLu2026Payments}. With the wallet in sole control, a compromised agent can request payment but cannot authorize it. This separation reflects the distinct checkout and payment mandates in UCP's AP2 extension~\cite{ucpap2,ap2}. If the wallet checks for duplicate allocations only at checkout, two agents may already have redelegated the same balance. An independent service can check each request, but plaintext requests could reveal budgets, policies, and order details.}

\ADtwentyone{Suppose an agent delegates 60 of its 100 units and keeps 40. Commitments and zero-knowledge proofs let the agent prove that the split respects the budget and policy without disclosing either. The circuit must use the balance and permissions certified in the source credential. Otherwise, the agent could present a valid credential while splitting a fictitious balance. Because each holder can use its share independently, the service must check before blind issuance that each output commitment encodes the balance and permissions the circuit computed for that holder. During spending, the wallet must verify that the merchant-signed order and the spending proof refer to the same transaction attributes.}

\ADedit{\ADtwentyone{Verifying credential signatures and commitment openings inside the circuit adds constraints~\cite{cinderella}.} LegoGro16~\cite{legogroth16} links external commitments to an internal witness commitment through a separate proof and augments the quadratic arithmetic program (QAP) to ensure linear independence of selected polynomials. \ADtwentyone{To reduce linking costs, we extend Groth16~\cite{groth16} to incorporate external commitments directly into its verification equation.} \ADtwentyone{This equation alone does not guarantee that the commitments agree with the witness.} When~two~commitments share a blinding generator, a prover can make offsetting changes that preserve the equation without knowing the new openings. \ADtwentyone{Proving the two openings separately would add two proofs to every split.}}

\ADedit{{We address these challenges with} \textsf{AnonDel}, an anonymous authorization protocol for multilevel delegation among autonomous agents. Each private note binds a balance and permissions to its holder. The authorization service $\mathsf{AN}$ verifies delegations and spending requests and blindly signs new notes under common issuer keys, while the wallet approves and executes payments.}
\ADedit{\ADnew{In $\mathsf{AttributeLink}$, credential commitment linking (CCL) projects \ADtwentyone{hidden attributes from the required BBS+ credentials} onto a single commitment in a Schnorr presentation~\cite{bbsplus,schnorr}. \ADtwentyone{In a split, arithmetic} commitment linking (\textsf{ACL}) binds this commitment and both signing requests to one Groth16 witness. \ADtwentyone{Joint extraction from the two proofs shows that} each request encodes the balance, \ADtwentyone{permissions, and holder} prescribed for that note. Each holder can use its note independently.}}

\subsection{Contributions}

\noindentparagraph{\ADcontrib{Decoupled anonymous multilevel delegation.}} \ADedit{\textsf{AnonDel} \ADcontrib{lets agents split budgets and \ADtwentytwo{redelegate permissions without interacting with the wallet. At each split,}} $\mathsf{AN}$ verifies budget conservation, permission attenuation, and holder binding without learning user identities, balances, or policies. \ADtwentytwo{By rejecting spent or reserved input notes, $\mathsf{AN}$ prevents duplicate allocations across delegation branches. Delegation and spending circuits reuse the bounds certified by note credentials, avoiding repeated range checks on input balances.} Shared commitments bind \ADtwentytwo{each wallet approval to the spending request accepted by $\mathsf{AN}$ and the corresponding merchant-signed order.}} We prove authorization integrity, budget conservation, and privacy under an explicit leakage profile.

\noindentparagraph{\ADcontrib{Direct commitment linking and minimal conditions for opening extraction.}} \ADedit{\ADtwentyone{\textsf{ACL} embeds fixed linear maps in the Groth16 proving key to check existing commitments directly in the pairing equation without internal witness commitments, separate linking proofs, or \ADtwentytwo{extra circuit constraints}.}} \ADnew{\ADcontrib{Given a circuit and its commitment maps, \ADtwentytwo{we characterize the commitment discrepancies that can cancel in the pairing equation.}} \ADtwentytwo{Our rank criterion gives the minimum number of additional scalar linear conditions needed to eliminate them.}} \ADtwentyone{In a split, the circuit and credentials leave one degree of freedom for offsetting changes along the shared blinding generator. Ruling them out requires exactly one linear condition, which we enforce by rewriting an existing equality without adding a constraint or a private wire.}

\noindentparagraph{\ADcontrib{Cross-family credential projection and joint knowledge extraction.}} \ADnew{\ADcontrib{In delegation, \textsf{CCL} projects hidden attributes from the source, control, and registration credentials onto one commitment. For a fixed credential set, adding hidden attributes does not enlarge the presentation.}}
\ADnew{\ADcontrib{From one \textsf{CCL} presentation and one \textsf{ACL} proof, our extractor matches each credential to a delivered signature and recovers both output openings} from the same witness. The service can thus blindly sign \ADcontrib{two independently usable notes} without separate opening proofs or their auxiliary parameters.} We prove joint knowledge soundness of $\mathsf{AttributeLink}$ under {$q$-DL} in the algebraic group and random oracle models without {extra QAP linear-independence conditions.}

\noindentparagraph{Experimental evaluation.}
We implement \textsf{AnonDel} on BN254 and BLS24-509. \ADtwentyone{On delegation chains, it reduces total online time by \ADtwentytwo{$48.7$--$60.4\%$} over \textsf{Lego-CP} and by \ADtwentytwo{$83.0$--$85.2\%$} over \textsf{ZKM} on BN254. As the number of linked attributes grows, \textsf{AnonDel}'s communication cost remains constant. \ADtwentytwo{For attribute linking on BLS24-509, \textsf{AnonDel} reduces online time by $39.6$--$57.7\%$ and communication by $60.1\%$ relative to \textsf{Lego-P}.}}

\section{Related Work}
\label{sec:related}

\noindent\textbf{Private Spending Authorization.}
MinMandate~\cite{minmandate} divides the budget among permits at issuance. Policy credentials allow the wallet to verify compliance without learning the policy or mandate identity. A separate wallet ticket for each transaction prevents merchants from linking purchases through a reused mandate \mbox{signing key}.

{In divisible e-cash,} Canard and Gouget~\cite{divisibleecash} {use a binary tree of denominations. Serial numbers and security tags reveal overlapping spends and identify double spenders.} Rial and Piotrowska~\cite{thresholdecash} support threshold issuance, while Bauer et al.~\cite{transferableecash} {enable anonymous transfers.} \mbox{Zerocash}~\cite{zerocash} uses note commitments, nullifiers, and zero-knowledge succinct non-interactive arguments of knowledge (zkSNARKs) to conserve value and prevent double spending.
\ADtwentyone{In UTT~\cite{utt}, validly issued inputs require no new range proofs, and the bank checks each output's range proof before blind issuance.}

\noindent\textbf{Anonymous Delegation and Budget Authorization.}
Macaroons~\cite{macaroons} restrict delegation through chained message authentication codes and caveats. DAAP~\cite{daap} limits scope and depth with signed grant tokens. Randomizable proofs establish credential chain validity while hiding intermediate issuers~\cite{dac2009}. Structure-preserving signatures and Schnorr proofs authenticate delegated attributes and allow selective disclosure without revealing the credential chain~\cite{dac2017}. Other schemes use equivalence class signatures to limit delegation depth and attribute disclosure~\cite{dacequivalence}, mercurial signatures to protect presentation privacy against intermediate issuers~\cite{dacprivacy}, or purgeable signatures to delegate selected attributes and revoke delegated credentials~\cite{partialcredentials}.

\ADedit{\textsf{ZKM}}~\cite{zkmSpec} uses note commitments \ADtwentyone{and nullifiers to track private budgets across delegation branches. Its UltraHonk proofs check} mandate tree membership, budget conservation, and policy attenuation. \ADtwentyone{When a proof covers both authorization and payment, the same holder secret controls the mandate note and the funds. In \textsf{AnonDel}, agents hold notes while the wallet controls the funds.}

\noindent\textbf{Linking Credentials and Arithmetic Proofs.}
ADSNARK~\cite{adsnark} combines homomorphic authentication with zkSNARKs to prove computations on certified inputs. Cinderella~\cite{cinderella} uses verifiable computation to prove certificate validity and policy compliance.
Fiore et al.~\cite{hashfirst} hash data before choosing which relations to prove. SNARKBlock~\cite{snarkblock} aggregates proofs with shared hidden inputs, while LinkG16~\cite{zkcreds} links such inputs across heterogeneous circuits.
\ADtwentyone{Geppetto~\cite{geppetto} derives commitment keys from the circuit and requires selected QAP polynomials to be linearly independent.}

\begingroup\setlength{\emergencystretch}{1em}
Among commit-and-prove SNARKs, ECLIPSE~\cite{eclipse} \ADtwentyone{uses decomposable algebraic holographic proofs (AHPs) and commitment equality proofs.} Ganesh et al.~\cite{dualpcs} link witness encodings via dual polynomial commitments. Lipmaa~\cite{blackboxcp} studies black-box \ADtwentyone{extraction} for committed witnesses.
\ADtwentyone{\mbox{LegoGro16}~\cite{legogroth16} links Pedersen commitments to Groth16 witnesses via an internal commitment $K_{\rm L}$ and a separate proof $\mathsf{CP}_{\mathrm{link}}$ (Table~\ref{tab:comparison}).
VECTIS~\cite{vectis} aggregates commitments for one linking proof, whereas \textsf{ACL} checks them directly in Groth16's verification equation.
For each split, one witness must match the signed attributes and open both signing requests.
}
\par\endgroup

\section{\revg{Preliminaries}}
\label{sec:prelim}

{
\textbf{Notation and Bilinear Groups.}
  Let $\lambda$ be the security parameter, $[m]=\{1,\ldots,m\}$, and $x\sample S$ denote uniform sampling from $S$. Let $(\Gone,\Gtwo,\GT)$ be asymmetric bilinear groups of prime order $r>2^\lambda$ with {nondegenerate} pairing $e:\Gone\times\Gtwo\to\GT$, scalar field $\Fr$ {with $\Fr^*=\Fr\setminus\{0\}$}, base generators $G_1\in\Gone$ and $G_2\in\Gtwo$, and bracket notation $[a]_j=aG_j$ for $j\in\{1,2\}$.

\textbf{Algebraic Group Model and $q$-DL.}
  In the algebraic group model (AGM)~\cite{agm}, every group element $Y\in\mathbb G_j$ output by an adversary, including inside random oracle queries~\cite{fps20}, comes with an $\Fr$-linear representation in the elements of $\mathbb G_j$ received so far. The $q$-discrete logarithm ($q$-DL) assumption states that every probabilistic polynomial-time (PPT) adversary recovers $z\in\Fr$ from $([z^i]_1,[z^i]_2)_{i=0}^{q}$ for $z\sample\Fr$ with only negligible probability.

\textbf{Pedersen Vector Commitments.}
  For generators $H_1,\ldots,H_\ell,\allowbreak h\in\Gone\setminus\{\mathbf0\}$ with no known nontrivial {discrete log} relation, a commitment to $\boldsymbol\zeta=(\zeta_1,\ldots,\zeta_\ell)\in\Fr^\ell$ with blinding scalar $r_1\sample\Fr$ is $\mathsf{Com}(\boldsymbol\zeta;r_1)=\sum_{j=1}^\ell H_j\zeta_j+hr_1\in\Gone$. It is perfectly hiding, computationally binding under {the discrete logarithm assumption}, and additively homomorphic, satisfying $\mathsf{Com}(\boldsymbol\zeta;r_1)+\mathsf{Com}(\boldsymbol\zeta';r_2)=\mathsf{Com}(\boldsymbol\zeta+\boldsymbol\zeta';r_1+r_2)$.

\textbf{BBS+ Signatures.}
Over $(\Gone,\Gtwo,\GT,r,e)$ with public generators $(g,H_1,\ldots,H_\ell,h)\subset\Gone\setminus\{\mathbf0\}$, a BBS+ signature~\cite{bbsplus,cdl16,tz23} on $\boldsymbol\zeta\in\Fr^\ell$ under $X=[x]_2\in\Gtwo$ is $\sigma=(A,e_\sigma,s)$, where $B=g+\sum_{j=1}^\ell H_j\zeta_j+hs$ and $(x+e_\sigma)A=B$. Verification checks $A\ne\mathbf0$ and $e(A,X+[e_\sigma]_2)=e(B,G_2)$. Under the $q$-strong Diffie--Hellman ($q$-SDH) assumption, BBS+ provides existential unforgeability under chosen-message attacks (EUF-CMA). \ADtwentyone{We use BBS+ for blind issuance over Pedersen commitments and unlinkable randomized presentations.}

\textbf{Generalized Schnorr Proofs.}
  For linear relations $Y_\ell=\sum_j G_{\ell j}\xi_j$ in $\Gone$, a generalized Schnorr proof~\cite{schnorr} uses random masks $\mu_j\sample\Fr$ and a shared response $z_j=\mu_j+\chi\xi_j$ under Fiat--Shamir challenge $\chi$ to enforce equality of the corresponding witness coordinates across equations.

\textbf{Groth16.}
  Groth16~\cite{groth16} represents a rank-1 constraint system (R1CS) as a {QAP} over {$\Fr$}. For public input $\mathbf x=(x_k)_{k=0}^{m_x-1}\in\Fr^{m_x}$ and witness $\ww\in\Fr^{m_w}$, let $\mathbf u=(1,\mathbf x,\ww)$; witness coordinates and queries retain their indices $j=m_x+1,\ldots,m_x+m_w$ in $\mathbf u$. From nonzero trapdoors $(\alpha,\beta,\gamma,\delta,\tau)$ and QAP polynomials $U_j,V_j,W_j$, setup builds a proving key containing the {queries for $A,B_1,B_2$, the QAP quotient queries}, $[\delta]_1$, and witness queries $L_j=[(\beta U_j(\tau)+\alpha V_j(\tau)+W_j(\tau))/\delta]_1$, together with verification key $(\alpha_1,\beta_2,\gamma_2,\delta_2,\{\mathsf{IC}_k\}_{k=0}^{m_x})$ where $\alpha_1=[\alpha]_1,\beta_2=[\beta]_2,\gamma_2=[\gamma]_2,\delta_2=[\delta]_2$. With quotient $H_{\mathbf u}$, domain vanishing polynomial $Z_{\mathcal H}$, and $\Phi(H_{\mathbf u})=[H_{\mathbf u}(\tau)Z_{\mathcal H}(\tau)/\delta]_1$, the prover samples $r_Z,s_Z\sample\Fr$, forms $A,B_1\in\Gone$ and $B_2\in\Gtwo$, and sets $C=\sum_j w_jL_j+\Phi(H_{\mathbf u})+s_ZA+r_ZB_1-r_Zs_Z[\delta]_1$. The proof $(A,B_2,C)$ satisfies
  \begin{equation}
  e(A,B_2)=e(\alpha_1,\beta_2)\,e(\mathsf{IC}(\mathbf x),\gamma_2)\,e(C,\delta_2),
  \label{eq:g16-verify-prelim}
  \end{equation}
  where $\mathsf{IC}(\mathbf x)=\mathsf{IC}_0+\sum_{k=0}^{m_x-1}x_k\mathsf{IC}_{k+1}$ encodes the public inputs.

  \par }

\section{System and Threat Model}
\label{sec:model}
\label{sec:secdef}

\nopagebreak
The protocol involves a user and their wallet $\mathsf{W}$, agents, merchants, and two independently operated services. The wallet controls funds and executes payments. We trust the identity provider's authentication service $\mathsf{AS}$ to certify participants and the budget authorization service $\mathsf{AN}$ to verify authorizations, issue credentials under common issuer keys, and update the ledger correctly. Both services are semi-honest and do not collude. Neither service learns budgets, policies, \ADtwentyone{or order contents. $\mathsf{AS}$ sees the user's ID at registration, while $\mathsf{AN}$ can link the stages of a payment by reference without learning that ID.}

\textbf{Trust assumptions.}
The target user and $\mathsf{W}$ are honest. Parties use confidential channels, and the privacy model excludes network metadata.
A trusted setup party generates the group parameters and circuit keys, samples credential and commitment generators independently of circuit trapdoors, and erases the trapdoors and generator discrete logarithms. Each service independently generates and retains its signing keys. A trusted directory certifies merchant signing keys via $\mathsf{Cert}_{\mathsf M}$. $\mathsf{W}$ and each agent generate their secrets and encryption key pairs locally.

\textbf{Adversarial capabilities.}
\ADtwentytwo{For authorization integrity and budget conservation, a} PPT algebraic adversary $\mathcal A$ may jointly control other registered users, agents, and merchants. \ADtwentytwo{It may submit arbitrary requests to both services, adaptively schedule honest parties, and determine external payment outcomes. These participants cannot see honest ACL and CCL request proofs sent to the services.}

\begin{paperdefinition}[Completeness]\label{def:complete}
When all parties follow the protocol, operations satisfying the budget, permission, state, and order rules are accepted and yield the prescribed credentials and state updates except with negligible probability.
\end{paperdefinition}

\begin{paperdefinition}[Authorization integrity]\label{def:authorization}
Except with negligible probability, each accepted request extends a valid plaintext ledger trace with the required holder or wallet binding, and each wallet payment matches its accepted spending request and authenticated merchant order.
\end{paperdefinition}

\begin{paperdefinition}[Budget conservation]\label{def:budget}
For each root created by an honest wallet with initial budget $q_0$, total successful payments must not exceed $q_0$, with at most one wallet payment per reference, except with negligible probability.
\end{paperdefinition}

\begin{paperdefinition}[Privacy]\label{def:privacy}
\ADedit{Fix a set $\mathcal B$ of semi-honest agents and merchants. For each coalition $\mathcal O\in\{\mathcal B,\allowbreak\mathcal B\cup\{\mathsf{AS}\},\allowbreak\mathcal B\cup\{\mathsf{AN}\}\}$, there must exist a PPT simulator $\mathsf{Sim}_{\mathcal O}$ satisfying $\mathsf{View}^{\rm real}_{\mathcal O}\approx_c\mathsf{Sim}_{\mathcal O}(\mathcal L_{\mathcal O})$ for every PPT environment that adaptively schedules honest commands and queries the random oracles for proof transcripts. \ADtwentyone{\ADtwentytwo{Appendix~\ref{app:privacy} lists the local data, disclosed fields and links, and wallet ciphertext lengths in $\mathcal L_{\mathcal O}$ for each command. Agents in $\mathcal B$ can link their notes by root ID.}}}
\end{paperdefinition}

\section{Scheme Overview}
\label{sec:overview}

\begin{figure*}[!t]
\centering
\includegraphics[width=0.94\textwidth]{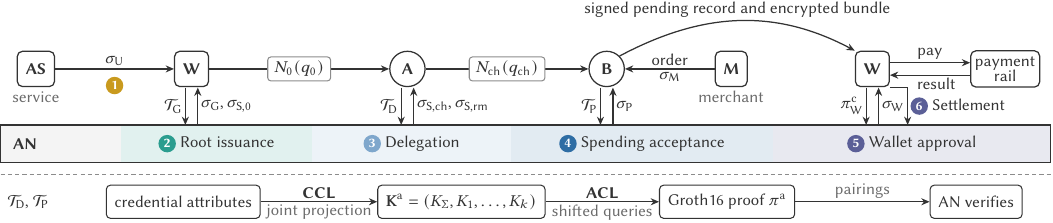}
\caption{\textsf{AnonDel} workflow and attribute linking. \ADtwentyone{CCL projects signed attributes onto $K_\Sigma$, and ACL binds $\mathbf K^{\rm a}$ to one witness.}}
\Description{The protocol covers registration, root issuance, delegation, spending acceptance, wallet approval, payment, and settlement. A joint credential projection and the original output commitments enter a single arithmetic verification. The two notes can subsequently be used independently.}

\label{fig:authorization-lifecycle}
\end{figure*}

\ADtwentytwo{In Figure~\ref{fig:authorization-lifecycle}, the wallet $\mathsf W$ obtains a user credential $\sigma_{\mathsf U}$ from $\mathsf{AS}$ at registration and creates a root note $N_0$ for the approved budget $q_0$ and policy. $\mathsf{AN}$ verifies the issuance request $\mathcal T_{\mathsf G}$ and blindly issues two credentials. $\mathsf W$ keeps the root credential $\sigma_{\mathsf G}$ and sends agent $\mathsf A$ the note and its source credential $\sigma_{\mathsf S,0}$. To delegate $q_{\mathsf{ch}}$ to $\mathsf B$, $\mathsf A$ splits $N_0$ into a child note $N_{\mathsf{ch}}$ for $\mathsf B$ and a change note for itself. $\mathsf{AN}$ verifies the split and blindly issues a credential for each output. After receiving the child note and its credential from $\mathsf A$, $\mathsf B$ verifies the order signed by merchant $\mathsf M$ and submits a spending request to $\mathsf{AN}$, which signs a pending payment record. $\mathsf B$ forwards it to $\mathsf W$ with an encrypted bundle containing the signed order and commitment blindings. $\mathsf W$ verifies both signatures, checks the order against the original authorization, and proves the payment's link to that authorization with $\pi_{\mathsf W}^{\rm c}$. After verifying $\mathsf{AN}$'s signed acknowledgment $\sigma_{\mathsf W}$, $\mathsf W$ pays through the payment rail and authenticates the result to $\mathsf{AN}$ for settlement.}

\ADtwentytwo{The delegation request $\mathcal T_{\mathsf D}$ and the spending request $\mathcal T_{\mathsf P}$ each carry a fresh change commitment and the input note's nullifier $\NF$. $\mathsf{AN}$ checks $\NF$ to detect reuse and verifies that the hidden attributes used in the circuit match those certified by the credentials. CCL jointly projects these attributes onto $K_\Sigma$, and ACL uses shifted queries in the Groth16 proving key to bind $\mathbf K^{\rm a}=(K_\Sigma,K_1,\ldots,K_k)$ to a single witness. $\mathsf{AN}$ batches the pairing checks for the joint credential presentation and the Groth16 proof $\pi^{\rm a}$.}

\section{Protocol Construction}
\label{sec:construction}

\subsection{Attribute Linking}
\label{sec:proof}
\begingroup
\ADtwentytwo{For root issuance, delegation, and spending, $\mathsf{AttributeLink}$ uses the joint projection $K_\Sigma$. Algorithm~\ref{prot:attributelink} combines the ACL proof and the CCL presentation defined in Algorithms~\ref{prot:acl} and~\ref{prot:ccl}, respectively.}
\ADtwentyone{Agent registration uses Algorithm~\ref{prot:attributelink} with an empty presentation ($n=0$). User registration, wallet approval, settlement, and read credential issuance use direct $\mathsf{CCL.Prove}$ and $\mathsf{CCL.Verify}$ with $\pi^{\rm a}=\perp$ (Appendix~\ref{app:credentials}). History queries combine direct CCL with unnormalized ACL (Appendix~\ref{sec:read}).}

\rev{We index BBS+ quantities by credential family {$\kappa\in\{\mathsf U,\allowbreak\mathsf G,\allowbreak\mathrm{ctl},\allowbreak\mathrm{reg},\allowbreak\mathsf{RI},\allowbreak\mathsf S\}$}, writing $\sigma_\kappa=(A_\kappa,e_\kappa,s_\kappa^{\rm sig})$.}
\revg{Trusted setup samples $G_1\in\Gone\setminus\{\mathbf0\}$ and $G_2\in\Gtwo\setminus\{\mathbf0\}$ uniformly and independently, generates independent circuit trapdoors, and derives each independent credential or commitment generator as $[\eta]_1$ for fresh $\eta\sample\Fr\setminus\{0\}$, erasing all trapdoors and scalars $\eta$. Each issuer independently generates the BBS+ key pair $(x_\kappa,X_\kappa)$ for each credential family it issues. {Generator sharing is restricted to the prescribed commitment maps, and no commitment family uses the base generator $g_\kappa$ of any credential family.}}

\ADtwentyone{Each operation's public parameters $\pp_{\rm op}$ include issuer keys $\{X_\kappa\}$, circuit keys $(\mathsf{pk}^{\rm zk},\mathsf{vk}^{\rm zk})$, and a specification $\Gamma$ fixing the R1CS circuit $\mathcal R_{\rm arith}$, commitment maps, signature and opening relations, and attribute links $\mathcal R_{\rm link}^\Gamma$. For circuit proofs, $\xx$ starts with a header identifying the configuration, domain, operation, and $\Gamma$. From the tuple $\mathbf K$ of all commitments, $\Gamma$ selects $\mathbf K^{\rm a}=(K_i)_{i\in\mathcal I_{\rm a}}$ for the circuit. The index list $\mathcal I_{\rm a}$ is $(1,\ldots,k)$ with $\Sigma$ prepended for a projection. If $\mathbf K^{\rm a}=\emptyset$, only CCL runs and $\pi^{\rm a}=\perp$.}

\noindentparagraph{Arithmetic Commitment Linking.}
\ADtwentyone{We use Groth16 notation~\cite{groth16}. From $(\xx,\mathbf K)$, $\Gamma$ derives the public input $\xx^{\rm a}=(x_k)_{k=0}^{m_x-1}\in\Fr^{m_x}$ for $\mathcal R_{\rm arith}(\xx^{\rm a};\ww)$,} giving wire assignment $\mathbf u=(1,\xx^{\rm a},\ww)$. The private input $\mathcal W_{\rm a}=(\ww,\mathbf n_{\rm e},\mathbf r)$ includes blindings \ADtwentyone{$\mathbf r=(r_i)_{i\in\mathcal I_{\rm a}}$ and extended attributes} $\mathbf n_{\rm e}=(n_\ell^{\rm e})$ outside the circuit constraints. Each $K_i\in\mathbf K^{\rm a}$ \ADtwentyone{satisfies} $\mathcal R_{\rm com}(K_i;\xx^{\rm a},\ww,\mathbf n_{\rm e},r_i)$
{
\begin{equation}
K_i=\sum_j M_{ij}w_j+\sum_\ell  \ADtwentyone{M^{\rm e}_{i\ell}} n_\ell^{\rm e} +O_i(\xx^{\rm a})+h_ir_i,
\label{eq:mto}
\end{equation}}
{where $h_i$ is the blinding generator fixed by $\Gamma$. The coefficients $M_{ij},\ADtwentyone{M^{\rm e}_{i\ell}}$ and the public input term $O_i(\xx^{\rm a})$ are public linear combinations of commitment generators in $\Gone$.} \ADnew{If a blinding is itself a wire, its column replaces the corresponding free blinding term in Eqs.~\eqref{eq:mto}--\eqref{eq:acl-third-main}.}
\ADtwentyone{Setup samples distinct weights $\theta_j\notin\{0,\gamma\}$ for the $k$ \ADtwentytwo{ordinary commitments and sets $\theta_\Sigma=\gamma$ for $K_\Sigma$.}} Using the Groth16 trapdoor $\delta$ and witness queries $L_j$, it forms
{\begin{equation}
L'_j=L_j-\sum_{\ADtwentyone{i\in\mathcal I_{\rm a}}}\frac{\theta_i}{\delta}M_{ij},\quad
\ADtwentyone{L^{\mathrm{e}\prime}_\ell} =-\sum_{\ADtwentyone{i\in\mathcal I_{\rm a}}}\frac{\theta_i}{\delta}\ADtwentyone{M^{\rm e}_{i\ell}} ,\quad
R'_i=-\frac{\theta_i}{\delta}h_i.
\label{eq:acl-queries-main}
\end{equation}}
{The proving key replaces each $L_j$ with $L'_j$ and includes $\ADtwentyone{L^{\mathrm{e}\prime}_\ell}$ and $R'_i$. \ADtwentyone{For Algorithm~\ref{prot:attributelink}, setup scales all arithmetic $\Gtwo$ queries by $1/\delta$ and adds $[\theta_j/\delta]_2$ for $j\in[k]$ to the verification key.} It erases the trapdoors and withholds $L_j$, its individual corrections, and $[\theta_i]_1$.}
{With $r_Z,s_Z\sample\Fr$ as in Section~\ref{sec:prelim}, {the prover computes}}
{\begin{equation}
\begin{split}
C'={}&\sum_j w_jL'_j+\sum_\ell  n_\ell^{\rm e} \ADtwentyone{L^{\mathrm{e}\prime}_\ell} +\sum_{\ADtwentyone{i\in\mathcal I_{\rm a}}}r_iR'_i\\
&+\Phi(H_{\mathbf u})+s_ZA+r_ZB_1-r_Zs_Z[\delta]_1.
\end{split}\label{eq:acl-third-main}
\end{equation}}
\ADtwentyone{The corresponding equation before normalization is}
{\begin{equation}
\begin{split}
e(A,B_2)={}&e(\alpha_1,\beta_2)\,e(\mathsf{IC}(\xx^{\rm a}),\gamma_2)\\
&\cdot e(C',\delta_2){\prod_{\ADtwentyone{i\in\mathcal I_{\rm a}}}e\bigl(K_i-O_i(\xx^{\rm a}),[\theta_i]_2\bigr)}.
\end{split}\label{eq:arith-verify}
\end{equation}}
By Eqs.~\eqref{eq:mto}--\eqref{eq:acl-third-main}, \ADtwentyone{$C'-C=-\sum_i(\theta_i/\delta)(K_i-O_i(\xx^{\rm a}))$.} Pairing this correction with $\delta_2$ cancels the product in Eq.~\eqref{eq:arith-verify}. \ADtwentyone{Algorithm~\ref{prot:acl} computes $\widetilde B_2=B_2/\delta$ directly from the normalized key. In Eq.~\eqref{eq:arith-verify} raised to $1/\delta$, $O_\Sigma=0$ and $\theta_\Sigma=\gamma$ let us pair $\mathsf{IC}+K_\Sigma$ with $[\gamma/\delta]_2$.}

\begin{algorithm}[!t]
\caption{\ADtwentyone{Normalized arithmetic commitment linking ($\mathcal P_{\rm ACL}$).}}\label{prot:acl}
\begin{readableprotocolbox}
\textbf{Public:} $\Gamma,\mathsf{pk}^{\rm zk},\mathsf{vk}^{\rm zk},\xx^{\rm a},\mathbf K^{\rm a}=(K_i)_{\ADtwentyone{i\in\mathcal I_{\rm a}}}$ \ADtwentyone{(optional $K_\Sigma$, then $K_1,\ldots,K_k$)}\par
\textbf{Witness:} $\mathcal W_{\rm a}=(\ww,\mathbf n_{\rm e},\mathbf r)$\par
\textbf{Constraint {$\mathcal R_{\rm ACL}$}:} $\mathcal R_{\rm arith}(\xx^{\rm a};\ww)\land\bigwedge_{\ADtwentyone{i\in\mathcal I_{\rm a}}}\mathcal R_{\rm com}(K_i;\xx^{\rm a},\ww,\mathbf n_{\rm e},r_i)$\par
\algheading{Prover}{\mathsf{ACL.Prove}(\Gamma,\mathsf{pk}^{\rm zk},\xx^{\rm a},\mathbf K^{\rm a};\mathcal W_{\rm a})}
\algline{\textbf{if} the witness does not satisfy the constraint \textbf{then return} $\perp$}
\algline{Set $\mathbf u:=(1,\xx^{\rm a},\ww)$ and {compute the QAP quotient term $\Phi(H_{\mathbf u})$}}
\algline{Sample $r_Z,s_Z\leftarrow\Fr$}
\algline{\ADtwentyone{Compute $(A,B_1,\widetilde B_2)$ with the normalized key, then $C'$ by Eq.~\eqref{eq:acl-third-main}}}
\algline{\ADtwentyone{\textbf{return} $\pi^{\rm a}:=(A,\widetilde B_2,C')$}}
\algheading{Verifier}{\ADtwentyone{\mathsf{ACL.Prepare}(\Gamma,\mathsf{vk}^{\rm zk},\xx^{\rm a},\mathbf K^{\rm a})}}
\algline{\ADtwentyone{Set $I:=\mathsf{IC}_0+\sum_{\ell=0}^{m_x-1}x_\ell\mathsf{IC}_{\ell+1}$}}
\algline{\ADtwentyone{\textbf{if} $\Gamma$ specifies a projection \textbf{then} $I\gets I+K_\Sigma$}}
\algline{\ADtwentyone{Set $Y_j:=K_j-O_j(\xx^{\rm a})$ for each ordinary commitment $K_j$}}
\algline{\ADtwentyone{\textbf{return} $(I,(Y_j)_{j=1}^k)$}}
\smallskip\textbf{Output:} \ADtwentyone{Proof $\pi^{\rm a}$ (or $\perp$) and inputs for joint verification.}
\end{readableprotocolbox}
\end{algorithm}

\noindentparagraph{Credential Commitment Linking.}
\begin{ADrevision}
\ADtwentyone{CCL combines $n$ credentials, at most one per family. Root issuance uses one, delegation three, and spending two.} For the $i$th family $\kappa(i)$ in $\Gamma$, write $g_i=g_{\kappa(i)}$ and $\ADtwentyone{B_i^{\rm sig}}=g_i+O_i^{\rm sig}+M_i+h_i^{\rm sig}s_i^{\rm sig}$, where $O_i^{\rm sig}$ and $M_i$ sum the disclosed and hidden messages on their respective bases and $h_i^{\rm sig}=h_{\kappa(i)}$. Each credential discloses its domain and tag. The source also discloses the audience, and the user credential discloses the user domain and expiry. \ADtwentyone{After checking the credentials locally, the prover samples} $r_\Sigma\sample\Fr$ and includes a single projection
\begin{equation}
 K_\Sigma=\sum_{i=1}^n M_i+h_1^{\rm sig}r_\Sigma+\sum_{i=2}^n h_i^{\rm sig}s_i^{\rm sig}
 \label{eq:joint-projection}
\end{equation}
in $\mathbf K^{\rm a}$. \ADtwentyone{For an authenticated attribute $x$ used as a wire, CCL and ACL jointly enforce $x^\sigma=x^K=x^{\rm G16}$. The superscripts denote the credential message, the committed value, and the value represented by the Groth16 witness.} The $s_i^{\rm sig}$ for $i>1$ are extended attributes. \ADtwentyone{Fresh $r_\Sigma$ hides the sum across presentations.}

For each signature, independently sample $\varrho_i\sample\Fr^*$ and form $A'_i=\varrho_i A_i$ and $\bar A_i=\varrho_i(\ADtwentyone{B_i^{\rm sig}}-e_i A_i)$. Set $u_i=\varrho_i^{-1}$, $v_i=e_i u_i$ and $\omega=r_\Sigma-s_1^{\rm sig}$. Since $u_i\bar A_i+v_i A'_i=\ADtwentyone{B_i^{\rm sig}}$, \ADtwentyone{one Schnorr proof covers}
\begin{equation}
 \sum_i(u_i\bar A_i+v_i A'_i)+h_1^{\rm sig}\omega
 =K_\Sigma+\sum_i(g_i+O_i^{\rm sig}).
 \label{eq:joint-show}
\end{equation}
\ADtwentyone{Algorithm~\ref{prot:attributelink} checks $e(\bar A_i,G_2)=e(A'_i,X_{\kappa(i)})$ jointly with ACL.}\par
\end{ADrevision}

\begin{algorithm}[!t]
\caption{\ADnew{Joint credential presentation} ($\mathcal P_{\rm CCL}$).}\label{prot:ccl}
\begin{readableprotocolbox}
\textbf{Public:} $\pp_{\rm op},\xx,\mathbf K,\ADtwentyone{a},\pi^{\rm a}$, where $\pp_{\rm op}$ contains {$\{X_\kappa\}$} and $\Gamma$\par
\begin{ADrevision}
\textbf{Witness:} $\mathcal W_{\rm c}=\Bigl((\sigma_i,\boldsymbol\zeta_i)_{i=1}^n,r_\Sigma\Bigr)$ for $n>0$, else $\emptyset$\par
\textbf{Constraint $\mathcal R_{\rm CCL}$:} For $n>0$, signatures verify under their prescribed keys, disclosures match $\xx$ and Eq.~\eqref{eq:joint-projection} holds. Agent registration has no CCL constraint.\par
\end{ADrevision}
\algheading{Prover}{\ADtwentyone{\mathsf{CCL.Prove}(\pp_{\rm op},\xx,\mathbf K,a,\pi^{\rm a};\mathcal W_{\rm c})}}
\begin{ADrevision}
\algline{\textbf{if} agent registration ($n=0$) \textbf{then return} $\emptyset$}
\algline{\ADtwentyone{Check $\mathcal R_{\rm CCL}$ or \textbf{return} $\perp$}}
\algline{\ADpolish{Randomize each signature as defined before Eq.~\eqref{eq:joint-show}}}
\algline{Set $\mathsf{Sig}:=(\bar A_i,A'_i)_{i=1}^n$ and $\boldsymbol\xi:=((u_i,v_i)_{i=1}^n,\omega)$}
\algline{Write Eq.~\eqref{eq:joint-show} as $\langle\mathbf G,\boldsymbol\xi\rangle\ADpolish{=\sum_j(\mathbf G)_j\xi_j}=Y$}
\algline{Sample $\boldsymbol\mu\mathrel{\ADrefine{\leftarrow}}\Fr^{2n+1}$ and set $T_\Sigma:=\langle\mathbf G,\boldsymbol\mu\rangle$}
\algline{\label{step:ccl-challenge}Compute $\chi$ by Eq.~\eqref{eq:joint-fs} and $\mathbf z:=\boldsymbol\mu+\chi\boldsymbol\xi$}
\algline{\textbf{return} $\pi^{\rm c}:=(\mathsf{Sig},\chi,\mathbf z)$}
\end{ADrevision}
\algheading{Verifier}{\ADtwentyone{\mathsf{CCL.Prepare}(\pp_{\rm op},\xx,\mathbf K,a,\pi^{\rm a};\pi^{\rm c})}}
\begin{ADrevision}
\algline{\ADtwentyone{\textbf{if} $n=0$ \textbf{then return} $\emptyset$ if $\pi^{\rm c}=\emptyset$, else $\perp$}}
\algline{\ADtwentyone{Parse $(\mathsf{Sig},\chi,\mathbf z)$ or \textbf{return} $\perp$}}
\algline{\ADtwentyone{\textbf{if} any $\bar A_i$ or $A'_i$ is zero \textbf{then return} $\perp$}}
\algline{Reconstruct $\mathbf G,Y$ and $T_\Sigma:=\langle\mathbf G,\mathbf z\rangle-\chi Y$}
\algline{\ADtwentyone{\textbf{return} $\mathsf{Sig}$ if Eq.~\eqref{eq:joint-fs} holds, else $\perp$}}
\end{ADrevision}
\smallskip\textbf{Output:} \ADtwentyone{$\pi^{\rm c}$ (prover), $\mathsf{Sig}$ (verifier), or $\perp$ on failure.}
\end{readableprotocolbox}
\end{algorithm}
\begin{ADrevision}
\ADtwentyone{Both parties derive $a=\mathsf H_{\rm a}(\mathsf{Enc}_\Gamma(\xx,\mathbf K))$ after fixing $\mathbf K$. \ADtwentytwo{$\Gamma$ uses two public QAP rows with left inputs $1$ and $a$ and zero right and output entries without adding R1CS constraints. Lemma~\ref{lem:joint-rows} uses these rows to exclude extra multiples of $A$ in ordinary commitments.} The ACL proof uses $a$ and, for $n>0$, enters the CCL challenge}
\begin{equation}
 \chi=\mathsf H_{\rm FS}(\mathsf{Enc}_\Gamma(\xx,\mathbf K,a,\pi^{\rm a},\mathsf{Sig},T_\Sigma)).
 \label{eq:joint-fs}
\end{equation}
\ADtwentyone{Here $\mathsf{Sig}=(\bar A_i,A'_i)_i$, $T_\Sigma$ is the first Schnorr message, and $\mathsf{Enc}_\Gamma$ represents $a$ by $(\xx,\mathbf K)$. Both independent random oracles map to $\Fr$. For $n>0$, the CCL proof $\pi^{\rm c}$ and $K_\Sigma$ use $2n+1$ elements of $\Gone$ and $2n+2$ scalars regardless of the hidden field count.}
\ADtwentyone{After receiving the transcript $\mathcal T=(\xx,\mathbf K,\pi^{\rm a},\pi^{\rm c})$, the verifier draws independent private weights $\lambda_i^{\rm sig}\in\Fr^*$ and pairs $C'-\sum_i\lambda_i^{\rm sig}\bar A_i$ with $-G_2$. Algorithm~\ref{prot:attributelink}~batches $3+k+n$ online pairings with one final exponentiation (Appendix~\ref{app:joint-verifier}).}\par
\end{ADrevision}

\begin{ADrevision}

\noindentparagraph{\ADtwentyone{Joint Knowledge Extraction.}}
\ADtwentyone{The extractor obtains $(u_i,v_i,\omega)$ from the Schnorr proof. By Eq.~\eqref{eq:joint-show} and the signature equations, the formal exponent of $K_\Sigma$ contains no circuit trapdoor variables. Shifted queries in $C'$ yield a satisfying assignment opening $K_\Sigma$, which lets the extractor match each family's messages to a delivered signature (Lemmas~\ref{lem:joint-projection} and~\ref{lem:joint-rows}).}

\noindentparagraph{\ADtwentyone{Individual Opening Extraction.}} \ADtwentyone{In a split, the assignment opening $K_\Sigma$ must open both commitments that $\mathsf{AN}$ signs separately, even if discrepancies cancel in Eq.~\eqref{eq:arith-verify}. For fixed public fields in Eq.~\eqref{eq:mto}, let $F_\Sigma,F_1,\ldots,F_k$ map private inputs to basis coefficients. Extend the R1CS private-wire matrices $U,V,W$ by zeros for extended attributes and free blindings. Define}
\begin{equation}
 \ADlayout{D_0=\ker\!\bigl[U^\top\;V^\top\;W^\top\;F_\Sigma^\top\bigr]^\top,\quad}
 \ADlayout{L=\{(F_1d,\ldots,F_kd):d\in D_0\}.}
 \label{eq:joint-kernel}
\end{equation}
\ADtwentyone{Omit $F_\Sigma^\top$ if $K_\Sigma$ is absent. Directions in $D_0$ preserve the arithmetic forms and projection. By Lemma~\ref{lem:joint-rows}, an alternating matrix $T$ with rows in $L$ determines the discrepancies. Its vector entries satisfy $T_{ij}=-T_{ji}$ and $T_{ii}=0$. Each scalar linear condition on $L$ applies row by row and pulls back to $D_0$. For fixed circuit and maps, the rank criterion in Lemma~\ref{lem:joint-min} gives the minimum number forcing $T=0$.}
\ADtwentyone{Setup admits $\Gamma$ if only $T=0$ remains and the circuit and extracted equalities imply $\mathcal R_{\rm link}^\Gamma$.} An affine link follows from consistent linear equalities exactly when its augmented row lies in their row span.

\ADtwentyone{In a split, $T_{12}=t$ requires $(0,t),(-t,0)\in L$, so each opening must admit $t$ independently. The zero in each row excludes shared changes to the root, asset, depth, and depth limits. The arithmetic forms fix amounts, nonces, and all other policy fields. Before projection and the rewrite, the four free coordinates of $t$ are the holder ID, two key limbs, and blinding. Through $K_\Sigma$, the source and registration credentials fix the change and child recipients' IDs and keys, respectively (Appendix~\ref{app:joint-min}). Independent blindings still realize both rows along their shared base, so one condition is necessary. We rewrite $\ell\cdot1=0$, which checks the input note's active merchant slot count (Algorithm~\ref{prot:del}), as}
\begin{equation}
 \ADmathmark
 \ADtwentyone{r_{\mathsf{ch}}\cdot 1=r_{\mathsf{ch}}+\ell .}
 \label{eq:joint-rewrite}
\end{equation}
\ADtwentyone{The row enforces $\ell=0$ for any child blinding $r_{\mathsf{ch}}$. Its left input makes every direction in $D_0$ vanish on $r_{\mathsf{ch}}$. With no free query for $r_{\mathsf{ch}}$, the child column of $T$ vanishes. Alternation gives $T=0$, so one condition suffices without adding a constraint.}

\end{ADrevision}

\begin{algorithm}[!t]
\caption{\ADtwentyone{$\mathsf{AttributeLink}$ with joint verification.}}\label{prot:attributelink}
\begin{readableprotocolbox}
\textbf{Public:} $\pp_{\rm op},\xx,\mathbf K$ \ADtwentyone{with admissible $\Gamma$ and normalized keys}\par
\textbf{Witness:} $\mathcal W=(\mathcal W_{\rm a},\mathcal W_{\rm c})$\par
\textbf{Constraint:} \ADtwentyone{$\mathcal R_{\rm CCL}(\pp_{\rm op},\xx,\mathbf K;\mathcal W_{\rm c})\land\mathcal R_{\rm ACL}(\xx^{\rm a},\mathbf K^{\rm a};\mathcal W_{\rm a})$}\par
\algheading{Prover}{\mathsf{AttributeLink.Prove}(\pp_{\rm op},\xx,\mathbf K;\mathcal W)}
\algline{\ADtwentyone{Set $a:=\mathsf H_{\rm a}(\mathsf{Enc}_\Gamma(\xx,\mathbf K))$}}
\algline{\ADtwentyone{Derive $(\xx^{\rm a},\mathbf K^{\rm a})$ from $(\xx,\mathbf K,a)$ under $\Gamma$}}
\algline{\ADtwentyone{$\pi^{\rm a}\gets\mathsf{ACL.Prove}(\Gamma,\mathsf{pk}^{\rm zk},\xx^{\rm a},\mathbf K^{\rm a};\mathcal W_{\rm a})$}}
\algline{\ADtwentyone{\textbf{if} $\pi^{\rm a}=\perp$ \textbf{then return} $\perp$}}
\algline{\ADtwentyone{$\pi^{\rm c}\gets\mathsf{CCL.Prove}(\pp_{\rm op},\xx,\mathbf K,a,\pi^{\rm a};\mathcal W_{\rm c})$}}
\algline{{\textbf{if} $\pi^{\rm c}=\perp$ \textbf{then return} $\perp$}}
\algline{\textbf{return} $\mathcal T:=(\xx,\mathbf K,\pi^{\rm a},\pi^{\rm c})$}
\algheading{Verifier}{\mathsf{AttributeLink.Verify}(\pp_{\rm op},\mathcal T)}
\algline{\ADtwentyone{Parse $\mathcal T=(\xx,\mathbf K,\pi^{\rm a},\pi^{\rm c})$\newline with $\pi^{\rm a}=(A,\widetilde B_2,C')$ under $\Gamma$ or \textbf{return} $0$}}
\algline{\ADtwentyone{Check canonical encodings and subgroup membership or \textbf{return} $0$}}
\algline{\ADtwentyone{Repeat steps 1--2 on $(\xx,\mathbf K)$}}
\algline{\ADtwentyone{$\mathsf{Sig}\gets\mathsf{CCL.Prepare}(\pp_{\rm op},\xx,\mathbf K,a,\pi^{\rm a};\pi^{\rm c})$.\newline \textbf{Return} $0$ on $\perp$}}
\algline{\ADtwentyone{$(I,(Y_j)_j)\gets\mathsf{ACL.Prepare}(\Gamma,\mathsf{vk}^{\rm zk},\xx^{\rm a},\mathbf K^{\rm a})$}}
\algline{\ADtwentyone{Sample private $\lambda_i^{\rm sig}\leftarrow\Fr^*$ independently for $i\in[n]$}}
\algline{\ADtwentyone{\textbf{return} $1$ if the following equality holds, else $0$}}
\noindent\hspace*{1.6em}$\ADtwentyone{\begin{aligned}
 &e(A,\widetilde B_2)\,e\bigl(C'-\textstyle\sum_i\lambda_i^{\rm sig}\bar A_i,-G_2\bigr)\,e(I,-[\gamma/\delta]_2)\\
 &\quad{}\cdot\textstyle\prod_j e(Y_j,-[\theta_j/\delta]_2)\prod_i e(\lambda_i^{\rm sig}A'_i,-X_{\kappa(i)})=e([\alpha]_1,[\beta/\delta]_2).
\end{aligned}}$\par
\smallskip\textbf{Output:} Transcript $\mathcal T$ (or $\perp$); verification bit.
\end{readableprotocolbox}
\end{algorithm}

\subsection{\rev{Registration} and Root Issuance}
\label{sec:initialization}
For service domain {$\mathsf{dom}$}, the setup party generates {credential and commitment generators, circuit keys $(\mathsf{pk}^{\rm zk},\mathsf{vk}^{\rm zk})$}, \ADtwentyone{type tags $\mathsf{tag}_\kappa$ for signed objects, context tags $\mathsf{tag}^{\rm ctx}_\kappa$}, and {{domain-separated}} hashes {$(\mathsf{H}_{\rm ctl},\mathsf{H}_{\mathsf{G}},\mathsf{H}_{\rm nf},\mathsf{H}_{\rm ctx},\mathsf{H}_{\Fr})$}. \revg{$\mathsf{AN}$ maintains initially empty sets $\mathcal S$, $\mathcal S_{\rm res}$, and {$\mathcal K$} for spent nullifiers, reserved nullifiers, and registered {or reserved} note commitments, respectively, with $t_{\rm now}$ denoting the current service time.} The wallet {$\mathsf{W}$} and agents register with $\mathsf{AS}$, after which {$\mathsf{W}$} establishes the root authorization with $\mathsf{AN}$.
$\mathsf{AS}$ authenticates the user domain $\mathsf{dom}_{\mathsf U}$, user ID $\mathsf{id}_{\mathsf U}$, and eligibility expiration time $t_{\mathsf U}$. To limit linkability when $t_{\mathsf U}$ is disclosed with $\sigma_{\mathsf U}$ or $\sigma_{\mathsf G}$, users share a coarse expiration time, such as the end of the day or month. The wallet {$\mathsf{W}$} chooses random {$s_{\mathsf{U}}\in\Fr\setminus\{0\}$} and {$r_{\mathsf{U}}\in\Fr$}, computes {$K_{\mathsf U}=\Com_{\mathsf{U}}(s_{\mathsf{U}};r_{\mathsf{U}})$}, and generates a \ADfinal{direct} CCL proof {$\pi_{\mathsf{U}}^{\rm c}$} for the opening of {$K_{\mathsf U}$}. $\mathsf{AS}$ verifies {$\pi_{\mathsf{U}}^{\rm c}$} via $\mathsf{CCL.Verify}$ and blindly issues {$\sigma_{\mathsf{U}}$} on the message vector
\ADedit{$\boldsymbol\zeta_{\mathsf{U}}=\nobreak(\mathsf{dom},\allowbreak\mathsf{dom}_{\mathsf U},\allowbreak\mathsf{tag}_{\mathsf{U}},\allowbreak\mathsf{id}_{\mathsf U},\allowbreak t_{\mathsf U},\allowbreak s_{\mathsf{U}}).$}
The wallet unblinds and \mbox{retains the credential.}

To register, an agent chooses a random \rev{control secret $\mathbf s$} and blinding {$r_{\mathsf A}\in\Fr$}, and generates a recipient key pair $(\mathsf{sk}_R,\mathsf{pk}_R)$ {for hybrid {public key} encryption (HPKE)}~\cite{rfc9180} so delegators can encrypt note handoffs to it. The agent computes {$\mathsf{id}_{\mathsf A}=\mathsf{H}_{\rm ctl}(\mathsf{dom},\ADtwentyone{\mathsf{tag}^{\rm ctx}_{\rm ctl}},\mathbf s)$}, {$K_{\mathsf A}=\mathsf{Com}_{\rm ctl}(\mathbf s;r_{\mathsf A})$}, and the canonical encoding {$\overline{\mathsf{pk}}\in\Fr^2$} of $\mathsf{pk}_R$. \ADtwentyone{$\mathsf{AS}$ validates $\mathsf{pk}_R$ and both 128-bit limbs of $\overline{\mathsf{pk}}$, then encrypts a fresh session challenge $\boldsymbol\chi_{\mathsf A}$ under $\mathsf{pk}_R$ using HPKE. \ADtwentytwo{The agent returns the decrypted challenge, which $\mathsf{AS}$ checks to confirm that the agent holds $\mathsf{sk}_R$.}}

\ADtwentyone{The agent then uses $\boldsymbol\chi_{\mathsf A}$ as a public input to its ACL proof, which enforces $\mathbf s^{K_{\mathsf A}}=\mathbf s^{\rm G16}$ with $\pi_{\mathsf A}^{\rm c}=\emptyset$.}
\ADtwentyone{The circuit checks both 128-bit limbs of $\mathbf s$ and the hash defining $\mathsf{id}_{\mathsf A}$, binding the ID to the control secret used for note nullifiers.} \ADtwentyone{Once $\mathsf{AttributeLink.Verify}$ accepts the registration transcript, $\mathsf{AS}$} blindly issues $\sigma_{\rm ctl}$ on $\boldsymbol\zeta_{\rm ctl}$ and issues $\sigma_{\rm reg}$ on $\boldsymbol\zeta_{\rm reg}$, where
{$\boldsymbol\zeta_{\rm ctl}=(\mathsf{dom},\mathsf{tag}_{\rm ctl},\mathsf{id}_{\mathsf A},\mathbf s)$} and {$\boldsymbol\zeta_{\rm reg}=(\mathsf{dom},\mathsf{tag}_{\rm reg},\mathsf{id}_{\mathsf A},\overline{\mathsf{pk}})$}.
The agent unblinds $\sigma_{\rm ctl}$, retains \revg{$(\mathbf s,\allowbreak\sigma_{\rm ctl},\allowbreak\sigma_{\rm reg},\allowbreak\boldsymbol\zeta_{\rm reg})$, and presents $(\sigma_{\rm reg},\allowbreak\boldsymbol\zeta_{\rm reg})$ when designated as a note recipient}.

The wallet $\mathsf{W}$ verifies the root agent's $\sigma_{\rm reg}$. {Using the user-approved budget $q_0$}, asset $\mathbf{id}_{\rm as}$, merchant and order policies, limits, validity period \ADtwentyone{(Appendix~\ref{app:ledger})}, and initial recipient, {it initializes the root note $N_0$ with {depth} $d=0$, {balance} $0\le q=q_0<2^{64}$, {a fresh 128-bit nonce $\rho$,} and} $\mathsf{AN}$'s fixed identifier $\mathbf{id}_{\rm aud}$. {It samples a fresh root ID} {${\mathbf{id}_{\mathsf G}\sample\Fr^2}$} {and {an independent $\eta_{\mathsf G}\sample\Fr$}} and forms the context {$\mathbf{ctx}_{\mathsf G}=(\ADtwentyone{\mathsf{tag}^{\rm ctx}_{\mathsf{G}}},\mathsf{dom},\mathbf{id}_{\rm pp},\mathsf{dom}_{\mathsf U},\mathsf{id}_{\mathsf U})$} with user credential parameter identifier {$\mathbf{id}_{\rm pp}$}. Using {$(s_{\mathsf{U}},\mathsf{id}_{\mathsf U})$} from {$\sigma_{\mathsf U}$}, the wallet computes the root binding \rev{hash} {$\rev{\varepsilon}_{\mathsf G}=\mathsf{H}_{\mathsf{G}}(\mathbf{ctx}_{\mathsf G},\allowbreak s_{\mathsf{U}},\allowbreak \mathbf{id}_{\mathsf G},\allowbreak\eta_{\mathsf{G}})$}.

With random {$r_0,r_{\mathsf{G}}\in\Fr$}, {$\mathsf{W}$} forms {$K_0=\Com_{\mathsf N}(N_0;r_0)$} and {$K_{\mathsf G}={\Com_{\mathsf G}}((\mathbf{id}_{\mathsf G},\allowbreak \mathsf{id}_{\mathsf U},\allowbreak \rev{\varepsilon}_{\mathsf G},\allowbreak s_{\mathsf{U}},\allowbreak\eta_{\mathsf{G}});\allowbreak r_{\mathsf{G}})$}\rev{, while} {$(\mathsf{dom},\allowbreak\mathsf{dom}_{\mathsf U},\allowbreak\mathsf{tag}_{\mathsf{G}},\allowbreak t_{\mathsf U})$} remain public. {The wallet checks {$N_0$'s} resource and recipient fields against the approved values and stores \rev{the local authorization record $\mathsf{AD}$ for future payment approval; $\mathsf{AD}$ records the approved budget and the static fields of {$N_0$}.}}
\begingroup\setlength{\emergencystretch}{2em}For root issuance, {$\mathsf{W}$} sets the public statement {$\xx_{\mathsf{G}}=(\mathbf{hdr}_{\mathsf{G}},\allowbreak\mathsf{dom}_{\mathsf U},\allowbreak t_{\mathsf U})$} \ADnew{with $\mathbf K_{\mathsf G}=\mathbf K_{\mathsf G}^{\rm a}=(K_\Sigma,K_{\mathsf G},K_0)$, projecting $\sigma_{\mathsf U}$ as in Eq.~\eqref{eq:joint-projection}}, \revblue{{where $\mathbf{hdr}_{\mathsf{G}}$ is the {root issuance} operation header.}} Using {$(\sigma_{\mathsf{U}},\boldsymbol\zeta_{\mathsf{U}})$} and the openings of {$K_{\mathsf G}$} and $K_0$, {$\mathsf{W}$} runs $\mathsf{AttributeLink.Prove}$ to produce \ADnew{$\mathcal T_{\mathsf G}$ with proofs} {$(\pi_{\mathsf G}^{\rm a},\pi_{\mathsf G}^{\rm c})$} enforcing
{\begin{equation}
\begin{aligned}
(\mathsf{id}_{\mathsf U},s_{\mathsf{U}})^{\sigma_{\mathsf{U}}}&=\ADtwentyone{(\mathsf{id}_{\mathsf U},s_{\mathsf{U}})^{K_\Sigma}}=(\mathsf{id}_{\mathsf U},s_{\mathsf{U}})^{K_{\mathsf G}}=(\mathsf{id}_{\mathsf U},s_{\mathsf{U}})^{\rm G16},\\
(\mathbf{id}_{\mathsf G},\rev{\varepsilon}_{\mathsf G})^{K_0}&=(\mathbf{id}_{\mathsf G},\rev{\varepsilon}_{\mathsf G})^{K_{\mathsf G}}=(\mathbf{id}_{\mathsf G},\rev{\varepsilon}_{\mathsf G})^{\rm G16}.
\end{aligned}\label{eq:root-link}
\end{equation}}
The opening of $K_0$ fixes its public coordinates {$(\mathsf{tag}_{\mathsf{N}},\mathsf{dom},\mathbf{id}_{\rm aud})$} and depth $d=0$, and the root circuit {$\mathcal R_{\mathsf{G}}$} checks the computation of {$\rev{\varepsilon}_{\mathsf G}$} using the $\eta_{\mathsf G}$ committed in $K_{\mathsf G}$. \ADnew{\ADtwentyone{It also checks note field ranges, timestamp order, and the encoding of operation and merchant restrictions. \ADtwentytwo{Because each subsequent issuance preserves these properties, the delegation and spending circuits can reuse} the input bounds certified under the dedicated source key and configuration.}}\par\endgroup

\begingroup\setlength{\emergencystretch}{2em}\ADtwentyone{$\mathsf{AN}$ verifies $\mathcal T_{\mathsf G}$ with Algorithm~\ref{prot:attributelink} and checks current user eligibility.} {{If $K_0\notin\mathcal K$, $\mathsf{AN}$ registers $K_0$ with {a fresh} creation ID} $\mathsf{id}_{\mathsf N,0}\in\Fr$ and blindly issues $(\sigma_{\mathsf G},\sigma_{\mathsf S,0})$ from $(K_{\mathsf G},K_0)$. A source credential $\sigma_{\mathsf S}$ authenticates $(N,\mathsf{id}_{\mathsf N})$.} \revblue{{The proof binds $\varepsilon_{\mathsf G}$ to the pair $(\mathsf{id}_{\mathsf U},s_{\mathsf U})$ certified by $\sigma_{\mathsf U}$. Two distinct user IDs yielding the same $\varepsilon_{\mathsf G}$ would imply a collision in $\mathsf H_{\mathsf G}$.}} Finally, {$\mathsf{W}$} unblinds both credentials with {$(r_{\mathsf{G}},r_0)$}, retains {$(\sigma_{\mathsf{G}},\allowbreak\boldsymbol\zeta_{\mathsf{G}},\allowbreak s_{\mathsf{U}},\mathsf{AD})$} where {$\boldsymbol\zeta_{\mathsf{G}}$} is the message vector of {$\sigma_{\mathsf{G}}$}, and sends {$(N_0,r_0,\sigma_{\mathsf S,0},\mathsf{id}_{\mathsf N,0})$} and its encryption public key $\mathsf{pk}_{\mathsf W}$ with the task to the root agent over an authenticated confidential channel.\par\endgroup

\subsection{Anonymous Delegation}
\label{sec:delegation}
\looseness=1 In delegation, an agent {$\mathsf{A}$} holding {$(N,\sigma_{\mathsf{S}},\sigma_{\rm ctl})$} \rev{splits its input note $N$ into a child note} {$N_{\mathsf{ch}}$} with delegated amount {$q_{\mathsf{ch}}$} and depth $d+1$ for child agent {$\mathsf{B}$}, and a change note {$N_{\mathsf{rm}}$} with remaining balance {$q-q_{\mathsf{ch}}$} and depth $d$ retained by {$\mathsf{A}$}.
Child agent {$\mathsf{B}$} supplies $(\sigma_{\rm reg},\revg{\boldsymbol\zeta_{\rm reg}})$ with recipient fields {$(\mathsf{id}_{\mathsf A,\mathsf{ch}},\allowbreak \overline{\mathsf{pk}}_{\mathsf{ch}})$} to {$\mathsf{A}$}. After verifying $\sigma_{\rm reg}$, {$\mathsf{A}$} places {$(\mathsf{id}_{\mathsf A,\mathsf{ch}},\allowbreak \overline{\mathsf{pk}}_{\mathsf{ch}})$} into {$N_{\mathsf{ch}}$} and retains {$(\mathsf{id}_{\mathsf A},\allowbreak \overline{\mathsf{pk}})$} from $N$ in {$N_{\mathsf{rm}}$}.

\ADtwentyone{\ADtwentytwo{Let $\mathbf n_{\rm pol}(N)$ denote the 27-field permission vector of $N$ defined in Appendix~\ref{app:layouts}.} With nonce $\rho$ and creation ID $\mathsf{id}_{\mathsf N}$, Algorithm~\ref{prot:del} uses the source and output vectors}
\ADtwentyone{$\mathbf n_{\mathsf I}=(\rho,\mathsf{id}_{\mathsf N},\mathbf n_{\rm pol}(N))\in\Fr^{29}$ and $\mathbf n_i=(q_i,d_i,\mathbf n_{\rm pol}(N_i),\rho_i)\in\nobreak\Fr^{30}$ for~$i\in\nobreak\{\mathsf{ch},\mathsf{rm}\}$.}
\ADtwentytwo{In this layout, each note activates the first $m_{\mathsf M}$ of four merchant slots. Each slot holds a two-scalar merchant ID, a wildcard bit that waives only policy matching, and a two-scalar policy ID. The other seven fields specify $m_{\mathsf M}$, the transaction limit $\bar q$, maximum depth $\bar d$, budget deadline $t_{\mathsf N}$, active window $[t_{\rm s},\allowbreak t_{\rm e}]$ with $t_{\rm e}\le t_{\mathsf N}$, and operation bitmask $\mathsf{ops}_{\mathsf N}$. Its Delegate and Spend bits are $\mathsf{ops}_{\mathsf D}$ and $\mathsf{ops}_{\mathsf P}$, and $\subseteq$ denotes~bitwise~inclusion.}

\begin{algorithm}[!t]
\caption{\rev{Anonymous delegation ($\mathcal R_{\mathsf D}$).}}\label{prot:del}
\begin{readableprotocolbox}
\textbf{Public:} {$\pp_{\mathsf{D}},\xx_{\mathsf{D}},\,\mathbf K_{\mathsf{D}}=\mathbf K_{\mathsf{D}}^{\rm a}=(\ADnew{K_\Sigma},K_{\mathsf{ch}},K_{\mathsf{rm}})$}\par
\textbf{Witness:} {$\mathcal W_{\mathsf{D}}=\Bigl((\sigma_{\mathsf{S}},\sigma_{\rm ctl},\sigma_{\rm reg}),\allowbreak(N,\mathsf{id}_{\mathsf N},\mathbf s,N_{\mathsf{ch}},N_{\mathsf{rm}}),\allowbreak(\ADnew{r_\Sigma},r_{\mathsf{ch}},r_{\mathsf{rm}})\Bigr)$}\par
\textbf{Attribute Links ($\mathcal P_{\rm CCL}\land\mathcal P_{\rm ACL}$):}
\par\noindent\hspace{0.4em}{$\left\{\begin{aligned}
&\mathbf n_{\mathsf I}^{\sigma_{\mathsf{S}}}=\mathbf n_{\mathsf I}^{\ADnew{K_\Sigma}}=\mathbf n_{\mathsf I}^{\rm G16},\quad
 \ADtwentyone{d^{\sigma_{\mathsf S}}=d^{K_\Sigma}=d_{\mathsf{rm}}^{K_{\mathsf{rm}}}=d_{\mathsf{ch}}^{K_{\mathsf{ch}}}-1,}\\
&q^{\sigma_{\mathsf{S}}}\ADread{=q^{K_\Sigma}}=q_{\mathsf{ch}}^{K_{\mathsf{ch}}}+q_{\mathsf{rm}}^{K_{\mathsf{rm}}}=q^{\rm G16},\quad
 \forall\,i\in\{\mathsf{ch},\mathsf{rm}\}:\;\mathbf n_{i}^{\rm G16}=\mathbf n_{i}^{K_{i}},\\
&(\mathbf{id}_{\mathsf G},\varepsilon_{\mathsf G},\mathbf{id}_{\rm as})^{\sigma_{\mathsf{S}}}=(\mathbf{id}_{\mathsf G},\varepsilon_{\mathsf G},\mathbf{id}_{\rm as})^{K_{\mathsf{ch}}}=(\mathbf{id}_{\mathsf G},\varepsilon_{\mathsf G},\mathbf{id}_{\rm as})^{K_{\mathsf{rm}}},\\
&\mathsf{id}_{\mathsf A}^{\sigma_{\mathsf{S}}}=\mathsf{id}_{\mathsf A}^{\sigma_{\rm ctl}}=\mathsf{id}_{\mathsf A}^{K_{\mathsf{rm}}},\;\;
 \overline{\mathsf{pk}}^{\sigma_{\mathsf{S}}}=\overline{\mathsf{pk}}^{K_{\mathsf{rm}}},\\
&(\mathsf{id}_{\mathsf A,\mathsf{ch}},\overline{\mathsf{pk}}_{\mathsf{ch}})^{\sigma_{\rm reg}}=(\mathsf{id}_{\mathsf A,\mathsf{ch}},\overline{\mathsf{pk}}_{\mathsf{ch}})^{K_{\mathsf{ch}}},\quad
 \mathbf s^{\sigma_{\rm ctl}}=\mathbf s^{\ADnew{K_\Sigma}}=\mathbf s^{\rm G16}
\end{aligned}\right.$}\par
\textbf{Circuit Constraints ({$\mathcal R_{\mathsf{D}}$}):}
\par\noindent\hspace{0.4em}{$\left\{\begin{aligned}
&(q_{\mathsf{rm}},d_{\mathsf{ch}},d_{\mathsf{rm}})=(q-q_{\mathsf{ch}},\,d+1,\,d),\\
& q_{\mathsf{ch}},\,q-q_{\mathsf{ch}}\in\{0,\ldots,2^{64}-1\},\\
&\NF=\mathsf{H}_{\rm nf}(\mathsf{dom},\rho,\mathsf{id}_{\mathsf N},\mathbf s),\quad
 \mathsf{ops}_{\mathsf D}=1,\quad \ADreview{t_{\rm s}\le t_{\rm qs},\;t_{\rm qe}\le t_{\rm e}},\\
&\rho_{\mathsf{ch}},\rho_{\mathsf{rm}}\in\{0,\ldots,2^{128}-1\},\;
 \forall\,i\in\{\mathsf{ch},\mathsf{rm}\},\;\mathsf{Atten}(N,N_{i};t_v)=1:\\
&\hspace{0.8em}0\le\bar q_i\le\bar q,\;\;
 d_{i}\le\bar d_i\le\bar d,\;\;
 \mathsf{ops}_i\subseteq\mathsf{ops}_{\mathsf N},\\
&\hspace{0.8em}t_v\le t_{\mathsf N,i}\le t_{\mathsf N},\;\;
 t_{\rm s}\le t_{{\rm s},i}\le t_{{\rm e},i}\le t_{\rm e},\;\; t_{{\rm e},i}\le t_{\mathsf N,i}
\end{aligned}\right.$}\par
\ADtwentyone{\noindent$\mathsf{Atten}$ includes merchant slot coverage.\par
\noindent Eq.~\eqref{eq:joint-rewrite} uses $\ell=\sum_{j=0}^3\alpha_j-m_{\mathsf M}$ for input slot activity bits $\alpha_j$.\par
\noindent The circuit represents depths and depth limits relative to $d$.}\par

\par\smallskip\noindent\textbf{Prover (Agent $\mathsf A$):}\par
\algline{\ADnew{Sample $r_\Sigma\mathrel{\ADrefine{\leftarrow}}\Fr$}}
\algline{\ADnew{\ADread{Project all three credentials onto $K_\Sigma$ by Eq.~\eqref{eq:joint-projection}}}}
\algline{$\NF:=\mathsf H_{\rm nf}(\mathsf{dom},\rho,\mathsf{id}_{\mathsf N},\mathbf s)$}
\algline{\textbf{for} $i\in\{\mathsf{ch},\mathsf{rm}\}$ \textbf{do}}
\algline[1]{\ADtwentyone{Sample $r_i\leftarrow\Fr$}}
\algline[1]{\ADtwentyone{Set $K_i:=\Com_{\mathsf N}(N_i;r_i)$}}
\algline{\textbf{end for}}
\algline{$\mathcal T_{\mathsf D}\gets\mathsf{AttributeLink.Prove}(\pp_{\mathsf D},\xx_{\mathsf D},\mathbf K_{\mathsf D};\mathcal W_{\mathsf D})$}
\par\smallskip\noindent\textbf{Verifier ($\mathsf{AN}$):}\par
\algline{\ADtwentyone{\textbf{if} $\mathsf{AttributeLink.Verify}(\pp_{\mathsf D},\mathcal T_{\mathsf D})=0$ \textbf{then reject}}}
\algline{\ADtwentyone{\textbf{if} $\NF\in\mathcal S\cup\mathcal S_{\rm res}$ \textbf{then reject}}}
\algline{\ADtwentyone{\textbf{reject unless} $0\le t_{\rm qs}\le t_{\rm now}<t_{\rm qe}\le t_v<2^{63}$}}
\algline{\ADtwentyone{\textbf{if} $K_{\mathsf{ch}}=K_{\mathsf{rm}}$ \textbf{or} $\{K_{\mathsf{ch}},K_{\mathsf{rm}}\}\cap\mathcal K\ne\emptyset$ \textbf{then reject}}}
\algline{\ADtwentyone{$\mathcal S\gets\mathcal S\cup\{\NF\}$}}
\algline{\ADtwentyone{\textbf{for} $i\in\{\mathsf{ch},\mathsf{rm}\}$ \textbf{do}}}
\algline[1]{\ADtwentyone{Register $K_i$ in $\mathcal K$ with {a fresh} creation ID $\mathsf{id}_{\mathsf N,i}$}}
\algline[1]{\ADtwentyone{\ADpolish{Send $\mathsf{id}_{\mathsf N,i}$ and the blind issuance response for $K_i$ to $\mathsf A$}}}
\algline{\ADtwentyone{\textbf{end for}}}

\smallskip\ADtwentyone{\textbf{Output after $\mathsf A$ unblinds both responses:}\par
$(\sigma_{\mathsf S,\mathsf{ch}},\mathsf{id}_{\mathsf N,\mathsf{ch}})$ for $N_{\mathsf{ch}}$, sent to $\mathsf B$.\par
$(\sigma_{\mathsf S,\mathsf{rm}},\mathsf{id}_{\mathsf N,\mathsf{rm}})$ for $N_{\mathsf{rm}}$, retained by $\mathsf A$.}
\end{readableprotocolbox}
\end{algorithm}

\ADtwentyone{Agent $\mathsf A$ sets $\xx_{\mathsf D}=(\mathbf{hdr}_{\mathsf D},\mathbf{req},\NF)$. \ADtwentytwo{The header follows the format of $\mathbf{hdr}_{\mathsf G}$ in Appendix~\ref{app:public}, and $\mathbf{req}$ includes a fresh transaction ID, a deadline $t_v$, and the window $[t_{\rm qs},t_{\rm qe})$.} With independent blindings, $\mathsf A$ forms $K_\Sigma$ by Eq.~\eqref{eq:joint-projection} and computes}
{\begin{equation}
\begin{aligned}
K_{\mathsf{ch}}&=\Com_{\mathsf N}(N_{\mathsf{ch}};r_{\mathsf{ch}}),&
K_{\mathsf{rm}}&=\Com_{\mathsf N}(N_{\mathsf{rm}};r_{\mathsf{rm}}).
\end{aligned}
\label{eq:delegation-attribute-links}
\end{equation}}

\phantomsection\label{eq:atten-main}%
\phantomsection\label{eq:delegation-control-link}%
\ADtwentyone{When Algorithms~\ref{prot:del} and~\ref{prot:sp} call Algorithm~\ref{prot:attributelink}, the prover forms $\mathcal W_{\rm c}$ from the credentials, their messages, and $r_\Sigma$, and $\mathcal W_{\rm a}$ from the circuit witness, extended attributes, and blindings specified by $\Gamma$. In delegation, CCL projects the source, control, and registration credentials onto $K_\Sigma$. Eq.~\eqref{eq:mto} uses $(\mathbf{id}_{\mathsf G},\varepsilon_{\mathsf G},\mathbf{id}_{\rm as})$, $d$, and the recipients' fields as extended attributes.}

\ADtwentyone{To check $d_i\le\bar d_i\le\bar d$, the circuit represents the child and change depths by $1$ and $0$ and the depth limits by $\bar d-d,\bar d_{\mathsf{ch}}-d,\bar d_{\mathsf{rm}}-d$. The maps add back $d$ authenticated by $K_\Sigma$ to recover the absolute limits and depths $(d+1,d)$. This frees a private wire for $r_{\mathsf{ch}}$ in Eq.~\eqref{eq:joint-rewrite}.}

Inside {$\mathcal R_{\mathsf{D}}$}, each output vector \revg{{$\mathbf n_{i}$}} for {$i\in\{\mathsf{ch},\mathsf{rm}\}$} satisfies the attenuation predicate {$\mathsf{Atten}(N,N_{i};t_v)=1$}, which enforces Delegate/Spend permission inclusion, merchant slot coverage, and the limit and window bounds in Algorithm~\ref{prot:del}. {Each active output slot requires an active input slot for the same merchant with either a wildcard or the same non-wildcard policy.}
\ADtwentyone{The source credential certifies the 64-bit range of $q$, and the circuit checks both output balances in 64 bits. Their sum is below $2^{65}<r$, so $q=q_{\mathsf{ch}}+q_{\mathsf{rm}}$ holds over the integers.}

\ADtwentyone{$K_\Sigma$ binds the input holder's secret to $\sigma_{\rm ctl}$. Joint pseudorandomness of $\mathsf H_{\rm ctl}$ and $\mathsf H_{\rm nf}$ under the recipient's secret prevents the delegator from predicting the child note's fresh nullifier from the note and the recipient's ID.}
Agent {$\mathsf{A}$} generates {$\mathcal T_{\mathsf{D}}$} via $\mathsf{AttributeLink.Prove}$ and submits it to $\mathsf{AN}$. \rev{On acceptance under Algorithm~\ref{prot:del}, $\mathsf{AN}$ atomically marks $\NF$ spent, registers {$K_{\mathsf{ch}}$} and {$K_{\mathsf{rm}}$} with their creation IDs, and blindly issues the two output credentials.} \ADnew{For each $i$, the issuer adds the creation ID term to the verified $K_i$. Agent $\mathsf A$ adds $r_i$ to the returned blinding to obtain a signature on $(N_i,\mathsf{id}_{\mathsf N,i})$. It} retains {$(N_{\mathsf{rm}},\allowbreak r_{\mathsf{rm}},\allowbreak \sigma_{\mathsf S,\mathsf{rm}},\allowbreak \mathsf{id}_{\mathsf N,\mathsf{rm}})$}, and sends {$(N_{\mathsf{ch}},\allowbreak r_{\mathsf{ch}},\allowbreak \sigma_{\mathsf S,\mathsf{ch}},\allowbreak \mathsf{id}_{\mathsf N,\mathsf{ch}})$} with the subtask and $\mathsf{pk}_{\mathsf W}$ to {$\mathsf{B}$} over an authenticated confidential channel. \ADnew{Each holder can prepare its next request using its own note and credentials, without the other note or the proof of the split. \ADtwentytwo{After the split, $\mathsf A$ cannot unilaterally reclaim the balance of $\mathsf B$'s child note.}}

\subsection{Spending Acceptance}
\label{sec:consumption}
An agent holding $(N,\sigma_{\mathsf S},\sigma_{\rm ctl})$ requests authorization from $\mathsf{AN}$ to spend $q_{\mathsf P}$ on merchant $\mathsf M$'s order $\mathsf{Checkout}$. \ADtwentyone{The change note $N_{\mathsf{rm}}$ carries $q_{\mathsf{rm}}=q-q_{\mathsf P}$. After checking the request window and proof, $\mathsf{AN}$ signs a pending record for wallet approval.}

\ADtwentyone{Two orders can have the same amount, asset, merchant ID, and policy ID yet differ in the items ordered or the delivery details. For an order $\mathsf{Checkout}$, merchant $\mathsf M$ sets the transaction attributes
\[\boldsymbol\tau_{\mathsf M}=(q_{\mathsf P},\allowbreak\mathbf{id}_{\rm as},\allowbreak\mathbf{id}_{\mathsf M},\allowbreak\mathbf{pol}_{\mathsf M}).\]
The order hash is $\varepsilon_{\mathsf O}=\mathsf H_{\Fr}(\mathsf{tag}_{\mathsf O},\mathsf{Checkout})$ with domain tag $\mathsf{tag}_{\mathsf O}$. The merchant signs $(\boldsymbol\tau_{\mathsf M},\varepsilon_{\mathsf O},t_{\mathsf O})$ under its long-term key $\mathsf{sk}_{\mathsf M}^{\rm id}$ to obtain $\sigma_{\mathsf M}$, where $t_{\mathsf O}$ is the order expiration time.}

After verifying \revg{{$\sigma_{\mathsf{M}}$}} against {$\mathsf{Cert}_{\mathsf{M}}$}, the agent \revg{selects a covering merchant slot {$(\widehat\alpha,\widehat{\mathbf{id}}_{\mathsf M},\widehat\omega,\widehat{\mathbf{pol}})$} of $N$, {where $\widehat\alpha$ indicates whether the slot is among the first $m_{\mathsf M}$ slots. The other fields give the merchant ID, {wildcard bit}, and policy ID.}} The agent then chooses random {$\ADnew{r_\Sigma},\allowbreak r_{\mathsf{M}},\allowbreak r_{\mathsf{O}},\allowbreak r_{\mathsf{rm}},\allowbreak r_{\mathsf{B}}\in\Fr$}, sets the statement {$\xx_{\mathsf{P}}=(\mathbf{hdr}_{\mathsf{P}},\mathbf{req},\NF)$} with spending header {$\mathbf{hdr}_{\mathsf{P}}$}, and forms the \ADnew{five request commitments} {$\mathbf K_{\mathsf P}$} listed in Algorithm~\ref{prot:sp}.

\begin{algorithm}[!t]
\caption{\rev{Spending acceptance ($\mathcal R_{\mathsf P}$).}}\label{prot:sp}
\begin{readableprotocolbox}
\textbf{Public:} $\pp_{\mathsf P},\xx_{\mathsf P},\mathbf K_{\mathsf P}=\ADnew{\mathbf K_{\mathsf P}^{\rm a}=}(\ADnew{K_\Sigma},K_{\mathsf{rm}},K_{\mathsf M},K_{\mathsf O},K_{\mathsf B})$\par
\textbf{Witness:} $\mathcal W_{\mathsf P}=\Bigl((\sigma_{\mathsf S},\sigma_{\rm ctl}),\allowbreak(N,\mathsf{id}_{\mathsf N},\mathbf s,\boldsymbol\tau_{\mathsf M},\varepsilon_{\mathsf O},N_{\mathsf{rm}}),\allowbreak(\ADnew{r_\Sigma},r_{\mathsf{rm}},r_{\mathsf M},r_{\mathsf O},r_{\mathsf B})\Bigr)$\par
\textbf{Attribute Links ($\mathcal P_{\rm CCL}\land\mathcal P_{\rm ACL}$):}
\par\noindent\hspace{0.4em}{$\left\{\begin{aligned}
&\mathbf n_{\mathsf I}^{\sigma_{\mathsf{S}}}=\mathbf n_{\mathsf I}^{\ADnew{K_\Sigma}}=\mathbf n_{\mathsf I}^{\rm G16},\quad
 \mathbf n_{\mathsf{rm}}^{\rm G16}=\mathbf n_{\mathsf{rm}}^{K_{\mathsf{rm}}},\quad
 \boldsymbol\tau_{\mathsf M}^{K_{\mathsf M}}=\boldsymbol\tau_{\mathsf M}^{\rm G16},\\
 & (q,d)^{\sigma_{\mathsf{S}}}\ADread{=(q,d)^{K_\Sigma}}=\Bigl(q_{\mathsf{rm}}^{K_{\mathsf{rm}}}+q_{\mathsf P}^{K_{\mathsf M}},\,d_{\mathsf{rm}}^{K_{\mathsf{rm}}}\Bigr)=(q,d)^{\rm G16},\\
&(\mathbf{id}_{\mathsf G},\varepsilon_{\mathsf G},\overline{\mathsf{pk}})^{\sigma_{\mathsf{S}}}=(\mathbf{id}_{\mathsf G},\varepsilon_{\mathsf G},\overline{\mathsf{pk}})^{K_{\mathsf{rm}}},\\
& \varepsilon_{\mathsf G}^{\sigma_{\mathsf{S}}}=\varepsilon_{\mathsf G}^{K_{\mathsf B}},\;
 \ADnew{K_{\mathsf O}=\Com_{\mathsf O}(\varepsilon_{\mathsf O};r_{\mathsf O})},\\
&\mathsf{id}_{\mathsf A}^{\sigma_{\mathsf{S}}}=\mathsf{id}_{\mathsf A}^{\sigma_{\rm ctl}}=\mathsf{id}_{\mathsf A}^{K_{\mathsf{rm}}},\;\;
 \mathbf s^{\sigma_{\rm ctl}}=\mathbf s^{\ADnew{K_\Sigma}}=\mathbf s^{\rm G16},\\
& \mathbf{id}_{\rm as}^{\sigma_{\mathsf{S}}}=\mathbf{id}_{\rm as}^{K_{\mathsf{rm}}}=\mathbf{id}_{\rm as}^{K_{\mathsf M}}
\end{aligned}\right.$}\par
\textbf{Circuit Constraints ({$\mathcal R_{\mathsf{P}}$}):}
\par\noindent\hspace{0.4em}{$\left\{\begin{aligned}
&q_{\mathsf{rm}}=q-q_{\mathsf P},\quad d_{\mathsf{rm}}=d,\\
& q_{\mathsf P}-1,\;q-q_{\mathsf P},\;\bar q-q_{\mathsf P}\in\{0,\ldots,2^{64}-1\},\\
&\rho_{\mathsf{rm}}\in\{0,\ldots,2^{128}-1\},\quad \mathsf{ops}_{\mathsf P}=1,\quad \ADreview{t_{\rm s}\le t_{\rm qs},\;t_{\rm qe}\le t_{\rm e}},\\
&\mathsf{Atten}(N,N_{\mathsf{rm}};t_v)=1,\quad
 \NF=\mathsf{H}_{\rm nf}(\mathsf{dom},\rho,\mathsf{id}_{\mathsf N},\mathbf s),\\
&\widehat\alpha=1,\quad \mathbf{id}_{\mathsf M}=\widehat{\mathbf{id}}_{\mathsf M},\quad
 (1-\widehat\omega)(\mathbf{pol}_{\mathsf M}-\widehat{\mathbf{pol}})=\mathbf0
\end{aligned}\right.$}\par

\par\smallskip\noindent\ADtwentyone{\textbf{Prover (Agent after verifying $\sigma_{\mathsf M}$):}}\par
\algline{Sample $\ADnew{r_\Sigma},r_{\mathsf{rm}},r_{\mathsf M},r_{\mathsf O},r_{\mathsf B}\leftarrow\Fr$}
\algline{$\NF:=\mathsf H_{\rm nf}(\mathsf{dom},\rho,\mathsf{id}_{\mathsf N},\mathbf s)$}
\algline{\ADtwentyone{Form $K_\Sigma$ from both credentials by Eq.~\eqref{eq:joint-projection}}}
\algline{\ADtwentyone{Form $K_{\mathsf{rm}}$ by Eq.~\eqref{eq:delegation-attribute-links} and $K_{\mathsf M},K_{\mathsf O},K_{\mathsf B}$ by Eq.~\eqref{eq:consume-inheritance}}}
\algline{$\mathcal T_{\mathsf P}\gets\mathsf{AttributeLink.Prove}(\pp_{\mathsf P},\xx_{\mathsf P},\mathbf K_{\mathsf P};\mathcal W_{\mathsf P})$}
\par\smallskip\noindent\textbf{Verifier ($\mathsf{AN}$):}\par
\algline{\ADtwentyone{\textbf{if} $\mathsf{AttributeLink.Verify}(\pp_{\mathsf P},\mathcal T_{\mathsf P})=0$ \textbf{then reject}}}
\algline{\ADtwentyone{\textbf{if} $\NF\in\mathcal S\cup\mathcal S_{\rm res}$ \textbf{then reject}}}
\algline{\ADtwentyone{\textbf{reject unless} $0\le t_{\rm qs}\le t_{\rm now}<t_{\rm qe}\le t_v<2^{63}$}}
\algline{\ADtwentyone{\textbf{if} $K_{\mathsf{rm}}\in\mathcal K$ \textbf{then reject}}}
\algline{\ADtwentyone{Reserve $\NF$ in $\mathcal S_{\rm res}$ and $K_{\mathsf{rm}}$ in $\mathcal K$}}
\algline{\ADtwentyone{Assign a fresh $\mathsf{id}_{\mathsf P}$ and set the approval deadline $t_{\mathsf P}>t_{\rm now}$}}
\algline{\ADtwentyone{Set $\mathbf{rec}_{\mathsf P}:=(\NF,K_{\mathsf M},K_{\mathsf O},K_{\mathsf{rm}},K_{\mathsf B})$}}
\algline{\ADtwentyone{$\sigma_{\mathsf P}\gets{\mathsf{Sign}}_{\rm AN}(\mathsf{dom},\mathsf{tag}_{\mathsf P},\mathsf{id}_{\mathsf P},\mathbf{rec}_{\mathsf P},\mathrm{Pending},t_{\mathsf P})$}}

\smallskip\ADread{\textbf{Output on acceptance:}} Signed pending record {$(\mathsf{id}_{\mathsf P},\allowbreak\mathbf{rec}_{\mathsf P},\allowbreak t_{\mathsf P},\allowbreak\sigma_{\mathsf{P}})$}; change commitment {$K_{\mathsf{rm}}$} reserved and inactive.
\end{readableprotocolbox}
\end{algorithm}

\addvspace{\smallskipamount}
\ADnew{Here $K_\Sigma$ projects the source and control credentials, and $K_{\mathsf{rm}}$ commits to the change as in Eq.~\eqref{eq:delegation-attribute-links}.} The transaction and root commitments are
{\begin{equation}\begin{gathered}
K_{\mathsf M}=\Com_{\mathsf M}(\boldsymbol\tau_{\mathsf M};r_{\mathsf{M}}),\\
K_{\mathsf O}=\Com_{\mathsf O}(\rev{\varepsilon}_{\mathsf O};r_{\mathsf{O}}),\qquad K_{\mathsf B}=\Com_{\mathsf{B}}(\rev{\varepsilon}_{\mathsf G};r_{\mathsf{B}}).
\end{gathered}
\label{eq:consume-inheritance}
\end{equation}}
\ADtwentyone{ACL binds all five commitments to one assignment. The agent supplies the order attributes $\boldsymbol\tau_{\mathsf M}$ to the circuit. The order hash and root binding enter the maps for $K_{\mathsf O}$ and $K_{\mathsf B}$ as extended attributes. Including $K_{\mathsf O}$ in the pending record binds $\sigma_{\mathsf P}$ to the order hash. The spending proof allows $\mathsf{AN}$ to verify compliance with the note's policy without learning the merchant's identity (see Section~\ref{sec:settlement} for the wallet's checks on $\sigma_{\mathsf M}$, $K_{\mathsf M}$, and $K_{\mathsf O}$).}

\phantomsection\label{eq:consume}%
\phantomsection\label{eq:consume-input-links}%
{Using \ADnew{private selection bits} over $N$'s merchant slots, \revg{{$\mathcal R_{\mathsf{P}}$}} extracts the selected slot {$(\widehat\alpha,\widehat{\mathbf{id}}_{\mathsf M},\widehat\omega,\widehat{\mathbf{pol}})$} and verifies that \rev{$\boldsymbol\tau_{\mathsf M}$} satisfies the balance, limit, and slot policy \ADnew{and that the change satisfies $\mathsf{Atten}(N,N_{\mathsf{rm}};t_v)=1$}.} The asset equality {$\mathbf{id}_{\rm as}^{\sigma_{\mathsf{S}}}=\mathbf{id}_{\rm as}^{K_{\mathsf{rm}}}=\mathbf{id}_{\rm as}^{K_{\mathsf M}}$} is enforced by \ADnew{shared coordinates in $K_\Sigma$, $K_{\mathsf{rm}}$ and $K_{\mathsf M}$}.
\rev{On accepting \revg{{$\mathcal T_{\mathsf{P}}$}} under Algorithm~\ref{prot:sp}, $\mathsf{AN}$ reserves $\NF$ and {$K_{\mathsf{rm}}$}, assigns the payment reference {$\mathsf{id}_{\mathsf P}$} and expiration {$t_{\mathsf P}$}, and signs the pending record containing} \revg{{$\mathbf{rec}_{\mathsf P}=(\NF,K_{\mathsf M},K_{\mathsf O},K_{\mathsf{rm}},K_{\mathsf B})$}}\rev{. The~change commitment {$K_{\mathsf{rm}}$} remains inactive until successful settlement.}\phantomsection\label{eq:pending}
\par\endgroup

\subsection{Wallet Approval and Settlement}
\label{sec:settlement}
Holding {$(\sigma_{\mathsf{G}},\mathsf{AD})$}, the wallet {$\mathsf{W}$} verifies the merchant order, proves root linkage for {$\mathsf{id}_{\mathsf P}$}, executes payment, and settles the state with $\mathsf{AN}$. A payment starts in $\mathrm{Pending}$, enters $\mathrm{Approved}$ after wallet approval, and \ADtwentytwo{can then move to} $\mathrm{Paid}$ or $\mathrm{Failed}$. \ADtwentyone{A pending payment moves to $\mathrm{Failed}$ when $\mathsf{AN}$ verifies the wallet's rejection or the approval deadline expires.} $\mathsf{AN}$ applies each transition at most once.

The agent forwards \rev{the signed pending record} and an HPKE ciphertext {$\mathsf{ct}_{\mathsf W}$}, encrypted for {$\mathsf{W}$} and containing {$(\mathsf{Checkout},\allowbreak\mathsf{Cert}_{\mathsf{M}},\allowbreak\mathsf{pk}_{\mathsf{M}}^{\rm id},\allowbreak\sigma_{\mathsf{M}},\allowbreak t_{\mathsf O},\allowbreak r_{\mathsf{M}},\allowbreak r_{\mathsf{O}},\allowbreak r_{\mathsf{B}})$}. After decrypting {$\mathsf{ct}_{\mathsf W}$}, {$\mathsf{W}$} verifies {$\sigma_{\mathsf{P}}$} \rev{on that record} and identifies the root whose \rev{root binding hash} satisfies {$K_{\mathsf B}=\Com_{\mathsf{B}}(\rev{\varepsilon}_{\mathsf G};r_{\mathsf{B}})$}. Next, {$\mathsf{W}$} extracts {$\boldsymbol\tau_{\mathsf M}$} {from $\mathsf{Checkout}$ and recomputes} {$\rev{\varepsilon}_{\mathsf O}=\mathsf{H}_{\Fr}({\mathsf{tag}_{\mathsf O}},\mathsf{Checkout})$}. {It verifies} the signature \revg{{$\sigma_{\mathsf{M}}$}} on {$(\boldsymbol\tau_{\mathsf M},\rev{\varepsilon}_{\mathsf O},t_{\mathsf O})$} under {$\mathsf{pk}_{\mathsf{M}}^{\rm id}$} certified by {$\mathsf{Cert}_{\mathsf{M}}$}. {It checks {that $t_{\rm now}<t_{\mathsf P}$ and} $t_{\rm now}\le t_{\mathsf O}$, {that $\mathsf{Cert}_{\mathsf M}$ names $\mathbf{id}_{\mathsf M}$ and covers $[t_{\rm now},t_{\mathsf O}]$}, and that {the payee belongs to that merchant.}} \rev{Using {$(r_{\mathsf{M}},r_{\mathsf{O}})$}, {$\mathsf{W}$} then verifies that the commitments {$K_{\mathsf M}$} and {$K_{\mathsf O}$} in the signed pending record open to {$\boldsymbol\tau_{\mathsf M}$} and {$\rev{\varepsilon}_{\mathsf O}$}, respectively, as in Eq.~\eqref{eq:consume-inheritance}.}

{\emergencystretch=2em After confirming that {$\boldsymbol\tau_{\mathsf M}$} and the order satisfy the monetary, asset, merchant, and order policy restrictions in \revg{$\mathsf{AD}$} and that the order \rev{hash} {$\rev{\varepsilon}_{\mathsf O}$} has not been approved before, {$\mathsf{W}$} forms the approval statement {$(\mathsf{dom},\allowbreak\mathrm{ApprovePayment},\allowbreak\mathsf{id}_{\mathsf P},\allowbreak K_{\mathsf B},\allowbreak\mathsf{dom}_{\mathsf U},\allowbreak t_{\mathsf U})$}. Using {$(\sigma_{\mathsf{G}},\allowbreak\boldsymbol\zeta_{\mathsf{G}},\allowbreak r_{\mathsf{B}})$}, it runs $\mathsf{CCL.Prove}$ with $\pi^{\rm a}=\perp$ to produce {$\pi_{\mathsf{W}}^{\rm c}$}. {The wallet shares the $\varepsilon_{\mathsf G}$ response between $\sigma_{\mathsf G}$ and $K_{\mathsf B}$. Since Algorithm~\ref{prot:sp} links $\sigma_{\mathsf S}$ to the same $K_{\mathsf B}$, commitment binding gives }$\rev{\varepsilon}_{\mathsf G}^{\sigma_{\mathsf{S}}}=\rev{\varepsilon}_{\mathsf G}^{K_{\mathsf B}}=\rev{\varepsilon}_{\mathsf G}^{\sigma_{\mathsf{G}}}.$
\revg{The link through $K_{\mathsf B}$ does not disclose $\varepsilon_{\mathsf G}$ to $\mathsf{AN}$, $\sigma_{\mathsf S}$ to $\mathsf W$, or $\sigma_{\mathsf G}$ to the agent. It also prevents an adversary from using a valid $\sigma_{\mathsf P}$ under one root to charge another root's budget.}\par}

$\mathsf{AN}$ verifies {$\pi_{\mathsf{W}}^{\rm c}$} via $\mathsf{CCL.Verify}$ and checks that {$K_{\mathsf B}$} matches the commitment in {$\mathbf{rec}_{\mathsf P}$}, that the payment record for {$\mathsf{id}_{\mathsf P}$} is $\mathrm{Pending}$ and unexpired, and that the disclosed {$t_{\mathsf U}$} has not passed. {Upon acceptance, $\mathsf{AN}$ records the payment as $\mathrm{Approved}$ and returns the signed acknowledgment \revg{{$\sigma_{\mathsf{W}}$}}.} \ADtwentyone{If $\mathsf W$ rejects the order, it reports $\mathrm{Failed}$ using the result proof below.}

After verifying \revg{{$\sigma_{\mathsf{W}}$}} against the same payment record, {$\mathsf{W}$} pays exactly {$(q_{\mathsf P},\mathbf{id}_{\rm as})$} to the payee named in $\mathsf{Checkout}$, at most once for each {$\mathsf{id}_{\mathsf P}$}. {The acknowledgment confirms that the reservation will remain in force until settlement.} \ADtwentytwo{The wallet reports $\mathrm{Paid}$ or $\mathrm{Failed}$ only after confirming the outcome.}

For $\omega_{\mathsf P}\in\{\mathrm{Paid},\mathrm{Failed}\}$, $\mathsf{W}$ runs $\mathsf{CCL.Prove}$ on the statement $(\mathsf{dom},\allowbreak\mathrm{PaymentResult},\allowbreak\mathsf{id}_{\mathsf P},\allowbreak K_{\mathsf B},\allowbreak\omega_{\mathsf P},\allowbreak\mathsf{dom}_{\mathsf U},\allowbreak t_{\mathsf U})$ with $\pi^{\rm a}=\perp$ and witness $(\sigma_{\mathsf G},\allowbreak\boldsymbol\zeta_{\mathsf G},\allowbreak r_{\mathsf B})$. The proof $\pi_{\mathsf F}^{\rm c}$ links $\sigma_{\mathsf G}$ to $K_{\mathsf B}$ through a shared response for $\varepsilon_{\mathsf G}$. $\mathsf{AN}$ verifies this proof and requires {$K_{\mathsf B}$} to equal the recorded commitment. It accepts $\mathrm{Paid}$ only from $\mathrm{Approved}$ and $\mathrm{Failed}$ from either $\mathrm{Pending}$ or $\mathrm{Approved}$, leaving terminal records unchanged under repeated messages. On $\mathrm{Paid}$, $\mathsf{AN}$ marks $\NF$ spent, activates {$K_{\mathsf{rm}}$}, and assigns {$\mathsf{id}_{\mathsf N,\mathsf{rm}}$}. The spending agent uses {$\mathsf{id}_{\mathsf P}$} to retrieve the creation ID and the blind issuance response for {$\sigma_{\mathsf S,\mathsf{rm}}$}, then unblinds it with {$r_{\mathsf{rm}}$}. On $\mathrm{Failed}$, $\mathsf{AN}$ releases $\NF$ and discards {$K_{\mathsf{rm}}$}. {An unapproved $\mathrm{Pending}$ payment expires at {$t_{\mathsf P}$}, whereas an $\mathrm{Approved}$ payment remains reserved until {$\mathsf{W}$} authenticates its result.}
\ADtwentytwo{Holders can use a separate read credential to retrieve receipts for spent or expired notes without changing the budget state. Appendices~\ref{app:notation} and~\ref{app:maps} specify the parameters, data layouts, protocols, and circuits, including the history query procedure.}

\section{Security Analysis}
\label{sec:security}
\ADtwentyone{Joint extraction binds both outputs of a split to one witness. We use it to prove authorization integrity and then budget conservation (Appendices~\ref{app:joint}--\ref{app:complete-budget}). We prove privacy by simulating each coalition's view from its leakage (Appendices~\ref{app:privacy} and~\ref{app:privproof}).}

\begingroup

\subsection{Soundness of Attribute Linking}\label{sec:analysis}

\begin{paperdefinition}[Joint knowledge soundness]\label{def:joint}
\ADtwentyone{\ADtwentytwo{In the model of Section~\ref{sec:model}, the adversary can submit adaptive requests but cannot see honest ACL or CCL request proofs sent to the services. For every such PPT algebraic adversary,} there is a straight-line PPT extractor. Except with negligible probability, it recovers from each accepted request by the adversary a common witness for the applicable proof and linking relations and matches each presented message vector to a signature previously delivered to that adversary.}
\end{paperdefinition}

\begin{ADrevision}
\begin{paperlemma}[Joint projection]\label{lem:joint-projection}
\ADtwentyone{Suppose the verification equations hold formally and the extractor knows prior blind issuance openings. Except with negligible probability, the formal exponent of $K_\Sigma$ in Eq.~\eqref{eq:joint-projection} contains no circuit trapdoor variables. With an ACL opening of $K_\Sigma$, the extractor matches each family's messages to a delivered signature.}
\end{paperlemma}
\begin{proof}
\ADtwentyone{Straight-line extraction gives $(u_i,v_i,\omega)$ before the opening is known. Since $\bar A_i=x_{\kappa(i)}A'_i$, $A'_i$ lies in the span of $B_{it}^{\rm sig}/(x_{\kappa(i)}+e_{it})$ over the family's delivered records $t$. The numerators use only family bases, so Eq.~\eqref{eq:joint-show} excludes circuit trapdoors from the exponent of $K_\Sigma$. Given the opening, residues at $-e_{it}$ give $v_i=u_i e_{it}$ for each record $t$ contributing to $A'_i$. The coefficient of $g_i$ forces $u_i\ne0$. Since the exponents are distinct, $e_{it}=v_i/u_i$ identifies one signature. Its message coefficients fix the attributes.}
\end{proof}

\begin{paperlemma}[\ADtwentyone{Commitment discrepancies}]\label{lem:joint-rows}
\ADtwentyone{Under the same conditions, one assignment satisfies the circuit and opens $K_\Sigma$ when present.} Let $\boldsymbol\eta$ list the formal logarithms of the commitment bases. The difference between ordinary commitment $i$ and its prescribed value has exponent $-\sum_j(\theta_j/\delta)\langle\boldsymbol\eta,T_{ij}\rangle$, where $T$ is alternating with rows in $L$ of Eq.~\eqref{eq:joint-kernel}. \ADtwentyone{If $T=0$, this assignment opens every ordinary commitment.}
\end{paperlemma}
\begin{proof}
\ADtwentyone{Read the assignment from the shifted queries in $C'$. The arithmetic terms give the QAP identity and the $\gamma$ coefficient opens $K_\Sigma$ when present. A nonzero multiple of $A$ in commitment $i$ would give a pure $\alpha$ coefficient $a_i\ne0$. The remaining $\tau$ polynomial would differ by $a_i(a-1)$ at rows $a$ and $1$. Both $a_i$ and this difference are fixed before $\mathsf H_{\rm a}$ replies, allowing at most one $a$. The query coefficients $d_i$ satisfy $Ud_i=Vd_i=Wd_i=0$ and, for a joint projection, \ADtwentytwo{$F_\Sigma d_i=0$, so $d_i\in D_0$.} Comparing $\theta_i^2$ and $\theta_i\theta_j$ gives $F_i d_i=0$ and $F_jd_i=-F_i d_j$. Taking $T_{ij}=F_jd_i$ proves the claim.}
\end{proof}

\begin{paperlemma}[Minimum additional conditions]\label{lem:joint-min}
\ADtwentyone{Fix the circuit and commitment maps. Let $T_1,\ldots,T_s$ be a basis for the alternating matrices with rows in $L$. For $\lambda\in L^*$ set $C(\lambda)_{ij}=\lambda((T_j)_{i,*})$. The minimum number of additional scalar linear conditions on $D_0$ forcing $T=0$ is the least $b$ such that a stack of $b$ matrices $C(\lambda)$ has rank $s$.}
\end{paperlemma}
\begin{proof}
\ADtwentyone{Write $T=\sum_j c_jT_j$. Pulling $\lambda$ back along $d\mapsto(F_i d)_i$ gives $C(\lambda)\mathbf c=0$ across all rows. Full column rank forces $\mathbf c=0$. Conversely, $b$ conditions on $D_0$ restrict its image in $L$ to a subspace of codimension at most $b$, the common kernel of at most $b$ functionals. If only $T=0$ remains, their stack has rank $s$. In a split, $s=4$ before projection and rewriting. Each $C(\lambda)$ has two rows, so at least two conditions are necessary. Two suffice by selecting a distinct coordinate of $t=T_{12}$ in each of the four stacked rows. Projection leaves $s=1$, and Eq.~\eqref{eq:joint-rewrite} supplies the required condition.}
\end{proof}
\end{ADrevision}

\startitems{\roman}
\begin{papertheorem}[Joint soundness of $\mathsf{AttributeLink}$]\label{thm:joint}
With the model of Section~\ref{sec:model} and setup of Section~\ref{sec:proof}, assume the AGM, {independent random oracles for the transcript hashes}, and $q$-DL with $q=2m_{\rm crs}+m_\sigma+2d_{\rm QAP}+4$. Here $m_{\rm crs}$ counts circuit key sets, $m_\sigma$ bounds issued BBS+ signatures, and $d_{\rm QAP}$ bounds QAP domain sizes. For admissible $\Gamma$, $\mathsf{AttributeLink}$ satisfies Definition~\ref{def:joint} with extracted $\mathcal W=(\mathcal W_{\rm a},\mathcal W_{\rm c})$ such that
(\nextitem{thm:joint-witness}) $\mathcal W$ satisfies $\mathcal R_{\rm CCL}$ and, when $\mathbf K^{\rm a}\ne\emptyset$, $\mathcal R_{\rm ACL}$;
(\nextitem{thm:joint-links}) attributes equated by $\mathcal R_{\rm link}^{\Gamma}$ agree across credential messages, commitment openings, and circuit wires or extended attributes; and
(\nextitem{thm:joint-issuer}) each credential message vector corresponds to a signature issued by its honest issuer and delivered to the adversary. \ADnew{For every circuit transition, the extractor recovers an opening consistent with $\mathcal W_{\rm a}$ for each original signing request.}
\end{papertheorem}

\begin{proof}
\ADtwentyone{Except with negligible probability, batch acceptance implies the individual equations (Appendix~\ref{app:joint}), which hold formally under $q$-DL. Lemma~\ref{lem:joint-projection} excludes circuit trapdoors from the formal exponent of $K_\Sigma$ before its opening is known. Lemma~\ref{lem:joint-rows} supplies that opening, completing the signature match. Admissibility enforces the links and forces $T=0$. In a split, Eq.~\eqref{eq:joint-rewrite} meets the one-condition minimum of Lemma~\ref{lem:joint-min}, so the same assignment opens both signing requests. Direct proofs yield openings through shared Schnorr equations. The extractor records openings at acceptance for use at issuance, including change issued at settlement.}
\end{proof}

\subsection{Protocol Security}
\ADtwentyone{Honest proofs verify by substitution. Fresh creation IDs and collision resistance of $\mathsf H_{\rm nf}$ exclude nullifier collisions except with negligible probability, giving Definition~\ref{def:complete} (Appendix~\ref{app:complete-budget}).}

\begin{papertheorem}[Authorization integrity and budget conservation]\label{thm:protocol-int-main}
Under the assumptions of Theorem~\ref{thm:joint}, assume collision resistance of $\mathsf{H}_{\rm ctl},\mathsf{H}_{\mathsf G},\mathsf{H}_{\Fr}$, pseudorandomness of the control and nullifier family keyed by $\mathbf s$, and EUF-CMA security of $\mathsf{AN}$, merchant, and directory signatures. Then \textsf{AnonDel} satisfies Definitions~\ref{def:authorization} and~\ref{def:budget}.
\end{papertheorem}

\begin{proof}
\ADtwentyone{Theorem~\ref{thm:joint} traces each input to a prior issuance. The source and control credentials share a holder ID, so collision resistance of $\mathsf H_{\rm ctl}$ fixes one control secret and hence one nullifier per note. If an adversary registered an honest holder's secret, extracting it would let us predict a fresh nullifier, contradicting joint pseudorandomness (Appendix~\ref{app:authproof}). The spent and reserved sets exclude reuse. The wallet checks the signed order and root against the accepted commitments.}

\ADtwentyone{For each honest root, issuance establishes the balance bounds and each transition checks them on its outputs. By induction every input satisfies these bounds. Active balances, reservations, and settled payments sum to $q_0$ \ADtwentytwo{over the integers, and each split preserves this sum.} Spending reserves the input balance and failure restores it. At successful settlement, payment and change replace the reservation, and $\mathsf{AN}$ signs the change. The wallet pays at most once per reference and reports outcomes honestly. Approved reservations cover payments awaiting settlement, so total payments cannot exceed $q_0$.}
\end{proof}

\begin{papertheorem}[Privacy]\label{thm:privacy-main}
\ADtwentyone{Assume independent random oracles for the transcript hashes, joint pseudorandomness of the control and nullifier family keyed by $\mathbf s$, pseudorandomness of $\mathsf{H}_{\mathsf G}$ keyed by $\eta_{\mathsf G}$}, indistinguishability under chosen-plaintext attack (IND-CPA) for HPKE, and fresh request identifiers. Then \textsf{AnonDel} satisfies Definition~\ref{def:privacy}. The leakage comprises coalition local data, disclosed registration and request fields, wallet ciphertext lengths, and links from handoffs, forwarding, payments, and reuse of notes or wallet public keys.
\end{papertheorem}

\begin{proof}
\ADtwentyone{For messages entering $\mathcal O$ from outside, the simulator uses the setup trapdoor for ACL and programs $\mathsf H_{\rm FS}$ for CCL. Randomized signatures retain $\bar A_i=x_{\kappa(i)}A'_i$, and fresh $r_\Sigma$ hides the projection. IND-CPA lets us replace wallet ciphertexts created outside $\mathcal O$ and forwarded by its members with encryptions of equal-length zeros. When leakage leaves an opening undetermined, perfect hiding lets the simulator sample the commitment once and derive its blinding from the stored exponent upon disclosure. Joint pseudorandomness lets it replace each outside agent's control identifier and nullifiers consistently. Keyed pseudorandomness gives one persistent pseudonym per honest root. Thus $\mathcal L_{\mathcal O}$ and simulator randomness suffice at every step.}
\end{proof}

\par\endgroup
\begingroup
\begin{table*}[!t]
\centering
\caption{\ADtwentyone{Stage totals by workload $(d,s)$ on BN254 and BLS24-509 (\textsf{-BLS}). P, V, and O give proving, verification, and online time (s). C gives communication (MB). Bold marks the lower value on each curve. \textsf{ZKM} has no separate registration stage.}}
\label{tab:workflow-stages}
\small
\setlength{\tabcolsep}{0pt}
\begin{tabular*}{\textwidth}{@{\extracolsep{\fill}}llrrrrrrrrrrrrrrrr@{}}
\toprule
 & & \multicolumn{4}{c}{$(2,2)$} & \multicolumn{4}{c}{$(4,4)$} & \multicolumn{4}{c}{$(8,8)$} & \multicolumn{4}{c}{$(16,16)$} \\
\cmidrule(l{4pt}r{2pt}){3-6} \cmidrule(l{4pt}r{2pt}){7-10} \cmidrule(l{4pt}r{2pt}){11-14} \cmidrule(l{4pt}r{2pt}){15-18}
Scheme & Stage & P & V & O & C & P & V & O & C & P & V & O & C & P & V & O & C \\
\midrule
\textsf{ZKM} & Root issuance & \ADtwentyone{0.63} & \ADtwentyone{0.02} & \ADtwentyone{0.68} & \ADtwentyone{0.032} & \ADtwentyone{0.63} & \ADtwentyone{0.02} & \ADtwentyone{0.68} & \ADtwentyone{0.032} & \ADtwentyone{0.63} & \ADtwentyone{0.02} & \ADtwentyone{0.67} & \ADtwentyone{0.032} & \ADtwentyone{0.62} & \ADtwentyone{0.02} & \ADtwentyone{0.67} & \ADtwentyone{0.032} \\
 & Delegation & \ADtwentyone{3.65} & \ADtwentyone{0.06} & \ADtwentyone{3.82} & \ADtwentyone{0.124} & \ADtwentyone{7.22} & \ADtwentyone{0.11} & \ADtwentyone{7.59} & \ADtwentyone{0.248} & \ADtwentyone{14.36} & \ADtwentyone{0.23} & \ADtwentyone{15.08} & \ADtwentyone{0.496} & \ADtwentyone{28.34} & \ADtwentyone{0.46} & \ADtwentyone{29.78} & \ADtwentyone{0.992} \\
 & Spending & \ADtwentyone{2.45} & \ADtwentyone{\textbf{0.03}} & \ADtwentyone{2.60} & \ADtwentyone{\textbf{0.064}} & \ADtwentyone{4.95} & \ADtwentyone{\textbf{0.05}} & \ADtwentyone{5.25} & \ADtwentyone{\textbf{0.127}} & \ADtwentyone{9.72} & \ADtwentyone{\textbf{0.11}} & \ADtwentyone{10.32} & \ADtwentyone{\textbf{0.254}} & \ADtwentyone{19.22} & \ADtwentyone{\textbf{0.21}} & \ADtwentyone{20.43} & \ADtwentyone{\textbf{0.509}} \\
\midrule
\textsf{AnonDel} & Registration & \ADtwentyone{0.13} & \ADtwentyone{0.02} & \ADtwentyone{0.20} & \ADtwentyone{0.005} & \ADtwentyone{0.20} & \ADtwentyone{0.03} & \ADtwentyone{0.29} & \ADtwentyone{0.008} & \ADtwentytwo{0.34} & \ADtwentyone{0.05} & \ADtwentytwo{0.49} & \ADtwentyone{0.014} & \ADtwentyone{0.61} & \ADtwentyone{0.09} & \ADtwentyone{0.89} & \ADtwentyone{0.026} \\
 & Root issuance & \ADtwentytwo{\textbf{0.10}} & \ADtwentyone{\textbf{0.01}} & \ADtwentytwo{\textbf{0.15}} & \ADtwentyone{\textbf{0.005}} & \ADtwentyone{\textbf{0.09}} & \ADtwentyone{\textbf{0.01}} & \ADtwentyone{\textbf{0.14}} & \ADtwentyone{\textbf{0.005}} & \ADtwentyone{\textbf{0.09}} & \ADtwentyone{\textbf{0.01}} & \ADtwentytwo{\textbf{0.15}} & \ADtwentyone{\textbf{0.005}} & \ADtwentyone{\textbf{0.09}} & \ADtwentyone{\textbf{0.01}} & \ADtwentyone{\textbf{0.15}} & \ADtwentyone{\textbf{0.005}} \\
 & Delegation & \ADtwentyone{\textbf{0.16}} & \ADtwentyone{\textbf{0.02}} & \ADtwentyone{\textbf{0.28}} & \ADtwentytwo{\textbf{0.011}} & \ADtwentyone{\textbf{0.33}} & \ADtwentytwo{\textbf{0.04}} & \ADtwentyone{\textbf{0.60}} & \ADtwentytwo{\textbf{0.022}} & \ADtwentyone{\textbf{0.67}} & \ADtwentyone{\textbf{0.09}} & \ADtwentytwo{\textbf{1.32}} & \ADtwentytwo{\textbf{0.044}} & \ADtwentytwo{\textbf{1.34}} & \ADtwentyone{\textbf{0.18}} & \ADtwentytwo{\textbf{3.05}} & \ADtwentytwo{\textbf{0.089}} \\
 & Spending & \ADtwentyone{\textbf{0.18}} & \ADtwentytwo{0.05} & \ADtwentyone{\textbf{0.47}} & \ADtwentytwo{0.141} & \ADtwentyone{\textbf{0.36}} & \ADtwentyone{0.11} & \ADtwentyone{\textbf{0.97}} & \ADtwentytwo{0.307} & \ADtwentytwo{\textbf{0.72}} & \ADtwentyone{0.22} & \ADtwentytwo{\textbf{2.06}} & \ADtwentytwo{0.713} & \ADtwentytwo{\textbf{1.47}} & \ADtwentyone{0.44} & \ADtwentytwo{\textbf{4.57}} & \ADtwentytwo{1.822} \\
\midrule
\textsf{Lego-CP-BLS} & Registration & \ADtwentytwo{1.81} & \ADtwentyone{0.15} & \ADtwentytwo{2.24} & \ADtwentyone{0.013} & \ADtwentytwo{3.00} & \ADtwentytwo{0.25} & \ADtwentyone{3.66} & \ADtwentyone{0.020} & \ADtwentytwo{5.32} & \ADtwentytwo{0.46} & \ADtwentytwo{6.48} & \ADtwentyone{0.035} & \ADtwentytwo{9.88} & \ADtwentytwo{0.80} & \ADtwentytwo{11.90} & \ADtwentyone{0.065} \\
 & Root issuance & \ADtwentytwo{0.84} & \ADtwentyone{0.09} & \ADtwentytwo{1.10} & \ADtwentyone{0.011} & \ADtwentyone{0.83} & \ADtwentytwo{0.10} & \ADtwentytwo{1.09} & \ADtwentyone{0.011} & \ADtwentytwo{0.82} & \ADtwentyone{0.09} & \ADtwentytwo{1.08} & \ADtwentyone{0.011} & \ADtwentytwo{0.82} & \ADtwentyone{0.09} & \ADtwentytwo{1.08} & \ADtwentyone{0.011} \\
 & Delegation & \ADtwentytwo{2.29} & \ADtwentytwo{0.32} & \ADtwentytwo{2.97} & \ADtwentytwo{0.035} & \ADtwentytwo{4.68} & \ADtwentytwo{0.66} & \ADtwentytwo{6.08} & \ADtwentytwo{0.071} & \ADtwentytwo{9.32} & \ADtwentyone{1.30} & \ADtwentytwo{12.16} & \ADtwentytwo{0.141} & \ADtwentytwo{18.68} & \ADtwentytwo{2.60} & \ADtwentytwo{24.68} & \ADtwentytwo{0.283} \\
 & Spending & \ADtwentyone{1.96} & \ADtwentytwo{0.41} & \ADtwentytwo{2.64} & \ADtwentytwo{0.172} & \ADtwentyone{3.90} & \ADtwentytwo{0.83} & \ADtwentyone{5.30} & \ADtwentytwo{0.371} & \ADtwentytwo{7.85} & \ADtwentyone{1.67} & \ADtwentytwo{10.71} & \ADtwentytwo{0.850} & \ADtwentytwo{15.67} & \ADtwentyone{3.36} & \ADtwentytwo{21.75} & \ADtwentytwo{2.133} \\
\midrule
\textsf{AnonDel-BLS} & Registration & \ADtwentytwo{\textbf{0.65}} & \ADtwentytwo{\textbf{0.10}} & \ADtwentytwo{\textbf{0.90}} & \ADtwentyone{\textbf{0.008}} & \ADtwentytwo{\textbf{1.10}} & \ADtwentyone{\textbf{0.17}} & \ADtwentytwo{\textbf{1.52}} & \ADtwentyone{\textbf{0.012}} & \ADtwentytwo{\textbf{1.85}} & \ADtwentytwo{\textbf{0.28}} & \ADtwentytwo{\textbf{2.50}} & \ADtwentyone{\textbf{0.021}} & \ADtwentytwo{\textbf{3.58}} & \ADtwentytwo{\textbf{0.57}} & \ADtwentytwo{\textbf{4.90}} & \ADtwentyone{\textbf{0.038}} \\
 & Root issuance & \ADtwentytwo{\textbf{0.35}} & \ADtwentyone{\textbf{0.04}} & \ADtwentytwo{\textbf{0.52}} & \ADtwentyone{\textbf{0.007}} & \ADtwentytwo{\textbf{0.37}} & \ADtwentyone{\textbf{0.04}} & \ADtwentytwo{\textbf{0.55}} & \ADtwentyone{\textbf{0.007}} & \ADtwentytwo{\textbf{0.35}} & \ADtwentyone{\textbf{0.04}} & \ADtwentytwo{\textbf{0.53}} & \ADtwentyone{\textbf{0.007}} & \ADtwentyone{\textbf{0.36}} & \ADtwentyone{\textbf{0.04}} & \ADtwentyone{\textbf{0.54}} & \ADtwentyone{\textbf{0.007}} \\
 & Delegation & \ADtwentytwo{\textbf{0.61}} & \ADtwentytwo{\textbf{0.10}} & \ADtwentytwo{\textbf{0.99}} & \ADtwentytwo{\textbf{0.015}} & \ADtwentytwo{\textbf{1.25}} & \ADtwentytwo{\textbf{0.19}} & \ADtwentytwo{\textbf{2.01}} & \ADtwentytwo{\textbf{0.031}} & \ADtwentytwo{\textbf{2.47}} & \ADtwentytwo{\textbf{0.40}} & \ADtwentytwo{\textbf{4.10}} & \ADtwentytwo{\textbf{0.061}} & \ADtwentytwo{\textbf{4.98}} & \ADtwentytwo{\textbf{0.77}} & \ADtwentytwo{\textbf{8.49}} & \ADtwentytwo{\textbf{0.123}} \\
 & Spending & \ADtwentytwo{\textbf{0.70}} & \ADtwentytwo{\textbf{0.21}} & \ADtwentytwo{\textbf{1.16}} & \ADtwentyone{\textbf{0.156}} & \ADtwentytwo{\textbf{1.45}} & \ADtwentyone{\textbf{0.45}} & \ADtwentytwo{\textbf{2.44}} & \ADtwentytwo{\textbf{0.338}} & \ADtwentytwo{\textbf{2.87}} & \ADtwentyone{\textbf{0.89}} & \ADtwentytwo{\textbf{4.92}} & \ADtwentytwo{\textbf{0.785}} & \ADtwentytwo{\textbf{5.85}} & \ADtwentytwo{\textbf{1.79}} & \ADtwentytwo{\textbf{10.30}} & \ADtwentytwo{\textbf{2.002}} \\
\bottomrule
\end{tabular*}
\par\noindent\ADtwentyone{\makebox[\textwidth][s]{Setup (s), PK (MB), VK (KB)\hfill \textsf{Lego-CP} \ADtwentytwo{(1.10,\,3.73,\,8.46)}\hfill \textsf{AnonDel} \ADtwentytwo{(0.97,\,1.58,\,3.17)}\hfill \textsf{Lego-CP-BLS} \ADtwentytwo{(6.26,\,11.32,\,18.42)}\hfill \textsf{AnonDel-BLS} \ADtwentytwo{(4.12,\,5.19,\,8.45)}}}
\end{table*}

\endgroup
\begingroup
\setlength{\emergencystretch}{2em}
\section{Performance Evaluation}
\label{sec:evaluation}

\begingroup
\ADtwentyone{\ADtwentytwo{We implement \textsf{ACL}, CCL, and the LegoGro16 baselines in Rust with \texttt{arkworks}~0.4. We use BN254 to compare the protocols on \textsf{ZKM}'s native curve and BLS24-509 to target about 192 bits of security~\cite{pairing192}. We fix $G_1,G_2$ on both curves. Each ACL circuit has a public input row $\tau_0$ with $V_j(\tau_0)=W_j(\tau_0)=0$ for all $j$, so Theorem~\ref{thm:joint} applies under $q_{\rm fix}$-DL with $q_{\rm fix}=\max\{6d_{\rm QAP},m_\sigma+2\}$ as shown in Appendices~\ref{app:joint} and~\ref{app:opt-sound}. We run all parties locally on four AMD EPYC~7K62 cores and report mean online times over 30 trials per setting. Total online time covers registration where applicable, root issuance, delegation, spending, and change retrieval. We exclude database commits and count bytes per delivery, including forwards.}}

\addvspace{\smallskipamount}
\ADtwentyone{A chain alternates $d$ delegations and $s$ spends ($d=s\in\{2,4,8,16\}$). Each new holder spends once, and the next split uses the settled change. On both curves, \textsf{Lego-CP} uses LegoGro16 with a separate linking proof in the same wallet protocol as \textsf{AnonDel}. On BN254 we also evaluate \textsf{ZKM}~\cite{zkmSpec} and the transparent A2A/UCP/AP2 workflow \textsf{Plain}~\cite{a2a,ucp,ap2}. \ADtwentytwo{We use \textsf{ZKM}'s native UltraHonk backend and its spending circuit, which jointly proves mandate consumption and payment.}}
\par\endgroup

\subsection{Protocol Performance}
\label{sec:eval-protocol}

\noindentparagraph{\ADtwentyone{Protocol Costs.}}
\ADtwentyone{Relative to \textsf{Lego-CP}, \textsf{AnonDel} reduces online time by \ADtwentytwo{$48.7$--$52.8\%$} on BN254 and \ADtwentytwo{$59.2$--$60.4\%$} on BLS24-509. At $(16,16)$, online times fall from \ADtwentytwo{$16.88$} to \ADtwentytwo{$8.66$}\,s and from \ADtwentytwo{$59.41$} to \ADtwentytwo{$24.24$}\,s. Delegation and spending account for \ADtwentytwo{$87.2\%$} and \ADtwentytwo{$78.6\%$} of the time saved on BN254 and BLS24-509, respectively.}
\ADtwentyone{At $(16,16)$, mean delegation requests shrink from \ADtwentytwo{$7{,}321$}\,B with \textsf{Lego-CP} to \ADtwentytwo{$1{,}315$}\,B with \textsf{AnonDel} on BN254 and from \ADtwentytwo{$12{,}275$} to \ADtwentytwo{$2{,}280$}\,B on~\mbox{BLS24-509}.}

\addvspace{\smallskipamount}
\ADtwentyone{\ADtwentytwo{Figure~\ref{fig:workflow-perf} shows that \mbox{\textsf{AnonDel}} reduces total online time by \mbox{$83.0$--$85.2\%$} relative to \textsf{ZKM} on BN254. At $d=s=16$, online time falls from $50.88$ to $8.66$\,s, but verification time rises from $0.68$ to $0.72$\,s. \textsf{AnonDel} exchanges $1.942$\,MB, compared with $1.532$\,MB for \textsf{ZKM} and $1.877$\,MB for \textsf{Plain}. \mbox{Table~\ref{tab:zkm-variants}} reports $92.65$\,s and $4.660$\,MB for \textsf{ZKM-W}, which uses external credentials and requires the wallet to approve and~settle~payments.}}

\addvspace{\smallskipamount}
\ADtwentyone{For 16 delegations, Table~\ref{tab:workflow-stages} reports \ADtwentytwo{$3.05$}\,s and \ADtwentytwo{$0.089$}\,MB for \mbox{\textsf{AnonDel}} versus $29.78$\,s and $0.992$\,MB for \textsf{ZKM}. \ADtwentytwo{In \textsf{AnonDel}, agents forward encrypted orders along the chain to the wallet. Traffic per spend rises from $67.58$\,KB at hop~1 to $160.14$\,KB at hop~16.}}

\begin{figure}[!ht]
\centering
\includegraphics[width=\columnwidth]{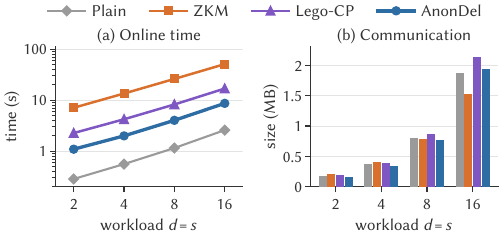}
\caption{\ADtwentyone{Chain costs on BN254 with \textsf{Plain} as a reference.}}
\label{fig:workflow-perf}
\Description{At 16 rounds, Plain, ZKM, Lego-CP, and AnonDel take 2.59, 50.88, 16.88, and 8.66 seconds and exchange 1.877, 1.532, 2.135, and 1.942 MB, respectively.}
\end{figure}

\begin{figure*}[!t]
\centering
\includegraphics[width=\textwidth]{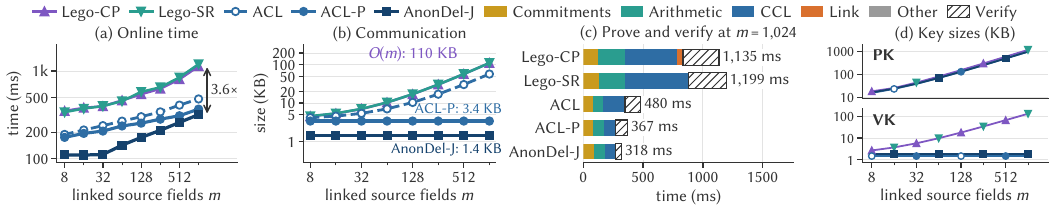}
\caption{Attribute linking on BLS24-509. \ADtwentyone{\textsf{AnonDel-J} denotes \textsf{AnonDel}'s $\mathsf{AttributeLink}$.} In (c), CCL includes local credential checks for all five schemes. Hatching marks verification time. In (d), \textsf{Lego-CP} and \textsf{Lego-SR} coincide, as do \textsf{ACL} and \textsf{ACL-P}.}
\label{fig:attr-linking}
\Description{AnonDel-J has the lowest mean online time at all eight attribute counts. Communication remains at 3,413 bytes for ACL-P and 1,413 bytes for AnonDel-J. At 1,024 attributes, AnonDel-J takes 267.40 ms to prove and 50.30 ms to verify. Panel (d) shows proving key sizes above verification key sizes. Proving keys grow in all schemes. Verification keys grow for the two LegoGro16 schemes and stay constant for ACL, ACL-P, and AnonDel-J.}
\end{figure*}

\noindentparagraph{Ablation Study.} \ADtwentyone{\textsf{AnonDel-S} projects source and control credentials separately and compresses output opening proofs. \textsf{AnonDel-R} retains the input range checks but uses joint projection and individual extraction. \ADtwentytwo{Its prover reuses the results of local credential checks, and its verifier} checks the~signatures~and~arithmetic~proof~in~one~multi-pairing.\hfil\break On BLS24-509, verification time falls by \mbox{\ADtwentytwo{$36.5$--$38.9\%$}} and online time by \mbox{\ADtwentytwo{$14.4$--$16.0\%$}} relative to \textsf{AnonDel-S} (Table~\ref{tab:abl-small}).}

\ADtwentyone{\textsf{AnonDel} reduces proving costs by reusing certified input bounds and simplifying registration, policy checks, time comparisons, and hashing. Constraint counts rise from $2{,}801$ to $3{,}709$ at root issuance but fall from $8{,}726$ to $3{,}085$ in delegation and from $7{,}118$ to~$2{,}367$~in~spending.}
\ADtwentyone{Relative to \textsf{AnonDel-R}, proving time falls by \ADtwentytwo{$31.7$--$33.7\%$} and online time by \ADtwentytwo{$22.3$--$24.1\%$}. Overall, \textsf{AnonDel} saves \ADtwentytwo{$34.2$--$35.5\%$} in online time over \textsf{AnonDel-S}.}

\noindentparagraph{Independent Outputs.} \ADtwentyone{\ADtwentytwo{The rank test meets the lower bound on all 110 layouts described in Appendix~\ref{app:eval-config}. In delegation, rewriting alone lowers the residual dimension from four to three but still requires two conditions. With joint projection alone, the residual dimension falls to one and exactly one additional condition is needed.} Eq.~\eqref{eq:joint-rewrite} supplies that condition without increasing the $3{,}085$ constraints or $2{,}957$ private wires on BLS24-509.}
\ADtwentyone{On both curves, one holder \ADtwentytwo{requests payment} and the other redelegates, each using its own note and credentials. \ADtwentytwo{$\mathsf{AN}$ accepts both requests in either order, even when one holder redelegates while the other's payment is pending.}}

\begin{table}[!t]
\centering
\caption{\ADtwentyone{Mean times over 30 ablation trials on BLS24-509. Each entry follows \textsf{AnonDel-S} $\to$ \textsf{AnonDel-R} $\to$ \textsf{AnonDel}.}}
\label{tab:abl-small}
\small
\setlength{\tabcolsep}{0pt}
\begin{tabular*}{\columnwidth}{@{\extracolsep{\fill}}cccc@{}}
\toprule
\ADtwentyone{$d{=}s$} & \ADtwentyone{Proving (s)} & \ADtwentyone{Verification (s)} & \ADtwentyone{Online (s)} \\
\midrule
\ADtwentyone{2} & \ADtwentytwo{$3.73\mkern1mu{\to}\mkern1mu 3.43\mkern1mu{\to}\mkern1mu \mathbf{2.34}$} & \ADtwentytwo{$0.71\mkern1mu{\to}\mkern1mu \mathbf{0.43}\mkern1mu{\to}\mkern1mu 0.45$} & \ADtwentytwo{$5.53\mkern1mu{\to}\mkern1mu 4.68\mkern1mu{\to}\mkern1mu \mathbf{3.60}$} \\
\ADtwentyone{4} & \ADtwentytwo{$6.72\mkern1mu{\to}\mkern1mu 6.20\mkern1mu{\to}\mkern1mu \mathbf{4.11}$} & \ADtwentytwo{$1.30\mkern1mu{\to}\mkern1mu \mathbf{0.83}\mkern1mu{\to}\mkern1mu 0.85$} & \ADtwentytwo{$9.94\mkern1mu{\to}\mkern1mu 8.51\mkern1mu{\to}\mkern1mu \mathbf{6.45}$} \\
\ADtwentyone{8} & \ADtwentytwo{$12.70\mkern1mu{\to}\mkern1mu 11.41\mkern1mu{\to}\mkern1mu \mathbf{7.64}$} & \ADtwentytwo{$2.49\mkern1mu{\to}\mkern1mu \mathbf{1.54}\mkern1mu{\to}\mkern1mu 1.60$} & \ADtwentytwo{$18.82\mkern1mu{\to}\mkern1mu 15.80\mkern1mu{\to}\mkern1mu \mathbf{12.14}$} \\
\ADtwentyone{16} & \ADtwentytwo{$24.47\mkern1mu{\to}\mkern1mu 22.12\mkern1mu{\to}\mkern1mu \mathbf{14.83}$} & \ADtwentytwo{$4.86\mkern1mu{\to}\mkern1mu \mathbf{3.02}\mkern1mu{\to}\mkern1mu 3.16$} & \ADtwentytwo{$36.89\mkern1mu{\to}\mkern1mu 31.23\mkern1mu{\to}\mkern1mu \mathbf{24.27}$} \\
\bottomrule
\end{tabular*}
\end{table}

\noindentparagraph{\ADtwentyone{Delegation Structure.}} \ADtwentyone{To model successive delegation and budget allocation across multiple branches in practice, we compare four delegation structures in Table~\ref{tab:structures}. For 16 splits and 16 payments of 100 units each, the four structures yield similar online times. Mean online times span \ADtwentytwo{$8.46$}--\ADtwentytwo{$8.66$}\,s on BN254 and $24.24$--$24.50$\,s on BLS24-509. The largest difference in traffic is $0.74$\,MB on BN254.}

\subsection{\texorpdfstring{{Attribute Linking}}{Attribute Linking} Performance}
\label{sec:eval-attr}

\leavevmode\ADtwentyone{\ADtwentytwo{On BLS24-509, we link source and control credentials for spending. We vary $m$ from 8 to 1,024 source fields, including a nonce, a creation ID and $m-2$ synthetic attributes.}} The circuit checks $m-2$ input--output equalities, the balance equation, and the public domain ID.

\textsf{Lego-CP} uses LegoGro16~\cite{legogroth16} with QAP augmentation and a separate $\mathsf{CP}_{\mathrm{link}}$ proof. \textsf{Lego-SR} opens $K_{\rm L}$ through shared Schnorr responses~\cite{proofSystem}. \ADtwentytwo{\textsf{ACL} links four of six commitments to the witness and uses shared responses for input credentials. \textsf{ACL-P} projects each credential separately, and both compress the opening proof for change. To evaluate how our projection techniques transfer to LegoGro16 and compare the two linking mechanisms under the same credential optimizations, we add \textsf{ACL-P}'s separate projections and compressed opening proof to \textsf{Lego-CP}, yielding \textsf{Lego-P}. \textsf{AnonDel-J} binds a joint projection and four ordinary commitments to one witness without a~separate~opening~proof.}

\begin{table}[!t]
\centering
\caption{\ADtwentyone{\textsf{AnonDel} delegation structures on BN254. After the first split, inputs are retained notes or payment change.}}
\label{tab:structures}
\small
\setlength{\tabcolsep}{0pt}
\begin{tabular*}{\columnwidth}{@{\extracolsep{\fill}}lrrrrr@{}}
\toprule
\ADtwentyone{Structure} & \ADtwentyone{Max depth} & \ADtwentyone{Retained} & \ADtwentyone{Change} & \ADtwentyone{Online (s)} & \ADtwentyone{C (MB)} \\
\midrule
\ADtwentyone{Chain} & \ADtwentyone{16} & \ADtwentyone{0} & \ADtwentyone{15} & \ADtwentytwo{8.66} & \ADtwentytwo{1.942} \\
\ADtwentyone{Star} & \ADtwentyone{1} & \ADtwentyone{15} & \ADtwentyone{0} & \ADtwentytwo{8.57} & \ADtwentytwo{1.201} \\
\ADtwentyone{Binary tree} & \ADtwentyone{4} & \ADtwentyone{8} & \ADtwentyone{7} & \ADtwentytwo{8.46} & \ADtwentytwo{1.362} \\
\ADtwentyone{Four chains} & \ADtwentyone{4} & \ADtwentyone{3} & \ADtwentyone{12} & \ADtwentytwo{8.66} & \ADtwentytwo{1.349} \\
\bottomrule
\end{tabular*}
\end{table}

\noindentparagraph{Online Cost.}
\ADtwentyone{After credential preparation, we time proof generation through response processing. Across all eight sizes, \textsf{AnonDel-J} takes $66.6$--$72.0\%$ less time than \textsf{Lego-CP} (Figure~\ref{fig:attr-linking}(a)). At $m=1{,}024$, it falls from $1{,}135.19$\,ms in \textsf{Lego-CP} to $479.70$\,ms in \textsf{ACL}, $367.05$\,ms in \textsf{ACL-P}, and $317.70$\,ms~in~\mbox{\textsf{AnonDel-J}}.}

\addvspace{\smallskipamount}
\ADtwentyone{\ADtwentytwo{Our LegoGro16 baselines add one constraint for each of the $2m+10$ coordinates in $K_{\rm L}$. All three \textsf{ACL} variants retain $m$ constraints by embedding the maps in the proving key. At $m=1{,}024$, Table~\ref{tab:link-structure} shows a drop from $3{,}082$ to $1{,}024$ constraints, halving the fast Fourier transform (FFT) domain from $4{,}096$ to $2{,}048$ points.}}
\ADtwentyone{Proving takes $833.56$\,ms in \textsf{Lego-CP} and $348.45$\,ms in \textsf{ACL}.}
\ADtwentyone{Verification accounts for $90.8\%$ of the $49.35$\,ms that \textsf{AnonDel-J} saves over \mbox{\textsf{ACL-P}}. \textsf{AnonDel-J} checks both signatures and the arithmetic proof in one multi-pairing. \ADtwentytwo{Figure~\ref{fig:attr-linking}(c) shows that mean verification time falls by $47.1\%$, from $95.12$ to $50.30$\,ms. Mean proving times are $271.94$\,ms for \textsf{ACL-P} and $267.40$\,ms for \textsf{AnonDel-J}.}}

\noindentparagraph{Communication.}
\ADtwentyone{\ADtwentytwo{In Figure~\ref{fig:attr-linking}(b), \textsf{Lego-CP} and \textsf{Lego-SR} send $O(m)$ responses. \textsf{Lego-CP} sends $4{,}529$\,B at $m=8$ and $110{,}193$\,B at \mbox{$m=1{,}024$}. At this size, CCL accounts for $109{,}164$\,B and $\mathsf{CP}_{\mathrm{link}}$ for $64$\,B. \textsf{ACL} sends $56{,}997$\,B at $m=1{,}024$, whereas \textsf{AnonDel-J} sends $1{,}413$\,B per round at all eight sizes, $68.8$--$98.7\%$ less than \textsf{Lego-CP}.}}

\addvspace{\smallskipamount}
\ADtwentytwo{At $m=1{,}024$, input projection alone cuts \textsf{Lego-CP} traffic to $56{,}609$\,B. With compressed opening proofs for change, \textsf{Lego-P} and \textsf{ACL-P} send $3{,}541$ and $3{,}413$\,B per round for all $m$. \textsf{AnonDel-J} sends $60.1\%$ and $58.6\%$ fewer bytes, respectively. In the separate trials reported in Table~\ref{tab:lego-p}, \textsf{ACL-P} reduces online time by $18.2$--$36.2\%$ relative to \textsf{Lego-P} and \textsf{AnonDel-J} by $39.6$--$57.7\%$.}

\begin{table}[!t]
\centering
\caption{Circuit, \ADtwentytwo{key,} and proof sizes on BLS24-509 at $m{=}1{,}024$.}
\label{tab:link-structure}
\small
\setlength{\tabcolsep}{0pt}
\begin{tabular*}{\columnwidth}{@{\extracolsep{\fill}}lrrrrrr@{}}
\toprule
Metric & \textsf{Lego-CP} & \textsf{Lego-SR} & \ADtwentytwo{\textsf{Lego-P}} & \textsf{ACL} & \textsf{ACL-P} & \ADtwentyone{\textsf{AnonDel-J}} \\
\midrule
\ADeval{Constraints} & 3,082 & 3,082 & \ADtwentytwo{3,082} & \textbf{1,024} & \textbf{1,024} & \ADeval{\textbf{1,024}} \\
\ADeval{FFT domain} & 4,096 & 4,096 & \ADtwentytwo{4,096} & \textbf{2,048} & \textbf{2,048} & \ADeval{\textbf{2,048}} \\
PK (KB) & 1,186.548 & 1,186.548 & \ADtwentytwo{1,186.548} & \textbf{990.792} & \textbf{990.792} & \ADeval{991.560} \\
VK (KB) & 132.748 & 132.748 & \ADtwentytwo{132.748} & \textbf{1.488} & \textbf{1.488} & \ADeval{1.808} \\
Aux. (KB) & 134.424 & \ADread{\textbf{0}} & \ADtwentytwo{200.216} & 65.792 & 65.792 & \ADread{\textbf{0}} \\
\midrule
\ADeval{Arithmetic (B)} & 448 & 448 & \ADtwentytwo{448} & \textbf{384} & \textbf{384} & \ADeval{\textbf{384}} \\
\ADeval{Link (B)} & 64 & \ADread{\textbf{0}} & \ADtwentytwo{64} & \ADread{\textbf{0}} & \ADread{\textbf{0}} & \ADread{\textbf{0}} \\
\ADeval{CCL (B)} & 109,164 & 109,280 & \ADtwentytwo{2,512} & 56,096 & 2,512 & \ADeval{\textbf{568}} \\
Total proof (B) & 109,676 & 109,728 & \ADtwentytwo{3,024} & 56,480 & 2,896 & \ADeval{\textbf{952}} \\
\bottomrule
\end{tabular*}
\end{table}

\noindentparagraph{Setup and Keys.}
At $m=1{,}024$, \textsf{Lego-CP} setup takes $3.78$\,s, including $2.59$\,s for the linking key. \ADtwentyone{\textsf{Lego-SR} takes $1.20$\,s without a linking key. \textsf{ACL} and \textsf{ACL-P} take $3.13$\,s each, including $0.65$\,s for output opening parameters. \textsf{AnonDel-J} needs no such parameters and takes $2.58$\,s.}

\ADtwentyone{\ADtwentytwo{In Figure~\ref{fig:attr-linking}(d), proving keys (PK) grow with $m$.} With one base per $K_{\rm L}$ coordinate, the LegoGro16 verification key (VK) grows from $2.700$ to $132.748$\,KB. VK sizes stay at $1.488$\,KB for \textsf{ACL} and \mbox{\textsf{ACL-P}} and $1.808$\,KB for \textsf{AnonDel-J}. \ADtwentytwo{At $m=1{,}024$, \textsf{AnonDel-J} reduces serialized VK size by $98.6\%$ relative to both \textsf{Lego-CP} and \textsf{Lego-P}. Direct linking and joint extraction eliminate the need for auxiliary parameters, saving $134.424$\,KB over \textsf{Lego-CP} and $200.216$\,KB over \textsf{Lego-P}.} \mbox{Table~\ref{tab:link-structure}} counts compressed opening proofs under CCL and excludes external commitments.}

\section{Conclusion}
\label{sec:conclusion}
\begingroup\setlength{\emergencystretch}{2em}
\leavevmode
\ADtwentytwo{\textsf{AnonDel} lets agents split a shared budget anonymously while the wallet controls payments. Each holder can use its own note to request payment or redelegate its share. Joint extraction from CCL and ACL yields one witness that matches the signed attributes and opens both output commitments. Our rank criterion shows that after joint projection, the delegation circuit needs exactly one additional scalar linear condition to rule out offsetting changes. We enforce it by rewriting an existing equality without adding constraints or private wires. On BN254 and BLS24-509, \textsf{AnonDel} cuts online time along delegation chains by $48.7$--$60.4\%$ relative to \textsf{Lego-CP}. On BLS24-509, the communication cost of attribute linking remains constant as the number of linked attributes grows. Future work could extend \textsf{AnonDel}'s history queries to anonymous audits of delegation chains. An auditor could verify that spending stayed within budget and complied with the original policy without learning the agents' identities or the details of individual orders. The same records could support anonymous reputation by letting agents prove past compliance when seeking new delegations.}
\par\endgroup

\clearpage
\endgroup
\bibliographystyle{ACM-Reference-Format}
\begingroup
\let\savedbibitem\bibitem
\renewcommand{\bibitem}[2][]{\def\currentbibkey{#2}\savedbibitem[#1]{#2}}
\providecommand{\bibinfo}[2]{#2}
\let\savedbibinfo\bibinfo
\renewcommand{\bibinfo}[2]{%
  \ifboolexpr{(test {\ifdefstring{\currentbibkey}{proofSystem}} and test {\ifstrequal{#1}{year}}) or (test {\ifdefstring{\currentbibkey}{pairingcurves}} and test {\ifstrequal{#1}{person}})}
    {\rev{\savedbibinfo{#1}{#2}}}{\savedbibinfo{#1}{#2}}}
\bibliography{references}
\endgroup

\appendices

\counterwithin{equation}{section}
\renewcommand{\theequation}{\Alph{section}.\arabic{equation}}
\renewcommand{\theHequation}{app.\Alph{section}.\arabic{equation}}
\renewcommand{\thesubsection}{\Alph{section}.\arabic{subsection}}
\renewcommand{\thesubsectiondis}{\Alph{section}.\arabic{subsection}}

\section{Encodings and Parameters}
\DeclareRobustCommand{\ADtrim}[1]{{\ifADmark\color{ADmathcolor}\fi#1}}
\pdfstringdefDisableCommands{\def\ADtrim#1{#1}}
\label{app:notation}

\subsection{\ADtrim{Commitment Bases}}
\ADtrim{$\mathbf s,\mathbf{id}_{\rm as},\mathbf{id}_{\rm aud},\mathbf{id}_{\mathsf M},\overline{\mathsf{pk}},\mathbf{id}_{\rm pp}$ use two 128-bit limbs each. $\mathbf{id}_{\mathsf G}$ is uniform in $\Fr^2$ and $\mathbf{pol}_j,\mathbf{pol}_{\mathsf M}\in\Fr^2$. \ADtwentytwo{We flatten tuples in field order, write $\concat$ for concatenation, and set} $\langle\mathbf H,\mathbf n\rangle=\sum_jH_jn_j$.}
For family $\kappa$, $\mathcal I_{\kappa,\rm b}$ indexes the blind fields below with bases $\mathbf H_\kappa^{\rm b}$ and blinding base $h_\kappa$. $K_{\mathsf A},K_s$ use $\Com_{\rm ctl}$. $\Com_{\mathsf N}$ uses the first 42 source bases and $h_{\mathsf S}$. Write $H_d,H_q,H_\rho,H_{\rm id},\mathbf H_{\rm pol}$ for depth, balance, nonce, creation ID and policy bases. $\Com_{\mathsf I}$ reuses $(H_\rho,H_{\rm id},\mathbf H_{\rm pol};h_{\mathsf S})$. $\Com_{\mathsf M},\allowbreak\Com_{\mathsf O},\allowbreak\Com_{\mathsf B},\allowbreak\Com_{\mathsf R}$ use independent bases for $7,1,1,6$ scalars, respectively.

\subsection{\ADtrim{Notes and Credentials}}
\label{app:layouts}

\ADtwentytwo{For $\mathbf{sl}_j=(\mathbf{id}_{\mathsf M,j},\omega_j,\mathbf{pol}_j)\in\Fr^5$ and $\mathbf w_{\rm pol}=(\bar q,\bar d,m_{\mathsf M},(\mathbf{sl}_j)_{j=0}^3)$, the 42-scalar note and its policy vector are}
\[
\begin{aligned}
 N={}&(\mathsf{tag}_{\mathsf N},\mathsf{dom},\mathbf{id}_{\mathsf G},\varepsilon_{\mathsf G},\mathbf{id}_{\rm as},d,q,\mathbf w_{\rm pol},\mathsf{id}_{\mathsf A},\overline{\mathsf{pk}},\\
 & t_{\mathsf N},\rho,\mathsf{ops}_{\mathsf N},t_{\rm s},t_{\rm e},\mathbf{id}_{\rm aud}),\\
 \mathbf n_{\rm pol}(N)={}&(\mathbf w_{\rm pol},t_{\mathsf N},\mathsf{ops}_{\mathsf N},t_{\rm s},t_{\rm e})\in\Fr^{27}.
\end{aligned}
\]
\ADtwentytwo{Merchant IDs, limits and time windows can vary by task without changing the circuit. Adding slots or fields requires new parameters only for operations whose circuits or commitment maps change. $\mathsf{AD}$ stores $q_0$ and the fields of $N_0$ except $d,q,\rho,\varepsilon_{\mathsf G}$. Underlined fields enter $K_{\mathsf U},K_{\mathsf G},K_{\mathsf A},K_{\mathsf{RI}}$ and the note commitment, respectively. $N$ excludes its creation ID.}
\begin{equation}
\begin{aligned}
\boldsymbol\zeta_{\mathsf U}&=(\mathsf{dom},\mathsf{dom}_{\mathsf U},\mathsf{tag}_{\mathsf U},\mathsf{id}_{\mathsf U},t_{\mathsf U},\underline{s_{\mathsf U}}),\\
\boldsymbol\zeta_{\mathsf G}&=(\mathsf{dom},\mathsf{dom}_{\mathsf U},\mathsf{tag}_{\mathsf G},\underline{\mathbf{id}_{\mathsf G},\mathsf{id}_{\mathsf U}},t_{\mathsf U},\underline{\varepsilon_{\mathsf G},s_{\mathsf U},\eta_{\mathsf G}}),\\
\boldsymbol\zeta_{\rm ctl}&=(\mathsf{dom},\mathsf{tag}_{\rm ctl},\mathsf{id}_{\mathsf A},\underline{\mathbf s}),\quad
\boldsymbol\zeta_{\rm reg}=(\mathsf{dom},\mathsf{tag}_{\rm reg},\mathsf{id}_{\mathsf A},\overline{\mathsf{pk}}),\\
\boldsymbol\zeta_{\mathsf{RI}}&=(\mathsf{dom},\mathsf{tag}_{\mathsf{RI}},\underline{\mathbf{id}_{\mathsf G},\varepsilon_{\mathsf G},\mathsf{id}_{\mathsf A}},\mathbf{id}_{\rm aud},\mathsf{ops}_{\mathsf R},t_{\mathsf{RI}},t_{\rm rs},t_{\rm re}),\\
\boldsymbol\zeta_{\mathsf S}&=(\underline{N},\mathsf{id}_{\mathsf N}).
\end{aligned}\label{eq:credential-layouts}
\end{equation}

\subsection{Public Inputs and Instantiation}
\label{app:public}\label{app:encoding}
In $\mathbf{hdr}_{\mathsf{op}}=(\mathbf{id}_{\mathsf C},\mathsf{dom},\mathsf{op},\mathbf{id}_{\mathsf V})$, two scalars each identify the configuration and $\Gamma$. \ADtwentytwo{Delegation and spending use $\mathbf{req}=(\mathbf{id}_{\mathsf T},t_v,t_{\rm qs},t_{\rm qe})$, where $\mathbf{id}_{\mathsf T}$ is a two-scalar transaction ID.} Let $\varepsilon_K$ hash the canonical encoding of $K$. \ADtwentytwo{The spending context hash covers all of $\mathbf{req}$, with}~$\varepsilon_{\mathsf P}=\mathsf H_{\rm ctx}(\mathbf{id}_{\mathsf C},\mathsf{dom},\mathrm{Spend},\mathbf{req})$. Separate projections and queries~use
\begin{equation}
\begin{aligned}
\xx_{\mathsf G}^{\rm a}&=\mathbf{hdr}_{\mathsf G}\concat(\ADtwentyone{\mathsf{tag}^{\rm ctx}_{\mathsf G}},\mathbf{id}_{\rm pp},\mathsf{dom}_{\mathsf U},\varepsilon_{K_{\mathsf G}},\varepsilon_{K_0}),\\
\xx_{\mathsf A}^{\rm a}&=\mathbf{hdr}_{\mathsf A}\concat(\ADtwentyone{\mathsf{tag}^{\rm ctx}_{\rm reg}},\mathsf{id}_{\mathsf A},\overline{\mathsf{pk}},\boldsymbol\chi_{\mathsf A},\mathbf{id}_{\rm ses},\mathsf{pur},t_{\mathsf A}),\\
\xx_{\mathsf D}^{\rm a}&=\mathbf{hdr}_{\mathsf D}\concat\mathbf{req}\concat(\NF,\varepsilon_{K_{\mathsf I}},\varepsilon_{K_s},\varepsilon_{K_{\mathsf{ch}}},\varepsilon_{K_{\mathsf{rm}}}),\\
\xx_{\mathsf P}^{\rm a}&=\mathbf{hdr}_{\mathsf P}\concat\mathbf{req}\concat(\NF,\varepsilon_{K_{\mathsf I}},\varepsilon_{K_s},\varepsilon_{K_{\mathsf{rm}}},\varepsilon_{K_{\mathsf M}},\varepsilon_{\mathsf P}),\\
\xx_{\mathsf R}^{\rm a}&=\mathbf{hdr}_{\mathsf R}\concat(\mathbf{id}_{\mathsf T},\mathbf{id}'_{\mathsf C},\mathsf{op}',\mathbf{id}'_{\mathsf V},\mathbf{id}'_{\mathsf T},\NF,t_{\rm qs},t_{\rm qe},\varepsilon_{K_{\mathsf R}},\varepsilon_{K_s}),
\end{aligned}\label{eq:read-public-app}
\end{equation}
$\mathbf{id}_{\rm ses},\mathsf{pur},t_{\mathsf A}$ denote session, purpose, and deadline. Primes mark the queried operation. For normalized keys, omit only $\varepsilon_K$ in the first four rows and append $a$. Equation~\eqref{eq:joint-fs} encodes $a$ via the full statement and ordered commitments that define it. Both parties recover fixed fields from the authenticated header and check encodings, sessions, and times.

BN254 and BLS24-509 target about 100 and 192 bits~\cite{pairingcurves,pairing192}. We use the positive seed in Table~5 of~\cite{pairing192}. Poseidon2 over $\Fr$ has rate 2, capacity 1, eight full and 56 partial rounds, and exponents 5 and 11, respectively~\cite{poseidon2,poseidon2params}. We assume collision resistance and keyed pseudorandomness. Hashes use distinct domains and length framing. \ADtwentytwo{At setup, we precompute the constant prefix of complete blocks for circuit hashes, preserving length, framing, and padding.} SHA-512 on canonical transcripts gives joint $a,\chi$ and separate $\lambda_\ell$ by counter-based rejection sampling. Separate projections reduce $\chi,\alpha_{\rm o},\lambda_{\rm o}$ modulo $r$.

\section{Protocol Relations}
\label{app:maps}\label{app:arith}

\subsection{CCL and Blind Issuance}
\label{app:arith-points}\label{app:credentials}\label{app:issuance}\label{app:rootmaps}

\begin{ADrevision}
\noindent\textbf{Direct and separate CCL.}
Direct CCL ($P=\emptyset$) shares responses for repeated hidden fields. \textsf{AnonDel-S} projects source and control separately in delegation and spending. Both use a transcript domain distinct from that of Algorithm~\ref{prot:ccl}.

For presentation $a$ of family $\kappa=\kappa(a)$, let $D_a,I_a,J_a$ index disclosed, projected and remaining fields. The disclosed sum is $O_a^{\rm sig}$. For $a=\iota(i)$ under an injection $\iota$ on $P$, set $\widetilde K_a=K_i=\sum_{j\in I_a}H_{\kappa,j}\zeta_{a,j}+h_\kappa r_i$ and $\widetilde r_a=r_i$. Otherwise $I_a=\emptyset$ and $(\widetilde K_a,\widetilde r_a)=(\mathbf0,0)$. Randomize as in Section~\ref{sec:proof} with $r_{a,1}=\varrho_a$, $r_{a,2}\sample\Fr$, $r_{a,3}=1/r_{a,1}$, $V_a=r_{a,1}B_a^{\rm sig}-h_\kappa r_{a,2}$ and \mbox{$\omega_a=\widetilde r_a-s_a^{\rm sig}+r_{a,2}r_{a,3}$}. Then
\end{ADrevision}
\begin{equation}
\label{eq:ccl-signature-main}
\begin{gathered}
\bar A_a-V_a=-A'_a e_a+h_\kappa r_{a,2},\\
V_a r_{a,3}+h_\kappa\omega_a-\sum\nolimits_{j\in J_a}H_{\kappa,j}\zeta_{a,j}=g_\kappa+O_a^{\rm sig}+\widetilde K_a.
\end{gathered}
\end{equation}
\begin{ADrevision}
\ADtrim{Add opening rows for unprojected commitments (Appendix~\ref{app:opt} for compressed outputs) and share linked coordinates. Write the rows as $G\boldsymbol\xi=Y$ and set $\mathsf{Sig}=(A'_a,\bar A_a,V_a)_a$. For uniform $\boldsymbol\mu\in\Fr^{m_\xi}$, set $\mathbf T=G\boldsymbol\mu$ and}
\end{ADrevision}
\begin{equation}
\chi=\mathsf{H}_{\rm FS}\bigl(\mathsf{Enc}_{\Gamma}(\xx,\mathbf K,\pi^{\rm a},\mathsf{Sig},{\mathbf Z,}\mathbf T)\bigr).
\label{eq:challenge-main}
\end{equation}
\begin{ADrevision}
\ADtrim{The encoding binds parameters, order, and $\iota$. Send $\pi^{\rm c}=(\mathsf{Sig},\mathbf Z,\mathbf T,\mathbf z)$ with $\mathbf z=\boldsymbol\mu+\chi\boldsymbol\xi$ and $\mathbf Z=\emptyset$ for direct openings. \ADtwentyone{$\mathsf{CCL.Verify}$ checks $A'_a\ne\mathbf0$ and $e(\bar A_a,G_2)=e(A'_a,X_{\kappa(a)})$ for each $a$}\ADtwentytwo{, then verifies the $m_{\rm c}$ rows in a single batch.}}
\end{ADrevision}
\begin{align}
 \sum\nolimits_j G_{\ell j}z_j&=T_\ell+\chi Y_\ell,\quad \ell\in[m_{\rm c}],\label{eq:shared-verify}\\
 \lambda_\ell&=\mathsf H_{\rm B}(\mathsf{Enc}_\Gamma(\xx,\mathbf K,\pi^{\rm a},\pi^{\rm c}),\ell),\label{eq:ccl-batch-weights}\\
 \mathbf0&=\sum\nolimits_\ell\lambda_\ell(\textstyle\sum\nolimits_j G_{\ell j}z_j-T_\ell-\chi Y_\ell).\label{eq:ccl-batch-verify}
\end{align}
\begin{ADrevision}
Projections have signed bases and zero offsets. Admissibility requires individual openings after grouping and all $\mathcal R_{\rm link}^\Gamma$ links. In \textsf{AnonDel-S}, CCL opens $K_{\mathsf A}$ at registration and $K_0,K_{\mathsf G}$ at root issuance, where ACL takes only $K_{\mathsf G}$.\par
\end{ADrevision}

\noindent\textbf{Blind issuance.}
For a blind commitment $K=\langle\mathbf H_\kappa^{\rm b},\boldsymbol\zeta_{\kappa,\rm b}\rangle+h_\kappa r_K$, the issuer verifies the proof, samples $e_\kappa\sample\Fr\setminus\{-x_\kappa\}$ and $s_{{\rm iss},\kappa}\sample\Fr$, and returns $(A_\kappa,e_\kappa,s_{{\rm iss},\kappa})$. The holder recovers $s_\kappa^{\rm sig}$.
\begin{equation}
\begin{aligned}
B_\kappa&=g_\kappa+\sum\nolimits_{j\notin\mathcal I_{\kappa,\rm b}}H_{\kappa,j}\zeta_{\kappa,j}+K+h_\kappa s_{{\rm iss},\kappa},\\
A_\kappa&=(x_\kappa+e_\kappa)^{-1}B_\kappa,\qquad s_\kappa^{\rm sig}=s_{{\rm iss},\kappa}+r_K.
\end{aligned}\label{eq:blind}
\end{equation}
{For $\sigma_{\mathsf S}$, the public sum reduces to $H_{\rm id}\mathsf{id}_{\mathsf N}$ for the fresh creation ID.}

\subsection{Output Commitments}
\label{app:delmaps}\label{app:consumemaps}
In Eq.~\eqref{eq:joint-projection}, use $\mathsf U$ at root issuance, $(\mathsf S,\mathrm{ctl},\mathrm{reg})$ at delegation and $(\mathsf S,\mathrm{ctl})$ at spending. $M_1$ for $\mathsf S$ includes the creation ID. The tag, domain, and two audience limbs are public. In \textsf{AnonDel-S}, $K_{\mathsf I}=\Com_{\mathsf I}((\rho,\mathsf{id}_{\mathsf N},\mathbf n_{\rm pol}(N));r_{\mathsf I})$ and $K_s=\Com_{\rm ctl}(\mathbf s;r_s)$ project 29 of 39 hidden source fields and both control limbs. Holder responses link $\sigma_{\mathsf S},\sigma_{\rm ctl},K_{\mathsf{rm}}$ and recipient responses link $\sigma_{\rm reg},K_{\mathsf{ch}}$.

Let $\mathbf n_{{\rm e},i}$ contain the eight root, asset and recipient coordinates in Algorithm~\ref{prot:del} with bases $\mathbf H_{\rm e}$. For public tag, domain and audience terms $O_N$, set $B_i^{\rm out}=O_N+H_d d_i+H_q q_i+\langle\mathbf H_{\rm e},\mathbf n_{{\rm e},i}\rangle$. Then
\begin{equation}
 K_i=\ADnew{B_i^{\rm out}}+\langle\mathbf H_{\rm pol},\mathbf n_{\rm pol}(N_i)\rangle+H_\rho\rho_i+h_{\mathsf S}r_i.
 \label{eq:del-maps-app}
\end{equation}
Since $(d_{\mathsf{ch}},d_{\mathsf{rm}})=(d+1,d)$, the offsets are $O_N+H_d,O_N$. The seven transaction wires in $K_{\mathsf M}$ have zero offset.

\subsection{\ADtrim{Wallet Verification}}\label{app:wallet}\label{app:settlement}\label{app:toolbinding}
\ADtrim{Before approval, $\mathsf W$ checks $t_{\rm now}<t_{\mathsf P}$ and $t_{\rm ms}\le t_{\rm now}\le t_{\mathsf O}\le t_{\rm me}$\ADtwentyone{, where $[t_{\rm ms},t_{\rm me}]$ is the validity interval of $\mathsf{Cert}_{\mathsf M}$}. Before payment it verifies $\mathsf{AN}$'s signature $\sigma_{\mathsf W}$ on $(\mathsf{dom},\mathsf{tag}_{\mathsf W},\mathsf{id}_{\mathsf P},\mathbf{rec}_{\mathsf P},\allowbreak\mathrm{Approved},t_{\mathsf P})$.}
\subsection{History Queries}
\label{sec:read}\label{app:capissue}\label{app:readmaps}\label{sec:construction-end}
The wallet checks the root and recipient against $(\mathsf{AD},\sigma_{\rm reg})$. \ADtwentytwo{After $\mathsf{AN}$ sets $t_{\mathsf{RI}}$, the wallet and $\mathsf{AN}$ check} $\boldsymbol\tau_{\mathsf{RI}}=(1,t_{\mathsf{RI}},t_{\rm rs},t_{\rm re})$ with $\mathsf{ops}_{\mathsf R}=1$ and $\max(t_{\mathsf{RI}},t_{\rm rs})\le t_{\rm re}\le t_{\mathsf U}$ in 63 bits. Direct CCL opens $K_{\mathsf{RI}}$, sharing $(\mathbf{id}_{\mathsf G},\varepsilon_{\mathsf G})$ with $\sigma_{\mathsf G}$. After verification and blind issuance, the wallet forwards $\boldsymbol\tau_{\mathsf{RI}}$ and unblinded $\sigma_{\mathsf{RI}}$ to the holder.

With $\xx_{\mathsf R}^{\rm a}$ in Eq.~\eqref{eq:read-public-app}, holders can query even spent or expired notes. CCL covers all 39 hidden source fields, opens $K_s$ to $\mathbf s$ and $K_{\mathsf R}=\Com_{\mathsf R}((\rho,\mathsf{id}_{\mathsf N},\boldsymbol\tau_{\mathsf{RI}});r_{\mathsf R})$, and enforces
\begin{equation}
\begin{gathered}
(\rho,\mathsf{id}_{\mathsf N})^{\sigma_{\mathsf S}}=(\rho,\mathsf{id}_{\mathsf N})^{K_{\mathsf R}}=(\rho,\mathsf{id}_{\mathsf N})^{\rm G16},\\
\boldsymbol\tau_{\mathsf{RI}}^{\sigma_{\mathsf{RI}}}=\boldsymbol\tau_{\mathsf{RI}}^{K_{\mathsf R}}=\boldsymbol\tau_{\mathsf{RI}}^{\rm G16},\\
(\mathbf{id}_{\mathsf G},\varepsilon_{\mathsf G})^{\sigma_{\mathsf S}}=(\mathbf{id}_{\mathsf G},\varepsilon_{\mathsf G})^{\sigma_{\mathsf{RI}}},\\
\mathsf{id}_{\mathsf A}^{\sigma_{\mathsf S}}=\mathsf{id}_{\mathsf A}^{\sigma_{\rm ctl}}=\mathsf{id}_{\mathsf A}^{\sigma_{\mathsf{RI}}},\qquad \mathbf s^{\sigma_{\rm ctl}}=\mathbf s^{K_s}=\mathbf s^{\rm G16}.
\end{gathered}\label{eq:read-attribute-link}
\end{equation}
The circuit checks $\NF$ as in Algorithm~\ref{prot:del}, $\mathsf{ops}_{\mathsf R}=1$, and $\max(t_{\mathsf{RI}},t_{\rm rs})\le t_{\rm qs}<t_{\rm qe}\le t_{\rm re}$. If the proof verifies and $0\le t_{\rm qs}\le t_{\rm now}<t_{\rm qe}<2^{63}$, $\mathsf{AN}$ returns the receipt matching the primed fields and $\NF$. The ledger stays unchanged.

\subsection{R1CS Circuit Constraints}
\label{app:merchant}\label{app:authorization}\label{app:ranges}\label{app:identity}\label{app:group}

For $2^{k+1}<r$, compare $k$-bit values by decomposing their differences. In Algorithms~\ref{prot:del} and~\ref{prot:sp}, $\mathsf{AN}$ verifies $0\le t_{\rm qs}<t_{\rm qe}\le t_v<2^{63}$. \textsf{AnonDel-S} and \textsf{AnonDel-R} repeat this check in circuit. Both transition circuits bound $t_{\rm qs}-t_{\rm s}$ and $t_{\rm e}-t_{\rm qe}$ in 63 bits and require for each output
\begin{equation}
\begin{aligned}
&\bar q_i,\,\bar q-\bar q_i\in\{0,\ldots,2^{64}-1\},\quad
\bar d-\bar d_i,\,\bar d_i-d_i\in\{0,\ldots,2^{16}-1\},\\
&t_{\mathsf N}-t_{\mathsf N,i},\,t_{\mathsf N,i}-t_v,\,t_{\mathsf N,i}-t_{{\rm e},i}\in\{0,\ldots,2^{63}-1\},\\
&\ADtwentyone{t_{{\rm s},i}-t_{\rm s},\,t_{\rm e}-t_{{\rm e},i},\,t_{{\rm e},i}-t_{{\rm s},i}}\in\{0,\ldots,2^{63}-1\}.
\end{aligned}\label{eq:atten}
\end{equation}
For $\mathsf{ops}_{\mathsf N}=2\mathsf{ops}_{\mathsf D}+4\mathsf{ops}_{\mathsf P}$, each Boolean input bit $b$ and output $b'$ satisfy $b'(b'-b)=0$. The requested bit must be set.

\begin{ADrevision}
\noindent\textbf{Reusing certified bounds.}
$\mathsf{Inv}^+$ extends $\mathsf{Inv}$ in Appendix~\ref{app:ledger} with the prescribed domain, tag, audience, and two 128-bit limbs per asset, recipient key, and merchant ID. Every note issued under the dedicated source key and configuration satisfies $\mathsf{Inv}^+$ by induction. The root check on $K_0$ establishes the base case. The 63-bit terms $t_{\rm s},t_{\rm e}-t_{\rm s},t_{\mathsf N}-t_{\rm e},2^{63}-1-t_{\mathsf N}$ sum to $2^{63}-1$ modulo $r$. Their integer sum is below $2^{65}<r$, proving the order. Theorem~\ref{thm:joint} binds inputs to delivered credentials and issuance to checked commitments, \ADtwentytwo{including deferred change, and retries preserve both bindings.}

Delegation bounds $q_{\mathsf{ch}},q-q_{\mathsf{ch}}$ in 64 bits. In spending, $q_{\mathsf P}-1$ fits in 64 bits, so $1\le q_{\mathsf P}\le2^{64}$. Adding $q_{\mathsf P}$ to either 64-bit difference $q-q_{\mathsf P}$ or $\bar q-q_{\mathsf P}$ gives less than $2^{65}<r$. Thus $q_{\mathsf P}\le\min(q,\bar q)$ over $\mathbb Z$. Each $\rho_i$ fits in 128 bits. The two 16-bit differences in Eq.~\eqref{eq:atten} plus $d_i\in\{d,d+1\}$ sum to $\bar d$ over $\mathbb Z$.
The four 63-bit differences along $t_{\rm s}\le t_{{\rm s},i}\le t_{{\rm e},i}\le t_{\mathsf N,i}\le t_{\mathsf N}$ sum to $t_{\mathsf N}-t_{\rm s}$ without wraparound since $2^{65}<r$. The other two enforce $t_{{\rm e},i}\le t_{\rm e}$ and $t_v\le t_{\mathsf N,i}$, completing the time bounds.

\noindent\textbf{Merchant slots.} In each note, the activity bits satisfy $\alpha_{-1}=1$, $\alpha_j(\alpha_j-\alpha_{j-1})=0$ for $0\le j<4$ and $m_{\mathsf M}=\sum_j\alpha_j$. Algorithm~\ref{prot:del} uses Eq.~\eqref{eq:joint-rewrite} for the input count. For wildcard $\omega$, identifier $I$ and policy $p$, require $\omega(\omega-\alpha)=0$, $(1-\alpha)I=0$ and $(1-\alpha+\omega)p=0$. For a successor slot with primed fields, private selectors satisfy
\[
\begin{array}{@{}c@{\qquad}c@{}}
 z_j(z_j-\alpha_j)=0, & \sum_j z_j=\alpha',\\
 z_j(I'-I_j)=0, & u_j=z_j(1-\omega_j),\\
 u_j(p'-p_j)=0, & \omega'\sum_j u_j=0.
\end{array}
\]
The recurrence activates exactly the first $m_{\mathsf M}$ slots. Inactive slots are zero and wildcards have zero policy. Each active output inherits both ID limbs from one active parent. A strict parent forces $u_j=1$, $p^{\prime}=p_j$, and $\omega^{\prime}=0$. Any covering parent supplies a selector. Algorithm~\ref{prot:sp} sets $\alpha^{\prime}=1$ and omits the last wildcard equation.

\end{ADrevision}
\begingroup
\subsection{Grouped Pairings}
\label{app:opt}
In \textsf{AnonDel-S}, $D_{gi}$ records membership of $K_i$ in group $g$. The groups are $(K_{\mathsf I}),\allowbreak(K_s,K_{\mathsf{ch}}),\allowbreak(K_{\mathsf{rm}})$ for delegation and $(K_{\mathsf I}),\allowbreak(K_s,K_{\mathsf{rm}},K_{\mathsf M})$ for spending. $K_{\mathsf O},K_{\mathsf B}$ stay outside ACL. Publish $[\vartheta_g]_2$ for distinct random $\vartheta_g\in\Fr^*$ and set $\theta_i=\sum_gD_{gi}\vartheta_g$. In Eq.~\eqref{eq:arith-verify} use $e(S_g,[\vartheta_g]_2)$ with $S_g=\sum_iD_{gi}(K_i-O_i(\xx^{\rm a}))$ and $C'=C-\sum_g(\vartheta_g/\delta)S_g$.

\textbf{Compressed openings.}
{\ADnew{For output $o$ in Eq.}~\eqref{eq:del-maps-app}, let $\mathbf p_o=\mathbf n_{\rm pol}(N_o)$, $h=h_{\mathsf S}$, and $\mathbf J=(\mathbf H_{\rm pol},H_\rho,h)$. Setup publishes $[\nu]_2,\nu\mathbf J$ for fresh $\nu\sample\Fr^*$ and erases $\nu$. No other $\Gone$ query uses $\nu$. With $\beta_o\sample\Fr$ and $\mathbf y_o=(\mathbf p_o,\rho_o,\beta_o)$, the prover sets $Z_o=\langle\mathbf J,\mathbf y_o\rangle$ and proves $K_o-Z_o=\ADnew{B_o^{\rm out}}+h(r_o-\beta_o)$ in CCL. For delegation, the prover hashes $\mathsf{Enc}_\Gamma(\xx,\mathbf K,\pi^{\rm a},Z_{\mathsf{ch}},Z_{\mathsf{rm}})$ to $\alpha_{\rm o}\in\Fr$ and sets}
\begin{equation}
 Z=Z_{\mathsf{ch}}+\alpha_{\rm o}Z_{\mathsf{rm}},\quad Q=\langle\nu\mathbf J,\mathbf y_{\mathsf{ch}}+\alpha_{\rm o}\mathbf y_{\mathsf{rm}}\rangle.
\label{eq:opt-output}
\end{equation}
{In spending, $Z=Z_{\mathsf{rm}}$ and $Q=\langle\nu\mathbf J,\mathbf y_{\mathsf{rm}}\rangle$. The prover sends $\mathbf Z=((Z_o)_o,Q)$ in $\pi^{\rm c}$, binding it in Eqs.~\eqref{eq:challenge-main} and~\eqref{eq:ccl-batch-weights}. Let $E$ be the left side of the grouped ACL equation divided by the right. \ADpolish{\ADtwentyone{After the CCL check in \textsf{AnonDel-S},} the verifier hashes $\mathcal T$, including $\mathbf z$, to $\lambda_{\rm o}\in\Fr$ and checks}}
$E(e(Q,G_2)/e(Z,[\nu]_2))^{\lambda_{\rm o}}=1$.
\ADtrim{Use independent random oracles for $\alpha_{\rm o},\lambda_{\rm o},\mathsf H_{\rm FS},\mathsf H_{\rm B}$. Issuance and unblinding~retain~$K_o,r_o$.}
\par\endgroup
\begin{ADrevision}
\subsection{Joint Verification}\label{app:joint-verifier}
Normalized $\Gtwo$ queries encode only $\beta/\delta,\allowbreak\gamma/\delta,1,\allowbreak\theta_j/\delta,V_j(\tau)/\delta$. For the ratio $E_{\rm a}$ of the two sides of normalized Eq.~\eqref{eq:arith-verify}, Algorithm~\ref{prot:attributelink} checks
\begin{equation}
 \ADtwentyone{E_{\rm a}\prod_i E_i^{\lambda_i^{\rm sig}}=1,\qquad E_i=\tfrac{e(\bar A_i,G_2)}{e(A'_i,X_{\kappa(i)})}.}
 \label{eq:joint-verify}
\end{equation}
At agent registration $n=0$, giving $E_{\rm a}=1$.
With the other weights fixed, a nonidentity signature residual determines at most one weight. An ACL error alone always fails, so the error is at most $1/(r-1)$ per attempt. Precomputing $e([\alpha]_1,[\beta/\delta]_2)$ leaves one final exponentiation and $3+k+n$ pairs ($4,6,8,9$ for agent registration, root issuance, delegation, and spending). Holders reuse checks only for identical parameters, family, messages, creation ID, \ADtwentytwo{and signature, while the service verifies every proof.}\par
\end{ADrevision}
\section{Ledger and Security Model}
\label{app:security-model}

\subsection{Ledger Invariant}
\label{app:ledger}
\begin{ADrevision}
The experiment's plaintext ledger $\mathsf{Ldg}$ records $(\mathsf{id}_{\mathsf N},N,\omega_{\mathsf N})$ for active, reserved or spent notes and $(\mathsf{id}_{\mathsf P},\mathsf{id}_{\mathsf N},\boldsymbol\tau_{\mathsf M},\varepsilon_{\mathsf O},N_{\mathsf{rm}},t_{\mathsf P},\omega_{\mathsf P})$ for payments. $\mathsf{Usr}$ and $\mathsf{Reg}$ store certified $(\mathsf{id}_{\mathsf U},s_{\mathsf U})$ and $(\mathsf{id}_{\mathsf A},\overline{\mathsf{pk}},\mathbf s)$. The registered $\mathbf s(N)$ determines $\NF(N,\mathsf{id}_{\mathsf N})$ by Algorithm~\ref{prot:del}. A root's tree contains all notes with its $\varepsilon_{\mathsf G}$.
$\mathsf{Inv}(N)$ holds exactly for unsigned $q,\bar q$ (64 bits), $d\le\bar d$ (16 bits), $t_{\rm s}\le t_{\rm e}\le t_{\mathsf N}$ (63 bits), $\rho$ (128 bits), $\mathsf{ops}_{\mathsf N}\in\{0,2,4,6\}$ and the slot format in Appendix~\ref{app:ranges}, where joint issuance establishes $\mathsf{Inv}^+$.
\end{ADrevision}

\begin{ADrevision}
\textit{$\mathsf{Root}(u,N)$.} For eligible $u$ in $\mathsf{Usr}$, the wallet creates an active note with fresh ID, depth zero and the public fields and binding of Section~\ref{sec:initialization}. An honest wallet enforces $\mathsf{Inv}(N)$, $q=q_0$ and $t_{\rm s}=\max(t_0,t_{\rm gs})\le t_{\rm e}\le\min(t_{\mathsf N},t_{\mathsf U})$ for approval time $t_0$ and requested start $t_{\rm gs}$.

\textit{Del and Spend.} Active inputs undergo the checks in Algorithms~\ref{prot:del} and~\ref{prot:sp}. Delegation spends the input and activates two notes with fresh IDs and a registered child recipient. Spending reserves the input and creates a pending record with fresh reference, order hash, deadline and inactive change.

\textit{Approve and Settle.} Under Section~\ref{sec:settlement}, only pending payments expire. Approval requires a pending payment, an eligible root owner and $t_{\rm now}<t_{\mathsf P}$. Only authenticated $\mathrm{Paid}$ after approval activates change with a fresh ID. Failure restores the input and discards change.

\textit{Read.} A credential issued at the eligible owner's request permits lookup by descriptor and nullifier in any note state (Appendix~\ref{sec:read}). Reads, splits, and spends are attributed to the input holder in $\mathsf{Reg}$.

For an honest root and asset, $\mathcal U$ indexes active balances $q_N$, $\mathcal P_{\rm pend}$ pending or approved reservations $q_p$ and $\mathcal P_{\rm paid}$ paid amounts $q_{\mathsf P,a}$. Conservation requires
\end{ADrevision}
\begin{equation}
q_0=\sum\nolimits_{N\in\mathcal U}q_N+\sum\nolimits_{p\in\mathcal P_{\rm pend}}q_p+\sum\nolimits_{a\in\mathcal P_{\rm paid}}q_{\mathsf P,a}.
\label{eq:invariant}
\end{equation}

\subsection{Security Experiments}
\label{app:definitions}
In $\mathsf{Exp}^{\rm int}_{\mathcal A,\mathcal E}(\lambda)$ the challenger runs setup, both services, and the directory, creating honest parties on demand. The algebraic PPT adversary $\mathcal A$ of Section~\ref{sec:model} registers the rest with $\mathsf{AS}$, which assigns distinct user IDs. From group representations, transcript queries (Section~\ref{sec:proof} and Appendices~\ref{app:credentials},~\ref{app:opt}), and challenger state, the straight-line extractor $\mathcal E$ maps accepted adversarial requests to transitions. These transitions, honest actions, and expirations form $\mathsf{Tr}$.
Definitions~\ref{def:complete} and~\ref{def:budget} use these transitions for honest executions and each honest wallet in $\mathsf{Exp}^{\rm int}$, respectively.

\addvspace{\smallskipamount}
\begingroup\noindent\textbf{Authorization integrity (Definition~\ref{def:authorization}).} For some PPT $\mathcal E$ and every such $\mathcal A$, the probability of any of the following events (output $1$) is negligible.
\startitems{\roman} {\textit{(\nextitem{def:authorization-trace}) Consistency. {$\mathcal E$ fails, an extracted transition disagrees with its request commitments or public fields, or $\mathsf{Tr}$ is invalid under $\mathsf{Ldg}$.}}}
{\textit{(\nextitem{def:authorization-holder}) Holder binding. A $\mathsf{Del}$, {$\mathsf{Spend}$, or} $\mathsf{Read}$ attributed to an honest registrant originates elsewhere.}}
{\textit{(\nextitem{def:authorization-root}) Root binding. A $\mathsf{Root}$, $\mathsf{Approve}$, wallet-authenticated {$\mathsf{Settle}$, or} $\sigma_{\mathsf{RI}}$ issuance carrying an honest user's $\varepsilon_{\mathsf G}$ originates outside that user's wallet.}}
{\textit{(\nextitem{def:authorization-payment}) Payment authenticity. {An honest wallet pays for $\mathsf{id}_{\mathsf P}$}, yet either $\mathsf{Tr}$ lacks a matching $\mathsf{Spend}$ under the same $\varepsilon_{\mathsf G}$ {or the named merchant is honest and did not sign the order.} A match requires the same reference, {amount, asset, and order} $(\boldsymbol\tau_{\mathsf M},\varepsilon_{\mathsf O})$. {The payee must belong to that merchant.}}}
\par\endgroup

\begin{ADrevision}

\addvspace{\smallskipamount}
\noindent\textbf{Privacy (Definition~\ref{def:privacy}).} The environment adaptively schedules honest commands and queries transcript oracles. At each step the real game reveals $\mathcal O$'s inputs, coins, and incoming messages. In the ideal game, $\mathsf{Sim}_{\mathcal O}$ generates parameters and service keys, keeps the trapdoors, answers queries, and simulates views from $\mathcal L_{\mathcal O}$ alone (Appendix~\ref{app:privacy}).\par
\end{ADrevision}

\subsection{Leakage Profile}
\label{app:privacy}

\ADtwentyone{The simulator in Definition~\ref{def:privacy} matches the leakage on shared keys and coins across commands. Issuance, handoff, and use share a credential record, including openings fixed by members' coins.}

{\startitems{\arabic} \noindent\emph{(L\nextitem{leak:local}) Local data.} Include each $\mathcal B$ member's inputs, legitimate outputs, coins, and keys. Merchants see orders and outcomes. Agents see $(\mathbf s,\mathsf{sk}_R)$, notes, openings, creation IDs, tasks, recipient pairs $(\mathsf{id}_{\mathsf A,\mathsf{ch}},\overline{\mathsf{pk}}_{\mathsf{ch}})$, wallet public keys and reuse, handoffs, and forwarding links. Record credential family, issuer, signed attributes, issuance, and possession, preserving $s_{\mathsf{RI}}^{\rm sig}=s_{{\rm iss},\mathsf{RI}}+r_{\mathsf{RI}}$. Forwarders see the signed pending record, persistent references, $\NF$ as in (L\ref{leak:requests}), and the length of $\mathsf{ct}_{\mathsf W}$. Use persistent uniform pseudonyms for honest wallets' $\varepsilon_{\mathsf G}$ and outside agents' $\mathsf{id}_{\mathsf A}$.}

{\noindent\emph{(L\nextitem{leak:registration}) Registration.} If $\mathsf{AS}\in\mathcal O$, include its keys, signing and session coins, $(\mathsf{dom}_{\mathsf U},\mathsf{id}_{\mathsf U},t_{\mathsf U})$ for users, and identities, $\mathsf{pk}_R$, and public inputs $\xx_{\mathsf A}^{\rm a}$ for agents (Appendix~\ref{app:public}).}

{\noindent\emph{(L\nextitem{leak:requests}) Requests.} If $\mathsf{AN}\in\mathcal O$, include its keys and signing coins, operation, public fields including headers, IDs, times, and $\mathbf{req}$, $(\mathsf{dom}_{\mathsf U},t_{\mathsf U})$ for wallets, $(\mathbf{id}_{\rm aud},\boldsymbol\tau_{\mathsf{RI}})$ at read issuance, queried operation and receipt IDs, and $(\mathsf{id}_{\mathsf P},t_{\mathsf P},\omega_{\mathsf P})$ linking payment stages. For consumed or queried notes, compute $\NF$ with $\mathbf s$ for holders in $\mathcal B$. Otherwise reuse a uniform pseudonym per note across retries and reads.}

\section{Security Proofs}
\label{app:secproofs}

\subsection{Joint Soundness of Attribute Linking}
\label{app:joint}

\ADtwentytwo{We use Theorem~\ref{thm:joint}'s assumptions in} $\mathsf{Exp}^{\rm int}$ (Appendix~\ref{app:definitions}). Recipients learn notes, openings, and credentials in honest handoffs. \ADtwentytwo{$\mathcal A$ cannot see honest request proofs sent to the services.} Formal variables are each circuit's $(\alpha,\beta,\gamma,\delta,\tau,\allowbreak\theta_1,\ldots,\theta_k)$, issuer keys $x_\kappa$ and generator logarithms $\eta_k$, counting shared generators once. Other honest scalars are constants. The AGM~\cite{agm} assigns each output $Y$, including points in oracle queries, a rational exponent $\varphi_Y$. \ADtwentytwo{The extractor represents reconstructed points via public operations} and checks repeated points against their first representations. Formal membership in a generator span means $\Fr$-linearity in its $\eta_k$.

\begin{paperlemma}[Formal Identities]\label{lem:formal}
{\textit{Let $m_{\sigma,\kappa}$ be polynomial bounds on issuances per family and $m_\sigma=\sum_\kappa m_{\sigma,\kappa}$. Set $m_{\rm DL}=q=2m_{\rm crs}+m_\sigma+2d_{\rm QAP}+4$ as in Theorem~\ref{thm:joint}. Under $q$-DL, {except with negligible probability, every pairing product or linear group equation} accepted by the verifier or reduction in $\mathsf{Exp}^{\rm int}$ holds as a rational identity.}}
\end{paperlemma}

\noindent\textit{Proof.}
For each family $\kappa$, reserve $m_{\sigma,\kappa}$ slots with independent $e_{\kappa,j}$ in issuance order. For circuits $c$, set
$\Lambda=\prod_c\gamma_c\delta_c\allowbreak\prod_{\kappa,j}(x_\kappa+e_{\kappa,j})$.
{Excluding zero denominators, repeated $e_{\kappa,j}$ within a family and forbidden trapdoor values changes the distribution negligibly. {Initial numerators have degree at most $2d_{\rm QAP}+4$ before clearing circuit denominators.} Each blind commitment precedes its issuance factor $x_\kappa+e_{\kappa,j}$. This factor multiplies earlier numerators while the new signature inherits the signed sum's numerator. {Including unused factors gives $P_X/\Lambda$ with $\deg P_X\le m_{\rm DL}$, computable without division.} Multiplying by $\Lambda$ for linear equations and $\Lambda^2$ for pairings yields a polynomial $Q$ of degree at most $2m_{\rm DL}$.}

If a checked group equation holds while $Q\ne0$, a reduction given $([z^i]_1,[z^i]_2)_{i=0}^{m_{\rm DL}}$ samples independent $a_i,b_i\sample\Fr$, sets $v_i^\ast=a_i z+b_i$, {and publishes $G_j=\nu_j\Lambda(\mathbf v^\ast)\widehat G_j$ for challenge bases $\widehat G_j$ and independent $\nu_j\sample\Fr\setminus\{0\}$, $j=1,2$. For $\Lambda(\mathbf v^\ast)\ne0$ the bases are independent uniform nonzero points. The challenge powers give $\nu_j P_X(\mathbf v^\ast)\widehat G_j$ for each source group input.} Conditional on $\mathbf v^\ast$ and $\mathcal A$'s view, $\mathbf a$ is uniform, so the leading form of $Q$ vanishes at $\mathbf a$ with probability at most $2m_{\rm DL}/r$ by Schwartz--Zippel. Factoring the nonzero polynomial $Q(\mathbf a Z+\mathbf b)$ and testing roots against $[z]_1$ recovers $z$, contradicting $q$-DL. \ADtwentytwo{\hyperref[app:fixed-generators]{Appendix~\ref*{app:opt-sound}} treats fixed $G_1,G_2$.}\hfill$\square$

\ADtwentyone{\noindent\textbf{Batch verification.}
Algorithm~\ref{prot:attributelink} errs with probability at most $1/(r-1)$ per attempt (Appendix~\ref{app:joint-verifier}).} For a fixed transcript violating Eq.~\eqref{eq:shared-verify}, uniform weights satisfy Eq.~\eqref{eq:ccl-batch-verify} with probability $1/r$. A query to Eq.~\eqref{eq:ccl-batch-weights} fixes the transcript, so the reduction can evaluate $\mathsf H_{\rm FS}$ first. A union bound over $Q_{\rm B}$ batch transcripts and $Q_{\rm V}$ verifier calls gives $(Q_{\rm B}+Q_{\rm V})/r$.

\begin{paperlemma}[\texorpdfstring{{Straight-Line}}{Straight-Line} Extraction for $\mathcal P_{\rm CCL}$]\label{lem:extract} {\textit{Let $k=m_\xi+1$ and let $Q_H$ count distinct challenge inputs, including verifier queries. For an accepted CCL proof, a straight-line solver recovers $\boldsymbol\xi\in\Fr^{m_\xi}$ satisfying $\varphi_{Y_\ell}=\sum_j\varphi_{G_{\ell j}}\xi_j$ for all $\ell$, except with probability at most $(Q_H+Q_{\rm B}+Q_{\rm V}+kq)/r$ plus the error in Lemma~\ref{lem:formal}.}}
\end{paperlemma}

\noindent\textit{Proof.} {Write $\Phi$ for entrywise formal exponents and $G=(G_{\ell j})$. The reduction checks repeats against the first representation. Lemma~\ref{lem:formal} lets us fix $\Phi(G),\Phi(\mathbf Y),\Phi(\mathbf T)$ before $\chi$. Excluding batch errors, $\Phi(\mathbf T)+\chi\Phi(\mathbf Y)=\Phi(G)\mathbf z$. If $\Phi(\mathbf Y)$ lies outside the $\Fr$-column span of $\Phi(G)$, at most one challenge satisfies this equation, giving error at~most~$Q_H/r$.

Stack evaluations of $\Lambda[\Phi(G)\mid\Phi(\mathbf Y)]$ at $k$ independent uniform points. If the columns have rank $d$ over $\Fr$, all evaluation rows together span $d$ dimensions since no nonzero polynomial of degree at most $q<r$ vanishes everywhere. Some order-$d$ minor is thus a nonzero polynomial of degree at most $dq$. Except with probability at most $kq/r$, the rank is preserved. The evaluated and formal kernels then coincide by inclusion and equal dimension. A kernel vector $(\boldsymbol\xi,-1)$ gives the solution.}\hfill$\square$

\begin{ADrevision}
\par\addvspace{\smallskipamount}
\phantomsection\label{app:joint-proof}\noindent\textbf{Proof for joint projection.}
\ADtwentytwo{Assume Lemma~\ref{lem:formal}, distinct signature exponents per family, consistent representations, and each check in Eq.~\eqref{eq:joint-verify}. Public precomputation adds no source-group queries.}

\addvspace{\smallskipamount}
\emph{What the presentation fixes.}
\ADtwentytwo{Each $\mathsf H_{\rm FS}$ query} fixes $T_\Sigma$ and the bases in Eq.~\eqref{eq:joint-show}. The verifier \ADtwentytwo{recovers $T_\Sigma$ from a single response.} Lemma~\ref{lem:extract} applied to this row yields \ADtwentytwo{$(u_i,v_i,\omega)$.}

Let $\mathcal B_{it}$ \ADtwentytwo{be} the formal exponent of the signed base in delivered record $t$ of family $\kappa(i)$. By induction, \ADtwentytwo{the extractor knows all prior blind issuance openings. The only $\Gone$} inputs depending on $x_{\kappa(i)}$ are signatures with exponents $\mathcal B_{it}/(x_{\kappa(i)}+e_{it})$. \ADtwentytwo{Since $\varphi_{\bar A_i}=x_{\kappa(i)}\varphi_{A'_i}$ is bounded at infinity in $x_{\kappa(i)}$, the part of} $\varphi_{A'_i}$ independent of $x_{\kappa(i)}$ vanishes and
\ADtrim{$\varphi_{A'_i}=\sum_t a_{it}\mathcal B_{it}/(x_{\kappa(i)}+e_{it})$.}
Before ACL extraction, Eq.~\eqref{eq:joint-show} makes $\varphi_{K_\Sigma}$ independent of this circuit's trapdoors.

\addvspace{\smallskipamount}
\emph{Common assignment.}
Write $\ell_j=\beta U_j(\tau)+\alpha V_j(\tau)+W_j(\tau)$ and let $Z$ vanish on the QAP domain. For $X\in\Gone$, \ADtwentytwo{$c_X$ lists its} shifted-query coefficients, including extension and blinding columns with zero arithmetic entries. \ADtwentytwo{Write $F_i c$ for $\langle\boldsymbol\eta,F_i c\rangle$ and similarly for $F_\Sigma$.} Then
\begin{align*}
 \varphi_X={}&X_c+X_\alpha\alpha+X_\beta\beta+X_\delta\delta+X(\tau)
     +X_\gamma/\gamma+N_X/\delta,\\
 N_X={}&\sum\nolimits_j(c_X)_j\ell_j+p_X Z-\gamma F_\Sigma c_X-\sum\nolimits_i\theta_iF_i c_X .
\end{align*}
$X_\gamma$ combines public query numerators. \ADtwentytwo{Our implementation computes the QAP quotient by differentiation. The transformed queries and the corrections for $W_j$ are linear combinations of the standard quotient queries. These combinations preserve the common factor $Z(\tau)/\delta$ and change only the coefficients of $p_X$.} Write
$B^*=\delta\varphi_{\widetilde B_2}=b_\beta\beta+b_\gamma\gamma+\sum_i b_i\theta_i+V_b(\tau)+\delta R $.
Here $R$ collects the fixed generator, issuer keys, and other independent keys, all independent of the current trapdoors. $V_b$ combines right queries. None of their linear combinations equals one since every $V_j$ vanishes at the constant row. Multiplying the arithmetic identity by $\delta$ gives
\begin{align*}
 \varphi_A B^*={}&\alpha\beta+\sum\nolimits_{j\ {\rm public}}\bar c_j\ell_j+
 \delta\varphi_{C'}+\gamma\varphi_{K_\Sigma}+\sum\nolimits_i\theta_i\varphi_{Y_i},
\end{align*}
where $\bar c$ appends $c=c_{C'}$ to the leading one and public inputs. Without a projection omit its terms throughout.

The $\alpha\beta$ coefficient at degree zero in $\delta,\gamma,\theta$ yields $A_\alpha b_\beta=1$. Compare $\delta^{-1}$ terms, first with all ordinary weights absent. Then $N_A|_{\theta=0}$ times $b_\beta\beta+b_\gamma\gamma+V_b$ is zero, so $N_A|_{\theta=0}=0$. At degree one in $\theta_i$, comparing $\beta$ equates a combination of independent generator logarithms to a polynomial in $\tau$ alone. \ADtwentytwo{Both vanish, so} $N_A=0$ and $\sum_i\theta_i N_{Y_i}=0$. At degree zero in $\delta,\theta$, the $\gamma^{-1}$ term gives $A_\gamma=0$, and the $\gamma$ term gives
$b_\gamma(A_c+A_\alpha\alpha+A_\beta\beta+A(\tau))=\varphi_{K_\Sigma}-F_\Sigma c$.
The right side is independent of $\alpha$. Hence $b_\gamma=0$ and the same $c$ opens $K_\Sigma$. The $\beta^2$ coefficient now gives $A_\beta=0$. The $\alpha$, $\beta$ and constant coefficients give
\[
\ADmathmark
\begin{gathered}
 A_\alpha V_b=\sum\nolimits_j\bar c_j V_j,\qquad
 b_\beta(A_c+A(\tau))=\sum\nolimits_j\bar c_j U_j,\\
 (A_c+A(\tau))V_b=\sum\nolimits_j\bar c_j W_j+p_{C'}Z .
\end{gathered}
\]
\ADtwentyone{Multiply the first two identities. Substituting the third and $A_\alpha b_\beta=1$ yields the QAP identity for $\bar c$. With the opening of $K_\Sigma$ now known, comparing residues at $x_{\kappa(i)}=-e_{it}$ in Eq.~\eqref{eq:joint-show} and coefficients of $g_i$ gives
$a_{it}(v_i-u_i e_{it})=0$ and $u_i\sum_t a_{it}=1$.
Thus $u_i\ne0$. Since the $e_{it}$ are distinct, exactly one record has nonzero weight. Its exponent is $v_i/u_i$ and its signature point is $u_iA'_i$. Comparing message and blinding generators recovers the disclosed and hidden messages and $s_1^{\rm sig}=r_\Sigma-\omega$. For $i>1$ the extracted extension gives $s_i^{\rm sig}$. This proves Lemma~\ref{lem:joint-projection}.}

\emph{Ordinary commitments.}
At degree one in $\theta_i$ we obtain
\ADtrim{$\varphi_{Y_i}=F_i c+b_i\varphi_A+N_{Y_i}/\delta$.}
Let $a_i$ be the pure $\alpha$ coefficient of $\varphi_{Y_i}$ at degree zero in the other circuit trapdoors. Let $\Delta_i$ be the difference in the remaining $\tau$ polynomial between the rows for $a$ and $1$. Both follow from the commitments at the first query for $a$ since neither offsets nor fixed generator combinations contribute. The two public rows yield
\ADlayout{$a_i=b_iA_\alpha$ and $\Delta_i=a_i(a-1)$.}
If any $a_i$ is nonzero, the first such index fixes one possible hash answer. Outside this event every $b_i=0$. For $d_i=c_{Y_i}$, compare the coefficients of $\theta_i$ in $\sum_i\theta_iN_{Y_i}=0$. The $\beta$ and $\alpha$ terms give $Ud_i=Vd_i=0$. The remaining arithmetic term vanishes on the QAP domain, hence $Wd_i=0$ and $p_{Y_i}=0$. The $\theta_i\gamma$ coefficient gives $F_\Sigma d_i=0$. Finally $\theta_i^2$ and $\theta_i\theta_j$ yield $T_{ii}=0$ and $T_{ij}=-T_{ji}$ for $T_{ij}=F_jd_i$. This proves Lemma~\ref{lem:joint-rows}. Admissibility gives $T=0$.

At acceptance the extractor records openings, using the challenger's state for honest requests. Equation~\eqref{eq:blind} puts the signature numerator in its family's span. \ADtwentytwo{At issuance the extractor logs the signature and any fresh creation ID.} $\mathsf{AN}$ accepts the change commitment at spending and signs it at successful settlement. Only records delivered to $\mathcal A$ \ADtwentytwo{can be presented, and retries preserve them.}

Two openings of one commitment under the same map differ by a formal zero, so their coefficients agree. This closes the induction in Theorem~\ref{thm:joint}. One extractor serves every $\mathcal A$ given public parameters, algebraic representations, oracle queries, and challenger state. Additional error is at most $1/r$ per distinct anchor input and $1/(r-1)$ per private batch attempt, including failures.

\ADtwentyone{\noindent\textbf{Normalized keys with fixed generators.} Use the base substitution and $q_{\rm fix}$ of Appendix~\ref{app:fixed-generators}.} For a normalized circuit set $\gamma=\delta g$, $\tau=\tau_0+\gamma u$, $\beta=\gamma v$ and $\theta_i=\delta t_i$ with fresh $g,u,v,t_i$. This substitution is invertible on the setup domain. The factors $V_j(\tau),W_j(\tau),Z(\tau)$ vanish at $\tau_0$ and thus contain $\gamma$, which is divisible by $\delta$. In particular $V_j(\tau)/\delta$ has degree at most $3(d_{\rm QAP}-1)-1$. The same $q_{\rm fix}$ bound applies to the actual normalized check before multiplying by $\delta$.\par
\end{ADrevision}

\begin{ADrevision}
\noindent\textbf{Direct openings and separate projections.}
For direct proofs, Lemma~\ref{lem:extract} gives a common solution of Eq.~\eqref{eq:ccl-signature-main} and the opening rows. For separate projections we use the unnormalized key.

\begin{paperlemma}[Basic ACL]\label{lem:acl}
For the unnormalized key, omit $F_\Sigma$ from $N_X$ and write
\begin{equation}
 \varphi_{B_2}=B_c+B_\beta\beta+B_\gamma\gamma+B(\tau)+B_\delta\delta+
 \sum\nolimits_i b_i\theta_i.
 \label{eq:acl-decomp}
\end{equation}
Here $B_c$ is independent of this circuit's trapdoors. The coefficients $c=c_{C'}$ satisfy the circuit. Set $\varphi_{\widehat K_i}=\varphi_{O_i(\xx^{\rm a})}+F_i c$.

Then $\varphi_{K_i}-\varphi_{\widehat K_i}=b_i\varphi_A+N_{K_i}/\delta$ and $\sum_i\theta_iN_{K_i}=0$.
\end{paperlemma}
\noindent\textit{Proof.}
In Eq.~\eqref{eq:arith-verify} use $\varphi_{B_2}$ in place of $B^*$. The same $\alpha\beta$ and $\delta^{-1}$ comparisons give $A_\alpha B_\beta=1$ and $N_A=0$. The $\gamma^{-1},\gamma,\beta^2$ coefficients give $A_\gamma=B_\gamma=A_\beta=0$. The three QAP identities now use $B_c+B(\tau)$ for $V_b$ and $B_\beta$ for $b_\beta$. The $\theta_i$ terms give the residuals.\hfill$\square$

\begin{paperlemma}[Separate presentations]\label{lem:presentation}
ACL opens each singleton projection. Each presentation matches a delivered signature.
\end{paperlemma}
\noindent\textit{Proof.}
Let $D_\delta,D_\alpha$ extract the $\delta^{-1}$ part and the pure $\alpha$ coefficient, respectively. Both vanish on credential bases and on $A'_a,\bar A_a$ by the family pairing argument above. Eq.~\eqref{eq:ccl-signature-main} first makes them vanish on $V_a$, then on $\widetilde K_a$. Hence $N_{K_i}=b_i=0$ for each singleton projection by Lemma~\ref{lem:acl}. Eliminating $V_a$ gives
\begin{gather}
 \ADmathmark (x_\kappa+\widehat e_a)\widehat r_{a,3}\varphi_{A'_a}=B_a^\ast,\label{eq:bbs-formal}\\
 \ADmathmark B_a^\ast=\eta_g+\varphi_{O_a^{\rm sig}}+\sum\nolimits_{j\in J_a}\widehat\zeta_{a,j}\eta_j
 +(\widehat r_{a,2}\widehat r_{a,3}-\widehat\omega_a)\eta_h+\varphi_{\widetilde K_a}.\notag
\end{gather}
Hats denote extracted scalars and $\eta_g,\eta_h,\eta_j$ denote family base exponents. The coefficient of $\eta_g$ is one, so $\widehat r_{a,3}\ne0$. The distinct poles $-e$ identify the delivered record with $e=\widehat e_a$ and signature point $\widehat r_{a,3}A'_a$. Its message coefficients and blinding $\widetilde r_a+\widehat r_{a,2}\widehat r_{a,3}-\widehat\omega_a$ agree with the recovered opening.\hfill$\square$

For unprojected rows the extracted opening lies in the generator span, so both operators annihilate the residuals. Admissibility and shared coordinates give $\mathcal R_{\rm link}^\Gamma$. Appendix~\ref{app:opt-sound} treats grouping. Without ACL only signature and opening equations remain.\par
\end{ADrevision}
\subsection{Authorization Security}
\label{app:authproof}

\begin{papertheorem}[Authorization integrity]\label{thm:authorization} {\textit{Under the assumptions of Theorem~\ref{thm:protocol-int-main}, the protocol satisfies Definition~\ref{def:authorization}. The family keyed by uniform $\mathbf s\in\{0,\ldots,2^{128}-1\}^2$ returns $\mathsf{H}_{\rm ctl}(\mathsf{dom},\ADtwentyone{\mathsf{tag}^{\rm ctx}_{\rm ctl}},\mathbf s)$ on a fixed input and $\mathsf{H}_{\rm nf}(\mathsf{dom},\rho,\mathsf{id}_{\mathsf N},\mathbf s)$ on $(\rho,\mathsf{id}_{\mathsf N})$.}}
\end{papertheorem}

\noindent\textit{Proof.} {For every $\mathcal A$, the extractor of Theorem~\ref{thm:joint} processes accepted requests in order. It updates $\mathsf{Usr},\mathsf{Reg}$ at registration, reads the root from $K_0,\sigma_{\mathsf U}$ and inputs from $\sigma_{\mathsf S}$, and logs approvals, settlements, and reads. Commitments yield notes, transaction attributes, \ADtwentytwo{and order hashes, while the pending record provides} $(\mathsf{id}_{\mathsf P},t_{\mathsf P})$.}

{\ADtwentyone{\emph{(\ref{def:authorization-trace}) Consistency.}} Theorem~\ref{thm:joint} enforces the circuit relations and binds each transition to its request, including the root link in Eq.~\eqref{eq:root-link} and child recipient in $\mathsf{Reg}$. Each $(N,\mathsf{id}_{\mathsf N})$ in $\sigma_{\mathsf S}$ comes from a prior root, {delegation, or paid settlement}. {Theorem~\ref{thm:joint} binds $\mathbf n_{\mathsf I}$ and $\mathbf s$ to the same witness.} Since $\sigma_{\mathsf S}$ and $\sigma_{\rm ctl}$ share $\mathsf{id}_{\mathsf A}$, registration and collision resistance of $\mathsf H_{\rm ctl}$ give $\mathbf s=\mathbf s(N)$. Thus $\NF=\NF(N,\mathsf{id}_{\mathsf N})$, and $\NF\notin\mathcal S\cup\mathcal S_{\rm res}$ ensures an active input for delegation or spending. $\mathsf{AN}$ enforces the time and payment state checks. {\ADtwentyone{By Theorem~\ref{thm:joint} and Lemma~\ref{lem:formal},} the openings of the recorded $K_{\mathsf B}$ agree on $\varepsilon_{\mathsf G}$ across $\sigma_{\mathsf S}$ and $\sigma_{\mathsf G}$. Equation}~\eqref{eq:read-attribute-link} links $(\mathbf{id}_{\mathsf G},\varepsilon_{\mathsf G})$ across $\sigma_{\mathsf S},\sigma_{\mathsf{RI}}$ for reads.}

{\ADtwentyone{\emph{(\ref{def:authorization-holder}) Holder binding.}} Since an honest agent keeps $\sigma_{\rm ctl}$ private, an unauthorized request requires another registration of its $\mathsf{id}_{\mathsf A}$. A different extracted secret gives an $\mathsf H_{\rm ctl}$ collision. \ADtwentyone{For a fixed honest agent, the reduction obtains its ID and nullifiers from one domain-separated oracle. Delegators receive a registration credential on the ID and recipient key. Since the control credential, its commitment, and honest proofs stay private, the reduction simulates visible records without the secret. It retains secrets extracted from adversarial registrations, including those preceding the honest registration. At the first matching adversarial ID, it compares the oracle's output on a fresh nullifier input with the value computed from the extracted secret. The same secret always gives equality in the real family. For a random function the conditional probability is $1/r$. Take a union bound over honest agents.}}

{\ADtwentyone{\emph{(\ref{def:authorization-root}) Root binding.}} Reproducing an honest $\varepsilon_{\mathsf G}$ under a different $\mathsf{id}_{\mathsf U}$ collides in $\mathsf H_{\mathsf G}$ because $\mathbf{ctx}_{\mathsf G}$ includes $\mathsf{id}_{\mathsf U}$. \ADtwentyone{For the same ID, only the honest wallet receives $\sigma_{\mathsf U}$ and $\sigma_{\mathsf G}$. Theorem~\ref{thm:joint} therefore binds root issuance, approval, wallet-authenticated settlement, and read credential issuance to that wallet.}}

{\ADtwentyone{\emph{(\ref{def:authorization-payment}) Payment authenticity.}} Unforgeability of $\sigma_{\mathsf P}$ gives an accepted $\mathsf{Spend}$ for $\mathsf{id}_{\mathsf P}$. {By Lemma~\ref{lem:formal}, the openings of $K_{\mathsf M}$, $K_{\mathsf O}$, and $K_{\mathsf B}$ checked by the wallet bind the same transaction, order hash, and root.} The certificate and payee checks identify the merchant. For an honest merchant, signature unforgeability for the directory and merchant authenticates the order, {and collision resistance of $\mathsf H_{\Fr}$ binds $\varepsilon_{\mathsf O}$ to $\mathsf{Checkout}$.\hfill$\square$}}

\begin{ADrevision}
\noindent\textbf{Independent use after a split.}
Each holder uses its own note, creation ID, source and control credentials, secret, and new inputs in Algorithms~\ref{prot:del} and~\ref{prot:sp}. With distinct nullifiers, fresh references, eligibility in either order, and no state conflicts, updates commute up to renaming fresh IDs. Payment reserves its input until resolution.\par
\end{ADrevision}
\subsection{Completeness and Conservation}\label{app:complete-budget}
\begin{papertheorem}[Completeness]\label{thm:complete} \textit{If $\mathsf{H}_{\rm nf}$ is collision resistant, the protocol satisfies Definition~\ref{def:complete}.}
\end{papertheorem}

\noindent\textit{Proof.} Honest witnesses satisfy Algorithms~\ref{prot:acl}--\ref{prot:sp}. The $C'$ correction cancels commitment pairings in Eq.~\eqref{eq:arith-verify}. Substitution gives Eqs.~\eqref{eq:joint-show}, \eqref{eq:joint-verify}, \eqref{eq:ccl-signature-main} and, after unblinding, \eqref{eq:blind}. Valid orders pass the checks in Appendix~\ref{app:wallet}. For active notes $\NF\in\mathcal S\cup\mathcal S_{\rm res}$ implies an $\mathsf H_{\rm nf}$ collision across distinct creation IDs. Fresh commitments collide with $\mathcal K$ with negligible probability.\hfill$\square$

\startitems{\alph} \begin{paperlemma}[Ledger Invariant]\label{lem:ledger} \textit{In a valid trace, fix an honest root with budget $q_0$ whose $\varepsilon_{\mathsf G}$ appears in no other $\mathsf{Root}$ transition. Then (\nextitem{lem:ledger-wellformed}) every note in its tree satisfies $\mathsf{Inv}$, (\nextitem{lem:ledger-conservation}) Eq.~\eqref{eq:invariant} holds over $\mathbb Z$, and (\nextitem{lem:ledger-bound}) $\mathrm{Approved}$ and $\mathrm{Paid}$ amounts $q_{\mathsf P}$ in the tree total at most $q_0$.}
\end{paperlemma}

\noindent\textit{Proof.} Initially the sole note satisfies $\mathsf{Inv}$ with $q=q_0$. Algorithms~\ref{prot:del}--\ref{prot:sp} preserve the bounds and slot constraints by Appendix~\ref{app:ranges}, proving~(\ref{lem:ledger-wellformed}) by induction. Since balances fit in 64 bits and $2^{65}<r$, delegation preserves $q=q_{\mathsf{ch}}+q_{\mathsf{rm}}$ over $\mathbb Z$. In Eq.~\eqref{eq:invariant}, spending reserves $q$, approval keeps it reserved and failure restores it. Successful settlement replaces it with $q-q_{\mathsf P}$ active and $q_{\mathsf P}$ paid. This proves~(\ref{lem:ledger-conservation}), hence~(\ref{lem:ledger-bound}) by nonnegativity and $0<q_{\mathsf P}\le q_p$.\hfill$\square$

\begin{papertheorem}[Budget conservation]\label{thm:budget} \ADnew{Under the assumptions of Theorem~\ref{thm:authorization}, Definition~\ref{def:budget} holds.}
\end{papertheorem}

\noindent\textit{Proof.} {Except with negligible probability, $\mathsf{Exp}^{\rm int}=0$ and honest roots have distinct $\varepsilon_{\mathsf G}$ by freshness of $(\mathbf{id}_{\mathsf G},\eta_{\mathsf G})$ and collision resistance. The wallet pays at most once per $\mathsf{id}_{\mathsf P}$ after verifying $\sigma_{\mathsf W}$ on its approved record. Excluding event~(\ref{def:authorization-root}), only that wallet can settle it. It never reports failure after success. \ADreview{At any trace prefix, let $X$ be the amount the wallet has paid under this root and $A,P$ the sums of $q_{\mathsf P}$ over its $\mathrm{Approved}$ and $\mathrm{Paid}$ records, respectively. Amounts already paid but awaiting settlement account for $X-P$, so $0\le X-P\le A$. Lemma~\ref{lem:ledger}(\ref{lem:ledger-bound}) gives $X\le P+A\le q_0$.}\hfill$\square$}

\subsection{Privacy}
\label{app:privproof}

\noindent\textit{Proof of Theorem~\ref{thm:privacy-main}.} \ADtwentytwo{We use the family in Theorem~\ref{thm:authorization} and the root hash $\mathsf H_{\mathsf G}$ keyed by uniform $\eta_{\mathsf G}$.} {The inputs, {coins, and incoming messages} of $\mathcal O$ determine its outgoing messages. Starting from the real game \setcounter{proofgame}{-1}\newproofgame{game:real}, change only incoming messages from outside $\mathcal O$, retaining consistent replacements for commitments, $\varepsilon_{\mathsf G},\mathsf{id}_{\mathsf A},\NF,\mathsf{id}_{\mathsf P}$ and updating proofs when statements change.}
\par\noindent{\newproofgame{game:ccl}.\enspace \ADtwentyone{For each new CCL proof, sample uniform $\chi$ and $\mathbf z$ independently, with one response per distinct coordinate. For direct proofs and separate projections, set $\mathbf T=G\mathbf z-\chi Y$ and sample $\mathsf H_{\rm B}$ lazily. For a joint projection, reconstruct $T_\Sigma=\langle\mathbf G,\mathbf z\rangle-\chi Y$ as in Algorithm~\ref{prot:ccl}. Program $\mathsf H_{\rm FS}$ to $\chi$ in Eq.~\eqref{eq:challenge-main} or~\eqref{eq:joint-fs}, respectively. Translation by $\chi\boldsymbol\xi$ preserves the joint law. A fresh mask makes one first-message coordinate uniform, using $h_1^{\rm sig}$ for the joint row. With $m_\pi$ simulated proofs and at most $Q_\chi$ other challenge queries including coalition and verifier queries, programming hits an occupied input with probability at most $(m_\pi Q_\chi+\binom{m_\pi}{2})/r$.}}\par
\par\noindent{\newproofgame{game:acl}.\enspace \ADtwentyone{Sample independent $a',b'\sample\Fr$ and set $A=[a']_1$. For the unnormalized key, set $B_2=[b']_2$ and solve Eq.~\eqref{eq:arith-verify} for $C'$ with the trapdoor. For the normalized key, set $\widetilde B_2=[b']_2$ and use $I,Y_j$ from Algorithm~\ref{prot:acl}. Each honest signature satisfies $E_i=1$, so Eq.~\eqref{eq:joint-verify} reduces to $E_{\rm a}=1$ and gives
$C'=[a'b'-\alpha\beta/\delta]_1-(\gamma/\delta)I-\sum_j(\theta_j/\delta)Y_j$.
For a fixed witness the Groth16 randomizers map bijectively to the first two exponents. Verification uniquely determines $C'$. For the normalized key, derive $a$ before simulating ACL. If CCL uses this proof, program its challenge on the resulting transcript as in $\mathsf G_{\ref{game:ccl}}$. Agent registration in Algorithm~\ref{prot:attributelink} has $n=0$ and no CCL challenge.}}\par
\par\noindent{\newproofgame{game:present}.\enspace \ADnew{For direct proofs and separate projections, independently sample} $A'_a\sample\Gone\setminus\{\mathbf0\}$ and $V_a\sample\Gone$, and set $\bar A_a=x_{\kappa(a)}A'_a$. For fixed signatures, {$r_{a,1}\mapsto A'_a$ and, given $A'_a$, $r_{a,2}\mapsto V_a$ are bijections.} Fresh coins preserve the joint law across presentations. Credentials delivered to $\mathcal B$ remain consistent with issuance.}\par
\ADtwentyone{For joint projection, sample independent $A^{\prime}_i\sample\Gone\setminus\{\mathbf0\}$ and set $\bar A_i=x_{\kappa(i)}A^{\prime}_i$. For fixed valid signatures, fresh $\varrho_i$ give this law. Independent $r_\Sigma$ makes $K_\Sigma$ uniform conditional on these points. The service samples weights as in the real protocol.}
\par\noindent{\newproofgame{game:cipher}.\enspace \ADtwentyone{Replace wallet ciphertexts created outside $\mathcal B$ and forwarded through it by encryptions of equal-length zeros under $\mathsf{pk}_{\mathsf W}$. In each hybrid the reduction uses the original order and openings for the honest wallet's checks and reuses the ciphertext on retransmission. Since $\mathsf W\notin\mathcal O$ and the environment schedules honest commands, IND-CPA applies to each replacement.}}\par
\par\noindent{\newproofgame{game:commit}.\enspace Proofs and ciphertexts no longer use the hidden blindings. By perfect hiding, replace commitments with unknown openings by uniform points, reusing each across its payment. Compute commitments and $\sigma_{\mathsf{RI}}$ issuances delivered to $\mathcal B$ from (L\ref{leak:local}).}\par
\ADtwentyone{For an opening not yet fixed by leakage, store the sampled exponent $k$. For message exponent $m$ and blinding base $[\eta]_1$, the map $r_K\mapsto m+\eta r_K$ is bijective. On disclosure, $r_K=(k-m)/\eta$ has the required conditional law. Equation~\eqref{eq:blind} already uses this point. If both $s_\kappa^{\rm sig}$ and $s_{{\rm iss},\kappa}$ are visible, their difference fixes $r_K$ and the simulator generates the record jointly. Retries reuse this record.}
\par\noindent{\newproofgame{game:nullifier}.\enspace Joint pseudorandomness lets a domain-separated random function per agent outside $\mathcal B$ supply $\mathsf{id}_{\mathsf A}$ and $\NF$, preserving equality for repeated uses of a note.}\par
\par\noindent{\newproofgame{game:tag}.\enspace By pseudorandomness of $\mathsf H_{\mathsf G}$ keyed by $\eta_{\mathsf G}$, use one uniform $\varepsilon_{\mathsf G}$ per honest root across its notes, {commitments, and credentials}.}
\ADtwentyone{In $\mathsf G_{\ref{game:tag}}$, the simulator extends each visible prefix using the current leakage (L\ref{leak:local})--(L\ref{leak:requests}), its setup state, and fresh coins. It answers queries from the same oracle tables used for proofs, matching the conditional law of the next view for every adaptive schedule. The hybrids give computational indistinguishability from $\mathsf G_{\ref{game:real}}$.\hfill$\square$}

\subsection{Grouping and Fixed Generators}
\label{app:opt-sound}
\begin{papertheorem}[\ADtwentyone{Individual openings in \textsf{AnonDel-S}}]\label{thm:opt}
Under the assumptions of Theorem~\ref{thm:joint}, the grouped construction in Appendix~\ref{app:opt} satisfies Definition~\ref{def:joint}. The extractor opens all outputs with one arithmetic witness even when $K_s$ shares a pairing with an output.
\end{papertheorem}

\noindent\textit{Proof.}
Check representations as in Lemma~\ref{lem:extract}. Lemma~\ref{lem:formal} bounds the degrees of $[\nu]_2$ and $\nu\mathbf J$ with $\nu$ an independent formal variable.
{\textit{Compressed openings.}}
{For a fixed transcript, {if the grouped form of Eq.~\eqref{eq:arith-verify} fails or $Q\ne\nu Z$}, at most one $\lambda_{\rm o}$ passes the joint check. Let $S$ be the $\Fr$-span of the formal exponents of $\mathbf J$.} Only $\nu\mathbf J$ contains $\nu$ among the $\Gone$ inputs, since earlier signatures use only credential bases by induction on issuance. Write
\ADtrim{$\varphi_{Z_o}=u_o+\nu v_o, \varphi_Q=w_0+\nu w_1$,}
where all coefficients are independent of $\nu$ and $v_o,w_1\in S$. {For delegation, comparing powers of $\nu$ in $\nu\varphi_Z=\varphi_Q$ using Eq.~\eqref{eq:opt-output} gives}
$v_{\mathsf{ch}}+\alpha_{\rm o}v_{\mathsf{rm}}=0$ and $u_{\mathsf{ch}}+\alpha_{\rm o}u_{\mathsf{rm}}\in S$.

The pairs $(v_o,u_o+S)$ are fixed before ${\alpha_{\rm o}}$. If either is nonzero, at most one challenge meets both conditions. Thus each $\varphi_{Z_o}$ lies in $S$, except with negligible probability over polynomially many oracle queries. {For a single output, $Z=Z_o$ gives the result directly.} Lemma~\ref{lem:extract} recovers the coefficients and shared CCL witness.

\textit{From group sums to openings.}
\ADnew{With $\widehat K_i$ from Lemma~\ref{lem:acl}, set} $\epsilon_i=\varphi_{K_i}-\varphi_{\widehat K_i}$. \ADnew{Apply Lemma~\ref{lem:acl} to the group sums $S_g$ with independent weights $\vartheta_g$. Linearity of the maps gives}
\ADlayout{$(D\boldsymbol\epsilon)_g=b_g\varphi_A+N_{S_g}/\delta$,}
where $b_g$ is the coefficient of $[\vartheta_g]_2$ in $B_2$.

Lemma~\ref{lem:presentation} first opens the singleton $K_{\mathsf I}$. Adding $Z_o$ to the CCL opening of $K_o-Z_o$ puts $K_o$ in the note span. The merchant commitment opens separately. Thus $D_\delta,D_\alpha$ vanish on these rows. For $K_s$ the control pairing and Eq.~\eqref{eq:ccl-signature-main} make both operators vanish before extraction. Applying them groupwise gives $N_{S_g}=b_g=0$, hence $D\boldsymbol\epsilon=0$.

Let $T$ index the other commitments grouped with $K_s$. As $D$ assigns unit weights within this group, the residual equation gives
\ADlayout{$\varphi_{K_s}=\varphi_{\widehat K_s}-\sum_{i\in T}\epsilon_i$.}
This sum uses only note and merchant bases. It is independent of $x_{\rm ctl}$ and has no $g_{\rm ctl}$ coefficient, so the pole comparison in Eq.~\eqref{eq:bbs-formal} still selects one delivered control signature. Its numerator uses only control bases. Thus the note and merchant coefficients vanish, giving $\epsilon_s=0$. The remaining errors vanish separately since child and change occupy different groups and change and merchant use disjoint bases.
The coefficients of $Z_o$ recover $\mathbf p_o,\rho_o,\beta_o$. Adding $\beta_o$ to the extracted difference gives $r_o$. Coefficients agree on the remaining fields and shared responses enforce the links in Algorithms~\ref{prot:del} and~\ref{prot:sp}, giving the openings required in Appendix~\ref{app:joint}.\hfill$\square$

\par\normalcolor

\begin{table*}[!t]
\begin{minipage}[t]{\columnwidth}
\centering
\caption{\ADtwentyone{Online time (s) by workload $(d,s)$, mean~$\pm$~SD over 30 trials. Ablations and constraint counts use BLS24-509.}}
\label{tab:workflow-variance}
\footnotesize
\renewcommand{\arraystretch}{0.91}
\setlength{\tabcolsep}{0pt}
\setlength{\defaultaddspace}{2.36pt}
\begin{tabular*}{\columnwidth}{@{\extracolsep{\fill}}W{c}{33pt}W{c}{34pt}*{4}{W{c}{37pt}}@{}}
\toprule
Group & Scheme & $(2,2)$ & $(4,4)$ & $(8,8)$ & $(16,16)$ \\
\midrule
\multirow{4}{*}{\begin{tabular}{@{}c@{}}BN254\\chains\end{tabular}} & \textsf{Plain} & \ADtwentyone{0.285\,$\pm$\,0.002} & \ADtwentyone{0.559\,$\pm$\,0.007} & \ADtwentyone{1.15\,$\pm$\,0.02} & \ADtwentyone{2.59\,$\pm$\,0.02} \\
 & \textsf{ZKM} & \ADtwentyone{7.10\,$\pm$\,0.56} & \ADtwentyone{13.51\,$\pm$\,0.92} & \ADtwentyone{26.08\,$\pm$\,1.43} & \ADtwentyone{50.88\,$\pm$\,1.97} \\
 & \textsf{Lego-CP} & \ADtwentytwo{2.27\,$\pm$\,0.12} & \ADtwentytwo{4.22\,$\pm$\,0.22} & \ADtwentytwo{8.23\,$\pm$\,0.33} & \ADtwentytwo{16.88\,$\pm$\,0.58} \\
 & \textsf{AnonDel} & \ADtwentytwo{1.09\,$\pm$\,0.03} & \ADtwentytwo{1.99\,$\pm$\,0.06} & \ADtwentyone{4.02\,$\pm$\,0.09} & \ADtwentytwo{8.66\,$\pm$\,0.17} \\
\addlinespace
\multirow{2}{*}{\begin{tabular}{@{}c@{}}BLS24-509\\chains\end{tabular}} & \textsf{Lego-CP} & \ADtwentytwo{8.94\,$\pm$\,0.31} & \ADtwentytwo{16.13\,$\pm$\,0.57} & \ADtwentytwo{30.43\,$\pm$\,0.52} & \ADtwentytwo{59.41\,$\pm$\,1.14} \\
 & \textsf{AnonDel} & \ADtwentytwo{3.57\,$\pm$\,0.20} & \ADtwentytwo{6.53\,$\pm$\,0.30} & \ADtwentytwo{12.06\,$\pm$\,0.34} & \ADtwentytwo{24.24\,$\pm$\,0.65} \\
\addlinespace
\multirow{4}{*}{\begin{tabular}{@{}c@{}}BLS24-509\\ablation\end{tabular}} & \ADtwentyone{\textsf{AnonDel-S}} & \ADtwentytwo{5.53\,$\pm$\,0.23} & \ADtwentytwo{9.94\,$\pm$\,0.37} & \ADtwentytwo{18.82\,$\pm$\,0.48} & \ADtwentytwo{36.89\,$\pm$\,0.61} \\
 & \ADtwentyone{\textsf{AnonDel-R}} & \ADtwentytwo{4.68\,$\pm$\,0.28} & \ADtwentytwo{8.51\,$\pm$\,0.47} & \ADtwentytwo{15.80\,$\pm$\,0.72} & \ADtwentytwo{31.23\,$\pm$\,0.72} \\
 & \ADtwentyone{\textsf{AnonDel-L}} & \ADtwentytwo{3.74\,$\pm$\,0.18} & \ADtwentytwo{6.66\,$\pm$\,0.28} & \ADtwentytwo{12.65\,$\pm$\,0.51} & \ADtwentytwo{24.94\,$\pm$\,0.98} \\
 & \ADtwentyone{\textsf{AnonDel}} & \ADtwentytwo{3.60\,$\pm$\,0.19} & \ADtwentytwo{6.45\,$\pm$\,0.34} & \ADtwentytwo{12.14\,$\pm$\,0.44} & \ADtwentytwo{24.27\,$\pm$\,0.64} \\
\midrule
\ADtwentytwo{Group} & \ADtwentytwo{Scheme} & \ADtwentyone{Agent reg.} & \ADtwentyone{Root} & \ADtwentyone{Delegation} & \ADtwentyone{Spend} \\
\midrule
\multirow{2}{*}{\begin{tabular}{@{}c@{}}BLS24-509\\\ADtwentytwo{constraints}\end{tabular}} & \ADtwentyone{\textsf{AnonDel-R}} & 2,117 & 2,801 & 8,726 & 7,118 \\
 & \textsf{AnonDel} & 1,059 & 3,709 & 3,085 & 2,367 \\
\bottomrule
\end{tabular*}

\end{minipage}\hfill
\begin{minipage}[t]{\columnwidth}
\centering
\caption{\ADtwentyone{BN254 chains. Online time (s, mean~$\pm$~SD, 30 trials) by workload $(d,s)$. Stage times and totals use $(16,16)$.}}
\label{tab:zkm-variants}
\footnotesize
\renewcommand{\arraystretch}{1.019}
\setlength{\tabcolsep}{0pt}
\begin{tabular*}{\columnwidth}{@{\extracolsep{\fill}}W{l}{22pt}W{c}{45pt}*{4}{W{c}{37pt}}@{}}
\toprule
Group & Measure & \ADtwentyone{\textsf{ZKM}} & \ADtwentyone{\textsf{ZKM+ZKC}} & \ADtwentyone{\textsf{ZKM-W}} & \ADtwentyone{\textsf{AnonDel}} \\
\midrule
\multirow{4}{*}{\shortstack[l]{Online\\(s)}} & \ADtwentyone{$(2,2)$} & \ADtwentyone{7.10\,$\pm$\,0.56} & \ADtwentyone{12.55\,$\pm$\,0.78} & \ADtwentytwo{12.24\,$\pm$\,0.43} & \ADtwentytwo{1.09\,$\pm$\,0.03} \\
 & \ADtwentyone{$(4,4)$} & \ADtwentyone{13.51\,$\pm$\,0.92} & \ADtwentyone{23.22\,$\pm$\,1.54} & \ADtwentytwo{22.90\,$\pm$\,1.04} & \ADtwentytwo{1.99\,$\pm$\,0.06} \\
 & \ADtwentyone{$(8,8)$} & \ADtwentyone{26.08\,$\pm$\,1.43} & \ADtwentyone{43.69\,$\pm$\,1.74} & \ADtwentytwo{44.70\,$\pm$\,1.38} & \ADtwentyone{4.02\,$\pm$\,0.09} \\
 & \ADtwentyone{$(16,16)$} & \ADtwentyone{50.88\,$\pm$\,1.97} & \ADtwentyone{85.36\,$\pm$\,3.61} & \ADtwentytwo{92.65\,$\pm$\,2.98} & \ADtwentytwo{8.66\,$\pm$\,0.17} \\
\midrule
\multirow{4}{*}{\shortstack[l]{Stage\\(s)}} & \ADtwentyone{Registration} & \ADtwentyone{\textendash} & \ADtwentyone{\textendash} & \ADtwentytwo{3.99} & \ADtwentyone{0.89} \\
 & \ADtwentyone{Root issuance} & \ADtwentyone{0.67} & \ADtwentyone{2.10} & \ADtwentytwo{1.58} & \ADtwentyone{0.15} \\
 & \ADtwentyone{Delegation} & \ADtwentyone{29.78} & \ADtwentyone{29.97} & \ADtwentytwo{32.76} & \ADtwentytwo{3.05} \\
 & \ADtwentyone{Spending} & \ADtwentyone{20.43} & \ADtwentyone{53.30} & \ADtwentytwo{54.31} & \ADtwentytwo{4.57} \\
\midrule
\multirow{4}{*}{\shortstack[l]{Total}} & \ADtwentyone{Proving (s)} & \ADtwentyone{48.18} & \ADtwentyone{82.07} & \ADtwentytwo{77.75} & \ADtwentytwo{3.51} \\
 & \ADtwentyone{Verification (s)} & \ADtwentyone{0.68} & \ADtwentyone{1.11} & \ADtwentytwo{0.91} & \ADtwentyone{0.72} \\
 & \ADtwentyone{Online (s)} & \ADtwentyone{50.88} & \ADtwentyone{85.36} & \ADtwentytwo{92.65} & \ADtwentytwo{8.66} \\
 & \ADtwentyone{Comm. (MB)} & \ADtwentyone{1.532} & \ADtwentyone{2.373} & \ADtwentytwo{4.660} & \ADtwentytwo{1.942} \\
\bottomrule
\end{tabular*}

\end{minipage}
\end{table*}
\begingroup

If $M_b$ has as columns a basis of errors at base $b$, full column rank of each $DM_b$ makes $D\boldsymbol\epsilon=0$ imply zero error. For arbitrary errors on a known support the corresponding columns of $D$ must be independent.

\addvspace{\smallskipamount}
\phantomsection\label{app:fixed-generators}\textbf{Fixed reference generators.}
For fixed $G_1,G_2$, Lemma~\ref{lem:formal} applies with $q_{\rm fix}=\max\{6d_{\rm QAP},m_\sigma+2\}$ if each circuit has a public point $\tau_0$ with $V_j(\tau_0)=W_j(\tau_0)=0$ for all $j$. A left-only public row suffices. Credential and commitment bases, including $g_\kappa$, remain independent of $G_1,G_2$. For ungrouped commitments in the unnormalized key use $\theta_i=\delta t_i$. Appendix~\ref{app:joint} gives the normalized substitution under the same bound.

Let $\Delta=\prod_{\kappa,t}(x_\kappa+e_{\kappa,t})$ over the reserved issuance slots. Using fresh variables for each circuit and each independent base, set
\ADtrim{$\tau={\tau_0}+\gamma\delta u, \beta=\gamma\delta b, \vartheta_g=\delta t_g, \eta_j=\Delta\widetilde\eta_j$.}
Outside the excluded zero factors this change is invertible and preserves the sampling distribution. By the common root condition, $\gamma\delta$ divides $V_j(\tau)$, $W_j(\tau)$ and $Z_{\mathcal H}(\tau)$. The substitution for $\beta$ supplies this factor in $\beta U_j(\tau)$, so both $\ell_j/\gamma$ and $\ell_j/\delta$ are polynomials. Since $\tau$ has degree three, even $\tau^jZ_{\mathcal H}(\tau)/\delta$ for $j\le d_{\rm QAP}-2$ has degree below $6d_{\rm QAP}$. The shifts and restricted multiples have degree at most $m_\sigma+2$.

{Suppose extraction has succeeded for all earlier accepted adversarial requests. Each earlier signature numerator is then a linear combination of dedicated bases and contains $\Delta$, so its issuance factor cancels. The reduction can thus generate the inputs for the next check without rescaling $G_1,G_2$. If a formal identity fails, Lemma~\ref{lem:formal} applies with degree bound $2q_{\rm fix}$. \ADtwentyone{Otherwise, the extraction bounds in Appendix~\ref{app:joint} and Theorem~\ref{thm:opt} apply.} A union bound over requests completes the induction.}

\addvspace{\smallskipamount}
\textbf{Authorization and privacy.}
{The openings bind the same fields to issuance, preserving the transitions in Theorem~\ref{thm:protocol-int-main}. In Theorem~\ref{thm:privacy-main} the simulator uses the public grouping, the ACL correction $\sum_g(\vartheta_g/\delta)S_g$, and the same shared CCL responses. {For any fixed opening of $K_o$, an independent $\beta_o$ makes $Z_o$ uniform.} Sample $Z_o=h t_o$ for uniform $t_o$, form $Q$ from $\nu h$ with the prescribed weights, {keep masks private, and recompute} challenges in order after each statement change. The fixed layout preserves the~leakage~profile.}
\par\endgroup
\begin{ADrevision}
\subsection{Minimum Linear Conditions}
\label{app:joint-min}

In Lemma~\ref{lem:joint-min}, $q_*=0$ for $s=0$. Otherwise stack $C(\lambda)$ for independent uniform $\lambda\in L^*$ until rank $s$, which takes at least $q_*$ blocks.
Some $q_*$-block stack has a nonzero order-$s$ minor of degree at most $s$. Thus $q_*$ blocks suffice with probability at least $1-s/r$ by Schwartz--Zippel. Full rank certifies sufficiency.

\addvspace{\smallskipamount}
\noindent\textbf{Delegation.}
\ADtwentyone{Before projection and rewriting, each opening has four independent coordinates: the holder ID, two key limbs, and blinding. Root, asset, depth, and depth limits vary together across outputs. Decomposition bits occur as factors, fixing amounts, transaction limits, and nonces by reconstruction. Differences fix timestamps, relative depths, and relative limits. \ADtwentytwo{All operation, activity, and wildcard bits and slot limbs are factors even when zero or inactive.}}
\ADtwentyone{On the four free coordinates, applying $\lambda_1(x,y)=x_1+y_2$ and $\lambda_2(x,y)=x_3+y_4$ to $(0,t)$ and $(-t,0)$ gives $t_2,-t_1,t_4,-t_3$. Thus two conditions force $t=T_{12}=0$.}

\ADtwentyone{Projection fixes both holders' IDs and keys, leaving $t=z e_h$ for the unit vector $e_h$ of the shared blinding base. Independent blindings realize $(0,t)$ and $(-t,0)$ for every $z\in\Fr$, so $s=1$. Equation~\eqref{eq:joint-rewrite} excludes $(-t,0)$ for $z\ne0$, making one condition necessary and sufficient. Registration has one ordinary commitment. At root issuance and spending the ordinary maps have disjoint bases.}
\ADtwentytwo{The relative depth limits in Section~\ref{sec:delegation} free the $r_{\mathsf{ch}}$ wire. We test the compiled matrices since simplification can undo the rewrite.}

\end{ADrevision}
\section{Experimental Details}
\label{app:efficiency}\label{app:cost}\label{app:benchmark-tables}
\label{app:eval-config}

\begin{figure}[H]
\centering
\includegraphics[width=\columnwidth]{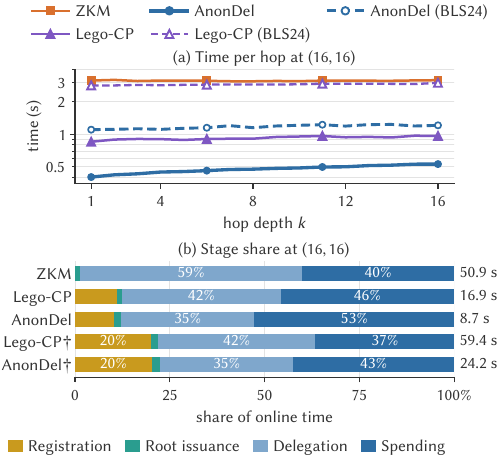}
\caption{Chains at $(16,16)$. (a) Time for split and spend $k$. (b) Stage shares and total online time. $\dagger$ marks BLS24-509.}
\label{fig:workflow-hops}
\Description{From the first to the last round, AnonDel's mean time per round rises from 0.402 to 0.530 seconds on BN254 and from 1.104 to 1.211 seconds on BLS24-509. Delegation and spending account for most of the online time.}
\end{figure}

\noindent\textit{Protocol costs.}
\ADtwentytwo{We run the protocol benchmarks on Linux~6.14 with Python~3.12.3 and Rust~1.100.0. The \textsf{Plain} baseline uses JSON Web Signatures. Table~\ref{tab:workflow-stages} counts the linking key only in setup. We use 20 of 27 permission fields for four merchant slots. Trials use $10{,}000$ units, a $1{,}000$ cap, depth limit 16 and four merchants in rotation.}
\ADtwentytwo{All structures leave $8{,}400$ active and none reserved. In Figure~\ref{fig:workflow-hops}, \textsf{AnonDel} on BN254 takes $0.402$\,s at hop 1 and $0.530$\,s at hop 16.}

\noindent\textit{Attribute linking.}
\ADtwentytwo{Figure~\ref{fig:attr-linking} and Table~\ref{tab:lego-p} use separate runs with five seeds per size, one setup and six trials per seed. Baselines share inputs, and \textsf{AnonDel-J} uses fresh credentials and parameters. The source credential hides ten extra fields. $K_{\rm L}$ binds $m$ source fields, $m-2$ output attributes, output nonce, two control coordinates, input depth and balance, and seven transaction fields.}

\par\addvspace{\medskipamount}
\noindent\begin{minipage}{\columnwidth}
\centering
\captionsetup{hypcap=false,skip=\medskipamount}
\ifADcurrent\color{ADtwentyonecolor}\fi
\captionof{table}{BLS24-509. Online time in ms, mean $\pm$ SD, and \mbox{\textsf{Lego-CP}} bytes before and after input projection alone.}
\label{tab:lego-p}
\footnotesize
\renewcommand{\arraystretch}{0.91}
\setlength{\tabcolsep}{0pt}
\begin{tabular*}{\columnwidth}{@{\extracolsep{\fill}}rrrrrrr@{}}
\toprule
$m$ & \textsf{Lego-CP} & \textsf{Lego-P} & \textsf{ACL-P} & \textsf{AnonDel-J} & Before & After\\
\midrule
8 & $343.49{\pm}32.28$ & $248.12{\pm}30.51$ & $178.82{\pm}14.72$ & $108.37{\pm}17.26$ & 4,529 & 3,777 \\
16 & $373.88{\pm}29.10$ & $261.01{\pm}23.93$ & $195.36{\pm}17.17$ & $110.50{\pm}17.90$ & 5,361 & 4,193 \\
32 & $409.11{\pm}58.95$ & $275.80{\pm}24.00$ & $206.68{\pm}17.33$ & $117.76{\pm}17.96$ & 7,025 & 5,025 \\
64 & $468.91{\pm}74.95$ & $286.14{\pm}31.79$ & $234.04{\pm}22.99$ & $144.54{\pm}22.95$ & 10,353 & 6,689 \\
128 & $511.70{\pm}59.15$ & $320.79{\pm}35.68$ & $251.07{\pm}37.67$ & $173.14{\pm}24.86$ & 17,009 & 10,017 \\
256 & $608.89{\pm}59.51$ & $366.18{\pm}54.86$ & $270.30{\pm}44.35$ & $221.15{\pm}28.55$ & 30,321 & 16,673 \\
512 & $825.84{\pm}93.46$ & $446.17{\pm}46.93$ & $317.94{\pm}53.30$ & $246.91{\pm}30.66$ & 56,945 & 29,985 \\
1,024 & $1{,}123.75{\pm}70.08$ & $575.43{\pm}44.31$ & $367.09{\pm}42.61$ & $312.95{\pm}35.68$ & 110,193 & 56,609 \\
\bottomrule
\end{tabular*}
\end{minipage}\par\addvspace{\medskipamount}

\noindent\textit{Ablations.}
\ADtwentytwo{In Table~\ref{tab:workflow-variance}, \textsf{AnonDel-L} rechecks the user credential at issuance and both inputs at each split and spend. Reuse cuts online time by $2.7$--$4.0\%$. At $d=s=16$, joint projection uses $2.170$\,MB versus $2.318$\,MB for \textsf{AnonDel-S} with $2{,}112$\,B of opening parameters.}
\ADtwentytwo{In 360 BLS24-509 trials at depth limit 48, \textsf{AnonDel} saves $1.84$ and $12.80$\,s over \textsf{AnonDel-S} at 2 and 16 hops under tighter policies.}
\par\newpage
\noindent\textit{ZKM~workflows.} \ADtwentytwo{At $d=s=16$, \textsf{ZKM+ZKC} adds proofs for the root holder and payees, raising the total from 49 to 82. Spending accounts for $32.87$\,s of the extra $34.48$\,s.}

\noindentparagraph{Independent outputs.}
\ADtwentytwo{We export the compiled delegation circuit's R1CS matrices and commitment maps, then remove projection, rewriting or both. We also test ten fixed and 96 generated layouts. Residual subspaces give lower bounds, and exterior algebra confirms all 30 minima for residual dimensions up to four.}
\ADtwentytwo{The delegator requests payment of 15 from its retained 40 units. The recipient redelegates 20 of its 60 units either before that request or while it is pending. On both curves, either order leaves 78 active, 22 paid and none reserved after two payments, one~failure~and~one~expiry.}

\end{document}